%% file: main.tex
\documentclass[
	font-size=11pt,
	paper=a4,
	columns=single,
	theme=light,
	logo,
	copyright
]{misc/lingqarxiv}

\ifPDFTeX\else
  \usepackage{unicode-math}
  \setmathrm{IBMPlexSans-Regular.otf}[Path=misc/fonts/IBM-Plex/,BoldFont=IBMPlexSans-Bold.otf,ItalicFont=IBMPlexSans-Italic.otf]
  \setboldmathrm{IBMPlexSans-Bold.otf}[Path=misc/fonts/IBM-Plex/]
\fi

\makeatletter
\ifdefined\LingQTaggedPDF\else
  \IfPackageLoadedTF{latex-lab-testphase-float}{%
    \AddToHook{begindocument/end}{\let\@makecaption\caption@makecaption}%
  }{}
\fi
\makeatother

\DeclareCaptionType{suppfigure}[Supplementary Fig.][List of supplementary figures]
\usepackage{afterpage}
\newsavebox{\manuscriptimage}
\makeatletter
\newcommand{\flowingfigurecaption}{\let\caption@make@rightmargin\relax}
\makeatother
\newenvironment{inlineresultsfigure}[2][figure]{%
  \par\addvspace{1.25\baselineskip}%
  \sbox{\manuscriptimage}{\includegraphics[width=\linewidth,height=\textheight,keepaspectratio]{#2}}%
  \Needspace{\dimexpr\ht\manuscriptimage+\dp\manuscriptimage\relax}%
  \captionsetup{type=#1,position=bottom,parbox=none}%
  \flowingfigurecaption
  {\centering\noindent\usebox{\manuscriptimage}\par}%
}{%
  \par
}

\NewDocumentEnvironment{placedresultsfigure}{m +b}{%
  \par
  \sbox{\manuscriptimage}{\includegraphics[width=\linewidth,height=\textheight,keepaspectratio]{#1}}%
  \ifdim\dimexpr\pagegoal-\pagetotal\relax<\dimexpr\ht\manuscriptimage+\dp\manuscriptimage+1.25\baselineskip\relax
    \afterpage{\begin{inlineresultsfigure}{#1}#2\end{inlineresultsfigure}}%
  \else
    \begin{inlineresultsfigure}{#1}#2\end{inlineresultsfigure}%
  \fi
}{}

\input{misc/model-name}

\newcommand{\manuscripttitle}[1]{#1: Modeling all-atom biomolecular dynamics}
\title{\textcolor{GroupBlue}{\lingq{}}: Modeling all-atom\\biomolecular dynamics}
\runningtitle{\manuscripttitle{\lingq{}}}
\copyrightstatement{\textcopyright\, \the\year{} LingQiong AI Lab. All rights reserved.}

\newsavebox{\githubiconbox}
\author{%
	Yi~Wang\labmark\equalmark,
	Xincheng~Zeng\labmark\equalmark,
	Sihao~Yuan\labmark,
	Shimian~Li\labmark,
	Tianyu~Zhao\,%
	\href{https://orcid.org/0000-0003-3121-6042}{\textcolor{GroupInk}{\faOrcid}}%
	\labmark,
	Yilin~Han\labmark,
	Zhixiang~Ren\,%
	\href{https://orcid.org/0000-0002-4104-3790}{\textcolor{GroupInk}{\faOrcid}}%
	\labmark\textsuperscript{\faEnvelope}\\
	\vspace{1.0ex}
	\labmark\,LingQiong AI Lab, Shanghai Smart Logic Technology, Shanghai, China%
	
}

\makeatletter
\renewcommand{\GroupMasthead}{%
	\vspace*{\GroupMastheadLift}%
	\noindent
	\ifLingQLogo
		\rlap{\hspace*{\GroupLogoIndent}%
		\ifLingQDark
			\includegraphics[height=\GroupLogoHeight]{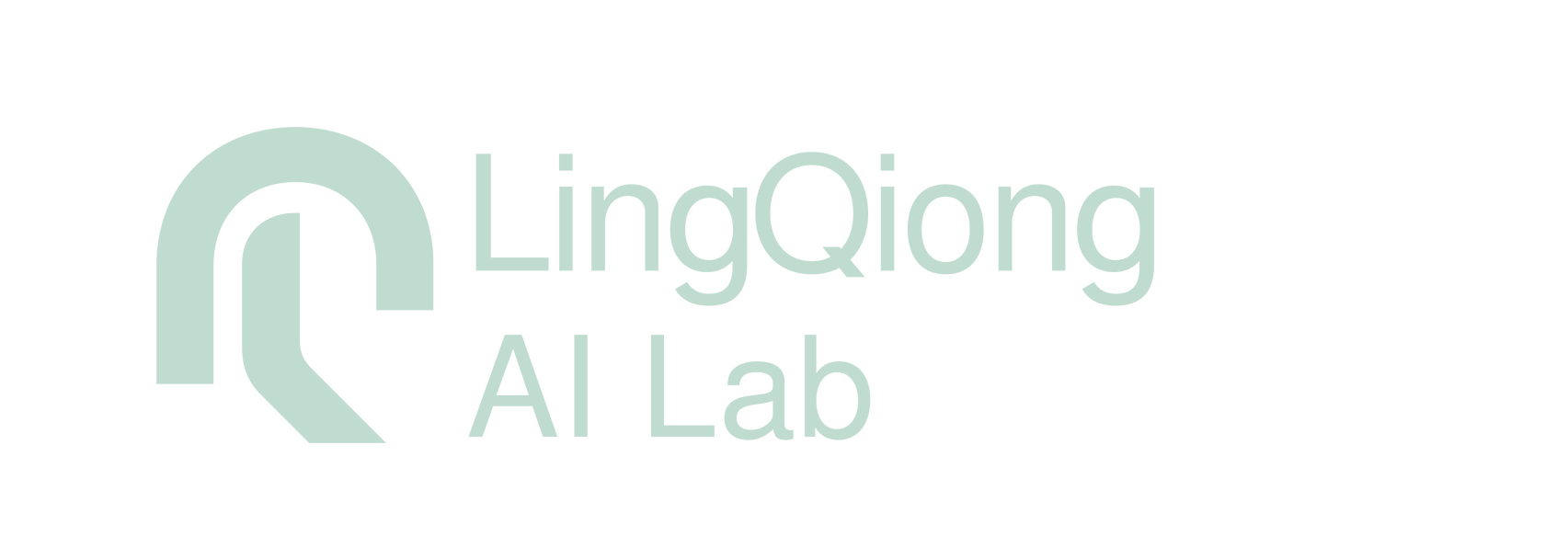}%
		\else
			\includegraphics[height=\GroupLogoHeight]{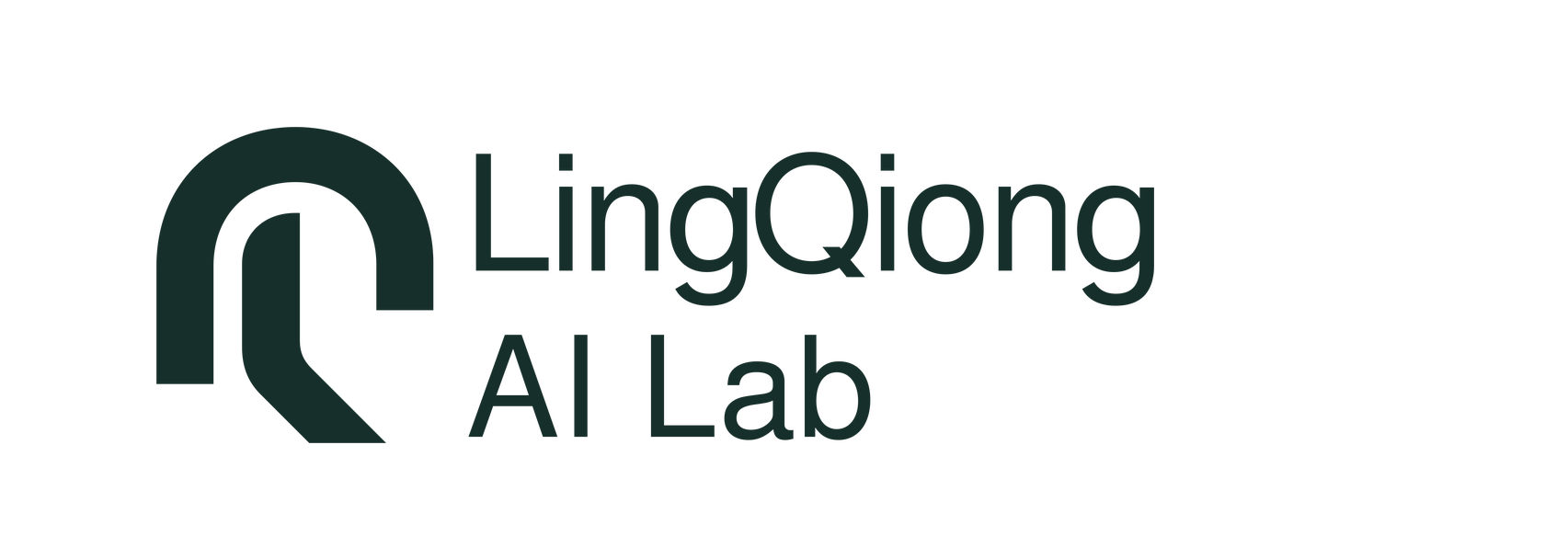}%
		\fi}%
	\fi
	\hfill
	\raisebox{5.25mm}[0pt][0pt]{%
		{\renewcommand{\arraystretch}{0.74}%
		\begin{tabular}[b]{@{}l@{}}
			\sffamily\fontsize{7.8}{9.2}\selectfont\color{GroupInk}\faGithub~\textbf{Source Code:}~\href{https://github.com/LingQiong-AI-Lab/LQ-Molecule}{\texttt{https://github.com/LingQiong-AI-Lab/LQ-Molecule}}\\[-0.5pt]
			\sffamily\fontsize{7.8}{9.2}\selectfont\color{GroupInk}%
			\sbox{\githubiconbox}{\faGithub}%
			\raisebox{-\dp\githubiconbox}{%
				\includegraphics[height=\dimexpr\ht\githubiconbox+\dp\githubiconbox\relax]{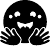}%
			}%
			~\textbf{Hugging Face:}~\href{https://huggingface.co/LingQiongAILab/LQ-Molecule}{\texttt{https://huggingface.co/LingQiongAILab/LQ-Molecule}}%
		\end{tabular}}%
	}%
	\par
}
\makeatother

\hypersetup{pdftitle={\manuscripttitle{\LingQModelName}},pdfauthor={Yi Wang, Xincheng Zeng, Sihao Yuan, Shimian Li, Tianyu Zhao, Yilin Han, Zhixiang Ren}}

\begin{document}

\input{sections/abstract}

\makeatletter
\renewcommand{\lingq@firstpagefooter}{%
	\begingroup
	\firstpagefooterfont
	\parbox{\textwidth}{%
		\lingq@footerfaderule\par
		\vspace{5pt}%
		\noindent\makebox[\linewidth][l]{%
			\color{GroupInk}\equalmark\,These authors contributed equally to this work.\qquad
			\faEnvelope\;\textbf{Corresponding author:}~\href{mailto:jason.zhixiang.ren@outlook.com}{\texttt{jason.zhixiang.ren@outlook.com}}%
		}%
	}%
	\endgroup
}

\renewcommand{\maketitle}{%
	\thispagestyle{firststyle}%
	\begingroup
	\setlength{\parskip}{0pt}%
	\GroupMasthead\vspace{-5.6mm}\HorRule\par\vspace{8pt}%
	{\noindent\titlefont \@title\par}\vspace{7pt}%
	\begin{adjustwidth}{1.6em}{0pt}%
		{\authorfont\hangindent=0pt \@author\par}%
	\end{adjustwidth}%
	
	\vspace{18pt}%
	{\centering\noindent\includegraphics[width=\linewidth]{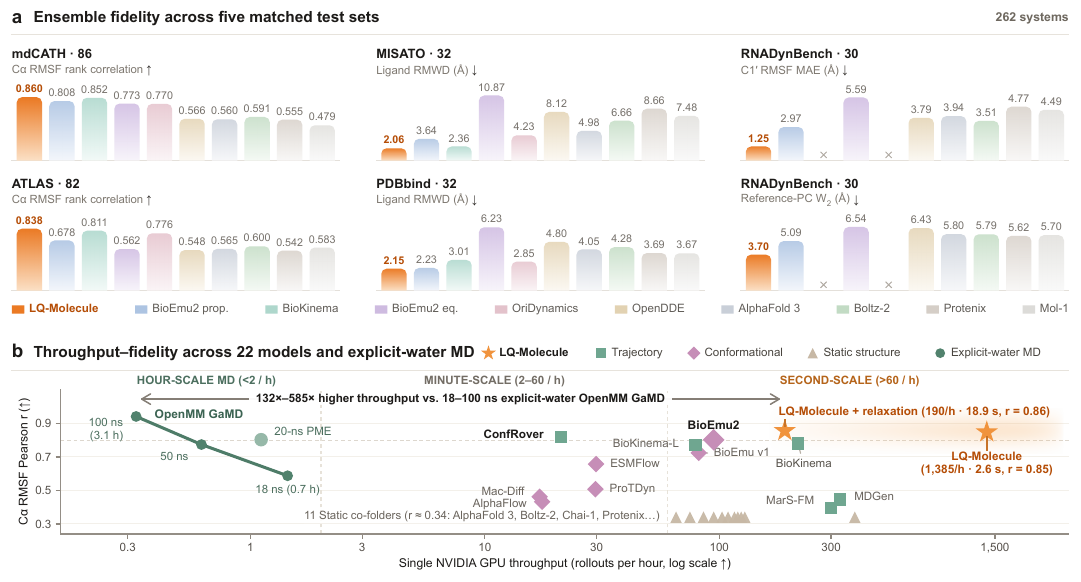}\par}%
	\vspace{12pt}%
	
	\abstractpanel
	\printtitlefigure
	\endgroup
}
\makeatother

\maketitle
\clearpage

\input{sections/introduction}
\input{sections/results}

\input{sections/discussion}
\input{sections/methods}
\input{sections/acknowledgements}

\section*{Author contributions}
Yi Wang and Xincheng Zeng contributed equally to the work and drafted the manuscript. Sihao Yuan and Shimian Li contributed to the interpretation and presentation of the results. Tianyu Zhao contributed to scientific discussions and manuscript writing. Yilin Han contributed to scientific discussions. Zhixiang Ren conceived, led, and supervised the study.

\printbibliography

\clearpage
\appendix
\input{supplementary/si_overview}

\end{document}

%% file: misc/model-name.tex
\newcommand{\LingQModelName}{LQ-Molecule}

\DeclareRobustCommand{\lingq}{%
  \textsf{\textup{\LingQModelName}}%
}

%% file: sections/abstract.tex
\begin{abstract}

Advances in biomolecular structure prediction have transformed structural biology, yet understanding the finite-temperature dynamics underlying molecular recognition, conformational transitions and biological function remains a central challenge. Here we introduce \textbf{\lingq{}}, a non-Markovian generative model of all-atom dynamics for proteins, non-covalent protein--ligand complexes and nucleic acids. Inspired by the history dependence arising from integrating out solvent degrees of freedom, \lingq{} incorporates a multiscale memory mechanism into a dual-track spatiotemporal diffusion architecture. Trained on explicit-solvent solute trajectories, \lingq{} generates multi-hundred-nanosecond trajectories from a single structure---without external equilibration or user-supplied multiple sequence alignments---or from multi-lag conformations. \textbf{Across five matched benchmarks (262 systems), \lingq{} achieves state-of-the-art overall performance in conformational distributions, temporal correlations and local geometry relative to leading trajectory, sampling and structure-prediction models.} In a single-GPU benchmark spanning 22 models, \lingq{} achieves \textbf{over 100-fold acceleration} relative to explicit-solvent enhanced sampling. Generated ensembles also improve agreement with experimental observables over static structures. Beyond forward simulation, unified temporal conditioning enables collective-variable-free transition-pathway generation, sparse trajectory reconstruction and velocity-free retrodiction. Applications to cryptic pockets, transient intermediates, binding kinetics and mutation-dependent functional responses connect biomolecular dynamics with biological function.
\end{abstract}

%% file: sections/introduction.tex
\section{Introduction}
\label{sec:intro}

Structure prediction has made accurate three-dimensional models available for many proteins~\cite{jumper2021alphafold} and extended co-folding to complexes containing nucleic acids and small molecules~\cite{abramson2024alphafold3,boitreaud2024chai1,passaro2025boltz2,opendde2026folding}. Yet a static structure alone gives little indication of how a molecule moves between functional states: picosecond-to-nanosecond fluctuations facilitate slower catalytic motions~\cite{frauenfelder1991energy,henzlerwildman2007hierarchy}, transient rearrangements expose cryptic pockets~\cite{cimermancic2016cryptosite,bowman2012equilibrium} or gate ligand entry~\cite{dror2011pathway}, dissociation barriers govern drug--target residence times~\cite{copeland2016drug}, and population shifts transmit allosteric and mutational effects on inhibitor sensitivity or enzymatic activity~\cite{motlagh2014ensemble,awad2021acquired,lu2022machine}. Although time-resolved crystallography can capture reaction intermediates~\cite{tenboer2014serial} and cryo-electron microscopy can resolve heterogeneous conformations~\cite{zhong2021cryodrgn}, discrete experimental snapshots do not specify the pathways or histories connecting them. \textbf{How do biomolecules move between functional states?} Sparse structural snapshots leave many transition pathways and precursor states unresolved.

Explicit-solvent molecular dynamics (MD) can resolve atomistic transitions~\cite{shaw2010atomiclevel,lindorff2011fast,dror2012biomolecular}, but femtosecond integration steps make long trajectories computationally demanding. Particle-mesh Ewald (PME) methods accelerate electrostatic calculations~\cite{darden1993pme}, and Gaussian accelerated MD (GaMD) enhances sampling by smoothing the energy landscape~\cite{miao2015gaussian}. For targeted transitions, steered MD depends on user-defined pulling coordinates~\cite{lu1998steered}, whose selection is complicated when solvent participates directly in ligand unbinding~\cite{tiwary2016wet}, while transition-path sampling requires iterative shooting searches between specified states~\cite{dellago1998transition}.

Conversely, repeated structure prediction can recover alternative conformations and help identify cryptic pockets~\cite{delalamo2022sampling,meller2023accelerating}, but independently generated structures carry no calibrated elapsed time---a distinction shared by generative equilibrium samplers such as AlphaFlow, BioEmu, BioEmu2 in equilibrium mode and OriDynamics~\cite{jing2024alphaflow,lewis2025bioemu,gastegger2026bioemu2,yang2026oridynamics}. Learned trajectory models have begun to address time evolution: MDGen demonstrated conditional trajectory generation, transition paths and upsampling on tetrapeptides~\cite{jing2024mdgen}; ConfRover models monomeric protein dynamics autoregressively~\cite{shen2025confrover}; BioKinema and PVB extend trajectory generation to protein--ligand systems~\cite{feng2026biokinema,yu2026pvb}; and BioEmu2 supports Markovian propagation at specified time lags~\cite{gastegger2026bioemu2,microsoftBioEmu2Propagation}. Whether a single all-atom model can generate multi-hundred-nanosecond forward trajectories, connect experimental endpoints without predefined collective variables and infer earlier precursor states from sparse coordinate histories across diverse biomolecular modalities remains open.

Eliminating explicit solvent coordinates introduces memory and fluctuating forces into the dynamics of retained solute degrees of freedom, as described by the Mori--Zwanzig formalism~\cite{mori1965transport,zwanzig1973nonlinear} and measured along protein-folding coordinates~\cite{dalton2023friction}. Motivated by this history dependence, we developed {\sffamily\fontseries{sb}\selectfont\lingq{}}, a non-Markovian spatiotemporal diffusion model for all-atom dynamics of proteins, non-covalent protein--ligand complexes and nucleic acids (Fig.~\ref{fig:fig1}a). Our millisecond-scale training corpus combined explicit-water MD trajectories from mdCATH~\cite{mirarchi2024mdcath}, ATLAS~\cite{vandermerwe2024atlas}, MISATO~\cite{siebenmorgen2024misato}, DESRES~\cite{lindorff2011fast} and RNADynBench, an all-atom MD benchmark for structured RNAs~\cite{huang2026rnadyn}, with a private dataset of 8,796 protein--ligand trajectories. We generated these trajectories on the Tianqiong supercomputer using starting structures from PDBbind, a database of experimental complex structures and their binding affinities~\cite{wang2004pdbbind}. The simulations ran for 100--500~ns per complex, 10--50 times the duration of a 10-ns MISATO production run (Section~\ref{sec:m1}). \lingq{} encodes chemical topology once per system and couples a multiscale Prony memory~\cite{baczewski2013prony} to a denoising network that refines local stereochemistry using force-field information.

Generation can start either from multi-lag conformations or directly from a single structure without a user-supplied multiple sequence alignment or external MD equilibration, extending iteratively beyond 200~ns. Because temporal attention operates non-causally across conditioned anchors and generated frames, pairing lightweight task-specific conditioning modules with the same frozen backbone unifies forward simulation ($+t$), collective-variable-free endpoint bridging ($x_A \leftrightarrow x_B$), sparse trajectory reconstruction, and conditional retrodiction ($-t$) of earlier conformations from multi-lag coordinates without atomic velocity inputs.

We evaluate \lingq{} across matched benchmarks, experimental observables, temporal reconstruction tasks and functional applications (Figs.~\ref{fig:fig1}--\ref{fig:fig7}; Tables~\ref{tab:unified_benchmark}--\ref{tab:matched_temporal}). Across 262 matched protein, protein--ligand and nucleic-acid systems, we assess conformational distributions, local geometry and temporal correlations, alongside single-GPU rollout throughput, multi-hundred-nanosecond cryptic-pocket opening and comparisons against held-out MD, solution NMR and crystallographic measurements (Figs.~\ref{fig:fig1}--\ref{fig:fig4}). We then test collective-variable-free state bridging, sparse trajectory upsampling with explicit-solvent verification and velocity-free precursor retrodiction (Fig.~\ref{fig:fig5}), as well as closed-\emph{apo} cryptic-pocket discovery, blind docking, kinetic and NMR scoring, distal-site localization and zero-mutant-crystal variant analysis (Figs.~\ref{fig:fig6} and~\ref{fig:fig7}). Together, \lingq{} bridges static structure prediction and time-resolved biomolecular dynamics within one unified all-atom framework, enabling rapid forward exploration, reconstruction of unobserved transition pathways and precursors, and mechanistic analysis of ligand recognition and functional sequence variation.

%% file: sections/results.tex
\section{Results}
\label{sec:results}

\input{sections/results/r1_framework_overview}
\input{sections/results/r2_ensemble_dynamics}

\input{sections/results/r3_physics_wetlab}
\input{sections/results/r4_bridges_retrodiction}

\input{sections/results/r5_upstream_drug_discovery}
\input{sections/results/r6_downstream_engineering}

%% file: sections/results/r1_framework_overview.tex
\subsection{A unified non-Markovian all-atom architecture for biomolecular dynamics}
\label{sec:r1}

\lingq{} generates all-atom trajectories over continuous physical time for monomeric proteins, non-covalent protein--ligand complexes and nucleic acids (Fig.~\ref{fig:fig1}a). Amino acids and nucleotides are represented as single tokens carrying up to 24 heavy atoms in local frames, whereas small-molecule ligands use one token per heavy atom, retaining element identity, formal charge, aromaticity, stereochemistry and bond order in an $\mathrm{SE}(3)$-equivariant graph encoder~\cite{tholke2022torchmdnet} (Section~\ref{sec:m2}). Each rollout window comprises the starting anchor and 20 generated frames at user-specified intervals of 80~ps to 10~ns. When prior trajectory frames are available, generation conditions on six non-uniform lags ($1, 2, 4, 8, 16$ and $24$ intervals before the start); alternatively, a single experimental structure suffices---without a user-supplied MSA, structural template, atomic velocities or external MD equilibration---by supplying coordinate history through a short auxiliary pass or synthetic 0.02--0.48~ns micro-lags with zero initial finite-difference velocity (Section~\ref{sec:m4}). Advancing the reference across successive windows supports both fixed-interval rollouts and multi-interval schedules stepping from picosecond thermalization to 1- and 10-ns intervals across 200--500~ns (Supplementary Fig.~\ref{fig:supp1}a).

\begin{placedresultsfigure}{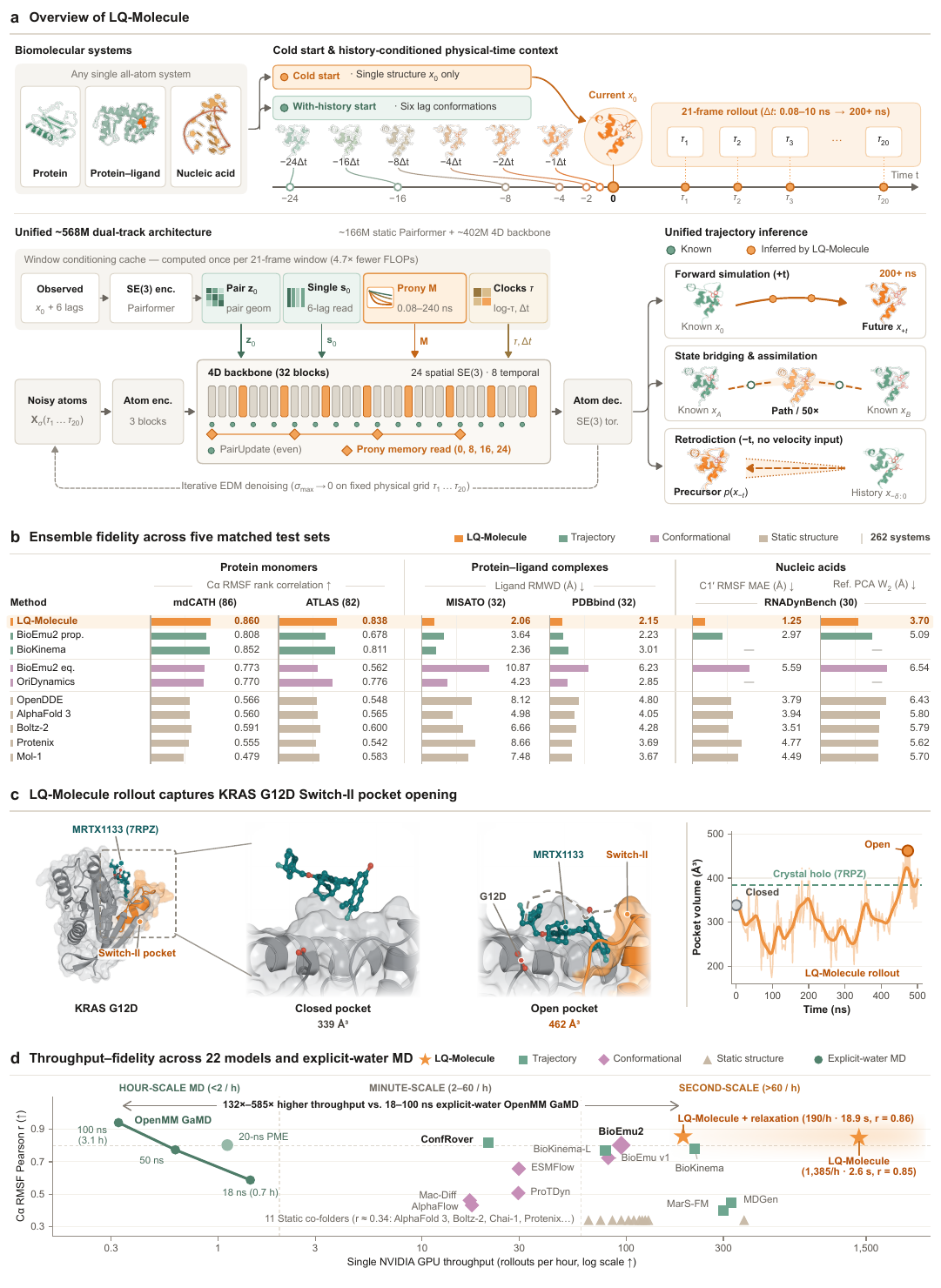}
\caption[Overview of \lingq{}.]{\figurecaptiontitle{Overview of \lingq{}.}
\textbf{a}, Supported biomolecular systems (protein, protein--ligand or nucleic acid) and dual initialization modes (cold start from $x_0$ only versus with-history start from six lag conformations, $-24\Delta t$ to $-1\Delta t$) driving 21-frame rollouts ($x_0$ plus 20 future steps $\tau_1 \dots \tau_{20}$ at $\Delta t=0.08\text{--}10$~ns, up to 200~ns per window and longer by iteration; top); dual-track training architecture (approximately 568M parameters, including the 166M static Pairformer, per-window conditioning cache with $4.7\times$ fewer FLOPs, Prony memory $\mathbf{M}$ spanning $0.08\text{--}240$~ns, and 402M 32-block 4D backbone; bottom-left) unifying forward simulation ($+t$), state bridging and $50\times$ assimilation ($x_A \leftrightarrow x_B$), and conditional retrodiction without explicit atomic velocity inputs ($-t$, bottom-right). \textbf{b}, Ensemble fidelity across five matched test sets (262 systems): across-protein C$\alpha$ RMSF Spearman $\rho$ ($\uparrow$) on mdCATH ($n=86$) and ATLAS ($n=82$); median ligand heavy-atom RMWD (\AA{}, $\downarrow$) on MISATO ($n=32$) and PDBbind ($n=32$); and within-RNA $\mathrm{C1'}$ RMSF MAE and reference-PC $W_2$ (\AA{}, $\downarrow$) across the RNADynBench subset ($n=30$; bold, best per column; dashes, unsupported modality). \textbf{c}, A 500-ns \lingq{} rollout captures KRAS G12D Switch-II pocket opening (339~\AA$^3$ closed at $0$~ns to 462~\AA$^3$ open at $473$~ns; gray dashed line, closed rim), exceeding the crystal \emph{holo} reference (PDB 7RPZ, 385~\AA$^3$, green dashed line). \textbf{d}, Single NVIDIA GPU throughput (rollouts per hour, log scale, $\uparrow$) versus backbone C$\alpha$ RMSF Pearson $r$ ($\uparrow$) across 22 models and explicit-water MD (20-ns PME and 18--100~ns OpenMM GaMD; \lingq{} 1,385/h [2.6~s, $r=0.85$], \lingq{} + relaxation 190/h [18.9~s, $r=0.86$]; $132\text{--}585\times$ higher throughput than GaMD).}
\label{fig:fig1}
\par\addvspace{\baselineskip}
\end{placedresultsfigure}

The dual-track training architecture comprises approximately 568M parameters: a 166M-parameter static encoder computes chemical topology once per system~\cite{abramson2024alphafold3}, and a window conditioning cache reuses geometric context across iterative denoising steps~\cite{karras2022edm}, reducing denoising FLOPs by $4.7\times$ before feeding a 402M-parameter backbone that interleaves 24 spatial and eight temporal blocks with force-field-guided local geometry refinement (Fig.~\ref{fig:fig1}a; Sections~\ref{sec:m3} and~\ref{sec:m4}). Six prior conformations populate a Mori--Zwanzig-motivated Prony-series memory~\cite{mori1965transport,zwanzig1973nonlinear} read at four backbone blocks across lags of 0.08--240~ns, supervised across multi-timescale explicit-water MD corpora---from 80-ps MISATO protein--ligand sampling~\cite{siebenmorgen2024misato} to 8,796 in-house protein--ligand trajectories reaching 500~ns ($50\times$ the maximum MISATO horizon), alongside mdCATH~\cite{mirarchi2024mdcath}, ATLAS~\cite{vandermerwe2024atlas}, DESRES~\cite{lindorff2011fast} and RNADynBench~\cite{huang2026rnadyn} (Section~\ref{sec:m1}). Non-causal temporal attention and lightweight conditioning modules on the frozen trunk further enable collective-variable-free endpoint bridging~\cite{doob1957conditional}, $50\times$ sparse trajectory reconstruction and velocity-free conditional retrodiction (Section~\ref{sec:m5}).

Across five matched test sets comprising 262 systems, \textbf{\lingq{} ranked first by point estimate on all ten metrics} in Table~\ref{tab:unified_benchmark} (Fig.~\ref{fig:fig1}b). In a separate single-GPU benchmark, backbone flexibility had a Pearson correlation of $r=0.86$ with the 200-ns explicit-water MD reference (Fig.~\ref{fig:fig1}d). Generating 20 frames from a single starting structure required 18.9~s with local relaxation (2.6~s for neural sampling alone, $r = 0.85$; Fig.~\ref{fig:fig1}d and Supplementary Methods~\ref{sec:supp-baselines}).

In a 500-ns rollout from closed KRAS G12D, the Switch-II pocket expanded from 339 to 462~\AA$^3$ by 473~ns, exceeding the 385~\AA$^3$ holo crystal volume (7RPZ; Fig.~\ref{fig:fig1}c).

%% file: sections/results/r2_ensemble_dynamics.tex
\subsection{Conformational ensembles and local geometry across proteins, complexes and nucleic acids}
\label{sec:r2}
\input{tables/benchmark_style}

\lingq{} recovered the relative flexibility of proteins across two monomer test sets spanning 14 trajectory, ensemble and structure-prediction methods (Fig.~\ref{fig:fig2}a and Table~\ref{tab:unified_benchmark}; inputs and protocols in Section~\ref{sec:m6} and Supplementary Methods~\ref{sec:supp-benchmark}--\ref{sec:supp-evaluation}). Ranking proteins by mean C$\alpha$ root-mean-square fluctuation (RMSF), Spearman's $\rho$ against reference MD reached 0.860 on 86 mdCATH proteins~\cite{mirarchi2024mdcath} (versus 0.852 for BioKinema) and 0.838 on 82 ATLAS proteins~\cite{vandermerwe2024atlas} (versus 0.811 for BioKinema), with 10,000-sample paired bootstrap 95\% intervals for the difference from BioKinema spanning zero in both cohorts ($-0.048$ to $0.066$ and $-0.025$ to $0.087$). Because mean fluctuation ranks depend only on coordinate spread across chains of varying length, we next examined local stereochemical integrity directly.

\input{tables/table1_unified_benchmark}

\begin{inlineresultsfigure}{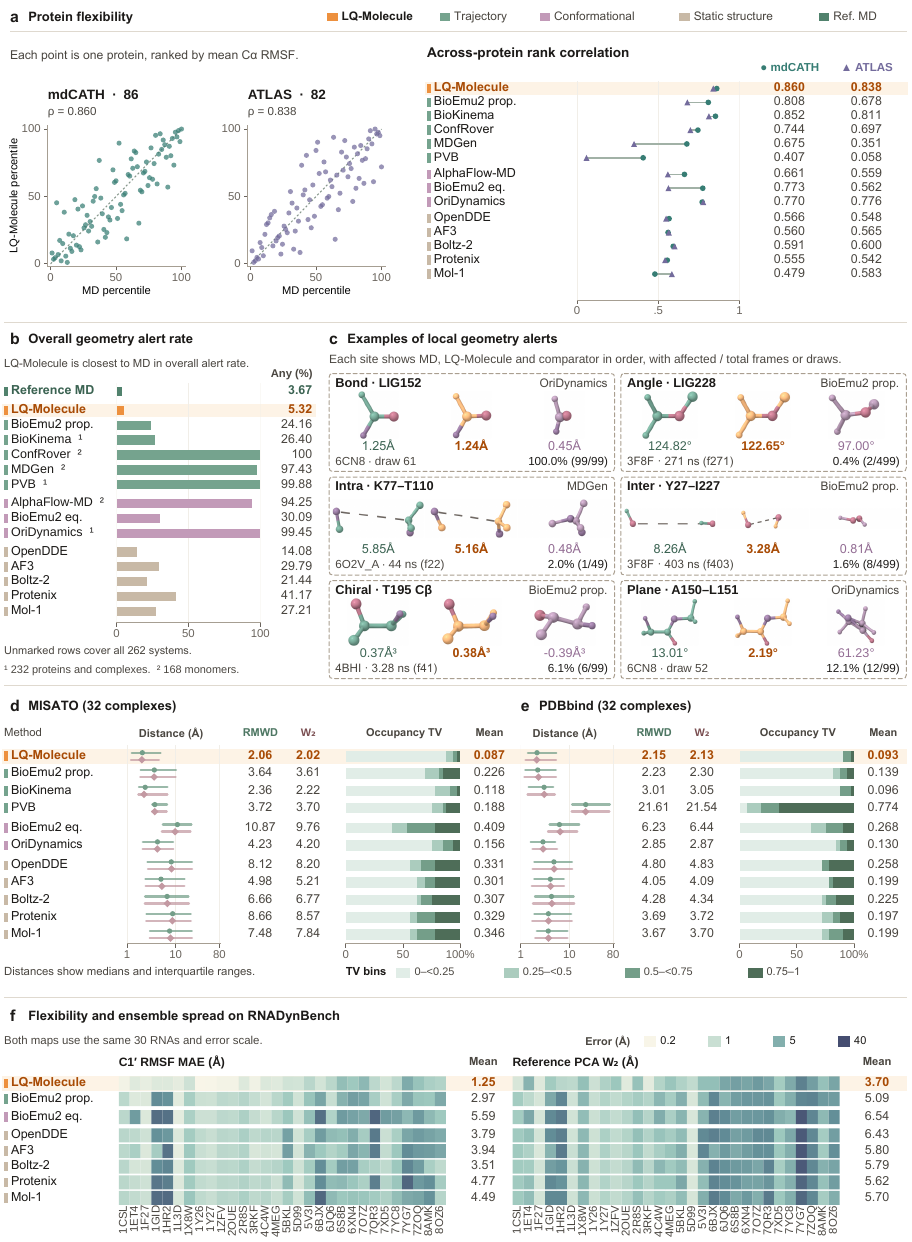}
\caption[Conformational ensembles across five test sets.]{\figurecaptiontitle{Conformational ensembles across five test sets.}
\textbf{a}, Across-protein Spearman correlation of predicted and MD mean C$\alpha$ RMSF on 86 mdCATH and 82 ATLAS proteins.
\textbf{b}, Percentage of outputs with any applicable local geometry alert, averaged equally across systems within each cohort and then across eligible cohorts. Among eight prediction methods covering all 262 systems, \lingq{} was closest to reference MD (5.32\% versus 3.67\%). Table~\ref{tab:local_geometry} gives the six individual alert rates.
\textbf{c}, One site per alert type. Each card compares reference MD, \lingq{} and the indicated method. Fractions give the affected frames or draws among all outputs at that site.
\textbf{d,e}, Ligand RMWD and joint PCA $W_2$ show medians and interquartile ranges. Stacked bars give the fraction of complexes in each occupancy TV bin. All three measures cover 32 complexes in each dataset.
\textbf{f}, Both error maps use the same 30-system RNADynBench subset and a common logarithmic scale.}
\label{fig:fig2}
\par\addvspace{\medskipamount}
\end{inlineresultsfigure}

During sampling, force-field-informed gradients adjust strained bonds and close non-bonded contacts (Section~\ref{sec:m4}). Across all 262 systems, \textbf{\lingq{} came closest to reference MD in overall local geometry alert rate} among eight prediction methods with full coverage (Fig.~\ref{fig:fig2}b and Table~\ref{tab:local_geometry}). The cohort-balanced rate for \lingq{} was 5.32\% (95\% bootstrap CI, 2.77--8.43\%), 1.65 percentage points above the MD rate of 3.67\% (1.35--6.57\%). Only chirality (5.27\%) and bond angles (0.05\%) triggered alerts in \lingq{} outputs. In the RNADynBench subset, the overall rate was 15.83\% for \lingq{} and 6.71\% for MD, with all \lingq{} alerts involving ribose chirality. Figure~\ref{fig:fig2}c illustrates individual alerts at matched sites. Several checks evaluate properties regularized during sampling.

\input{tables/table2_local_geometry}

We compared aligned ligand distributions and geometric binding-state occupancies across 11 methods on 32 complexes from MISATO~\cite{siebenmorgen2024misato} and 32 from PDBbind (Fig.~\ref{fig:fig2}d,e and Section~\ref{sec:m6}). On MISATO, \lingq{} achieved the lowest errors on all three metrics---median ligand root-mean-Wasserstein distance (RMWD) of 2.06~\AA{}, median joint-PCA $W_2$ of 2.02~\AA{} and mean binding-state occupancy total variation (TV) of 0.087 (0.058 excluding 1BKY)---outperforming BioKinema (2.36~\AA{}, 2.22~\AA{} and 0.118). On PDBbind, \lingq{} likewise achieved the lowest median ligand RMWD (2.15~\AA{}), joint-PCA $W_2$ (2.13~\AA{}, ahead of BioEmu2 propagation at 2.23 and 2.30~\AA{}) and mean occupancy TV (0.093 versus 0.096 for BioKinema).

In the nucleic-acid evaluation, eight configurations covered the same 30 structured RNAs from RNADynBench (Fig.~\ref{fig:fig2}f and Table~\ref{tab:unified_benchmark}). \lingq{} reduced C1$'$ RMSF mean absolute error to 1.25~\AA{} compared with 2.97~\AA{} for BioEmu2 propagation and lowered reference-MD principal-component $W_2$ from 5.09 to 3.70~\AA{}. At the individual-system level, \lingq{} outperformed BioEmu2 propagation on 28 of 30 RNAs in fluctuation amplitude and 20 of 30 in collective conformational spread.

To assess temporal dynamics across 262 matched systems, we compared multi-lag mean-square displacement (MSD) scaling and principal-component autocorrelation (ACF) decay against reference MD (Fig.~\ref{fig:fig3}a,b, Table~\ref{tab:matched_temporal} and Section~\ref{sec:m6}). Across the 262 systems shared with BioEmu2 propagation, \lingq{} achieved lower pooled mean MSD error (0.495 versus 35.89) and ACF error (0.2392 versus 0.2519), and ranked first among calibrated trajectory methods in four of five cohorts for both MSD (mdCATH 0.484, ATLAS 0.495, RNADynBench 0.372 and MISATO 0.542; PDBbind 0.591 versus 0.415 for BioEmu2 propagation) and ACF (all cohorts except ATLAS, 0.2358 versus 0.2189), whereas uncalibrated independent draws showed substantially higher saved-order ACF errors (0.3803 for AlphaFold~3 and 0.3919 for BioEmu2 equilibrium across the same 262 systems).

On the 80-ps MISATO cohort---below the recommended 1--1,000~ns lag range of BioEmu2 propagation~\cite{microsoftBioEmu2Propagation}, where three outlier complexes inflated its mean MSD error to 289 (Section~\ref{sec:m6})---\lingq{} also retained a lower median MSD error (0.551 versus 0.644).

Trajectory case studies illustrate how global and local dynamics compare over hundreds of nanoseconds (Fig.~\ref{fig:fig3}c,d). In calpain domain~VI (1ALW; 475 frames), low whole-protein C$\alpha$ MSD and ACF errors (0.125 and 0.147) coexisted with a larger local MSD error on the mobile EF5 motif (0.501; ACF 0.166), showing how global averages can mask segment-scale amplitude differences. In daunomycin-bound LmrR (3F8F), both reference MD and \lingq{} captured pocket-mouth expansion between 45--68 and 215--238~ns, with median width increases of 12.8 and 9.7~\AA{}, respectively.

\begin{inlineresultsfigure}{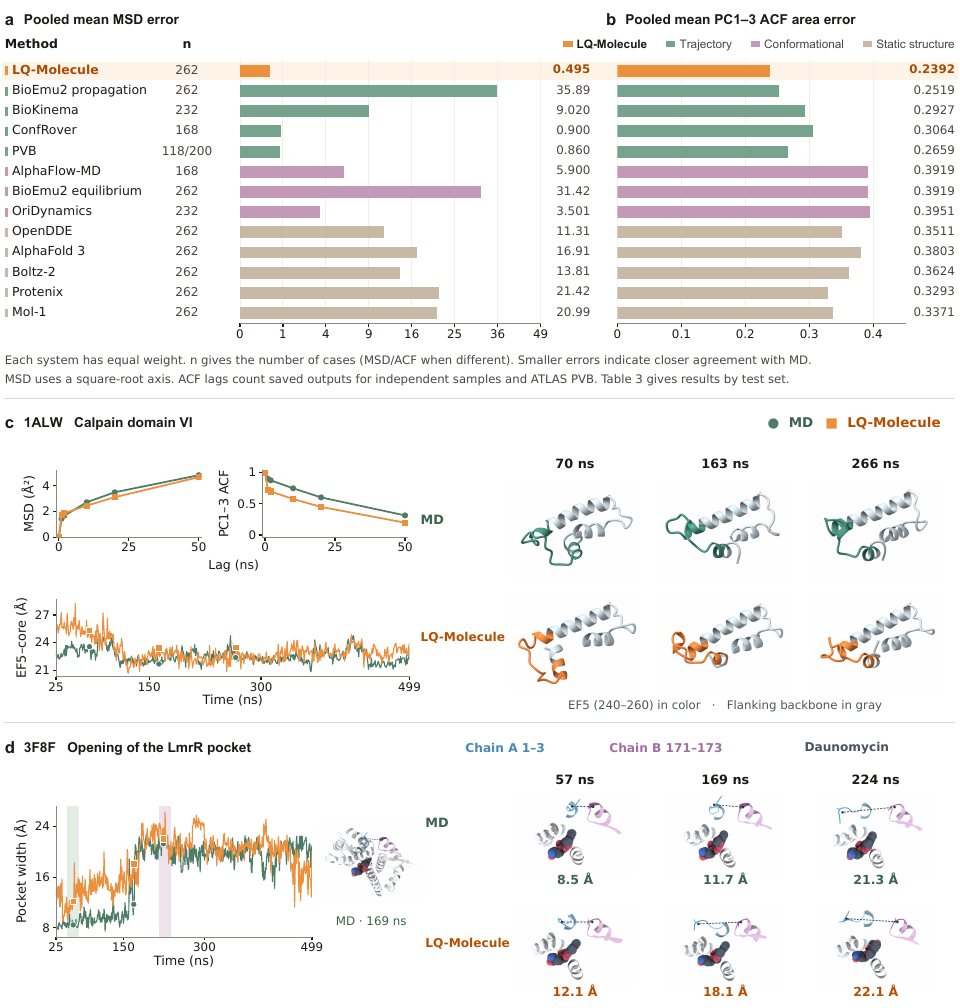}
\caption[Motion and correlation across five matched test sets.]{\figurecaptiontitle{Motion and correlation across five matched test sets.}
\textbf{a,b}, Bars give pooled means across the five test sets, with equal weight for each of the $n$ systems with a complete multi-lag MSD error (a) or normalized ACF area error for the first three reference principal components (b). The MSD axis uses a square-root scale and the ACF axis is linear. Table~\ref{tab:matched_temporal} reports means by test set. For ACF, lags measure elapsed time in calibrated trajectories and count saved outputs for independent samples and ATLAS PVB. The reference MD interval is 80~ps for MISATO and 1~ns elsewhere. PVB covers 118 systems for MSD and 200 for ACF. Independent-sample ACF uses 86 mdCATH and 82 ATLAS systems. NeuralMD-SDE supplies only ligand coordinates.
\textbf{c}, Whole-protein C$\alpha$ MSD and mean PC ACF for calpain domain VI (1ALW). The lower trace follows the distance between the EF5 (residues 240--260) and core (110--225) centroids over 25--499~ns. Markers identify the paired EF5 views at 70, 163 and 266~ns. Green denotes MD and orange denotes \lingq{} in c and d.
\textbf{d}, Pocket width in daunomycin-bound LmrR (3F8F), measured between the C$\alpha$ centroids of two three-residue segments at the pocket mouth. Shading marks 45--68 and 215--238~ns, between which the median width increased by 12.8~\AA{} in MD and 9.7~\AA{} in \lingq{}. Labels give the width of each snapshot at 57, 169 and 224~ns.}
\label{fig:fig3}
\par\addvspace{\medskipamount}
\end{inlineresultsfigure}

\input{tables/table3_matched_temporal}

%% file: tables/benchmark_style.tex
\definecolor{LilyHeading}{HTML}{4E6D58}
\definecolor{LilyInk}{HTML}{302D2B}
\definecolor{LilyMuted}{HTML}{635C55}
\definecolor{LilyRule}{HTML}{CFC5B6}
\definecolor{LilyPaper}{HTML}{FCFBF8}
\definecolor{BenchmarkTrajectory}{HTML}{75A38E}
\definecolor{BenchmarkConformation}{HTML}{C29AB8}
\definecolor{BenchmarkStatic}{HTML}{C8B9A6}
\definecolor{BenchmarkHeader}{HTML}{E1EDE7}
\definecolor{BenchmarkHighlight}{HTML}{FDF3E6}
\definecolor{BenchmarkModelInk}{HTML}{A84B05}
\newcommand{\benchmarkcount}[1]{{\normalfont\sffamily\fontsize{7.5}{9}\selectfont ($n{=}#1$)}}
\newcommand{\benchmarkbest}[1]{\underline{\textbf{#1}}}
\newcommand{\benchmarkmodel}{\textcolor{BenchmarkModelInk}{\textbf{\lingq{}}}}
\newcommand{\benchmarkspanner}[1]{\textcolor{LilyHeading}{\textbf{#1}}}
\newcolumntype{Y}{>{\raggedleft\arraybackslash}X}
\newcolumntype{M}{>{\raggedright\arraybackslash}p{92pt}}
\newenvironment{benchmarkvalues}{%
  \begingroup\colorlet{GroupInk}{LilyInk}\colorlet{GroupRule}{LilyRule}\colorlet{GroupTableRule}{LilyMuted!72!LilyPaper}\color{LilyInk}\sffamily\fontsize{8.8}{10.5}\selectfont
  \setlength{\tabcolsep}{.95pt}%
  \setlength{\heavyrulewidth}{.8pt}%
  \setlength{\lightrulewidth}{.45pt}%
  \renewcommand{\arraystretch}{1.12}%
}{\endgroup}
\makeatletter
\newcommand*{\benchmarkband}[2]{\noalign{\vbox to 0pt{%
  \color{#1}\hrule width\linewidth
    height\dimexpr(\ht\@arstrutbox+\dp\@arstrutbox)*#2\relax\vss}}}
\makeatother
\newcommand{\benchmarkhead}[1]{\specialrule{.6pt}{0pt}{0pt}\benchmarkband{BenchmarkHeader}{#1}}
\newcommand{\benchmarkheadrule}{\specialrule{.35pt}{0pt}{2pt}}
\newcommand{\benchmarkhighlight}{\benchmarkband{BenchmarkHighlight}{1}}
\newcommand{\benchmarkgroup}[3]{%
  \multicolumn{#1}{@{}l}{\textcolor{#2}{\rule{2.2pt}{6.3pt}}\hspace{3.5pt}%
  \textcolor{LilyMuted}{\textit{#3}}}\\[-.4pt]}
\newenvironment{benchmarknotes}{%
  \par\vspace{.4em}\begin{minipage}{\linewidth}%
  \colorlet{GroupInk}{LilyMuted}\raggedright\color{LilyMuted}\sffamily\fontsize{8.3}{10.2}\selectfont
}{\end{minipage}}

\newenvironment{benchmarktable}{%
  \par\addvspace{\medskipamount}\noindent\begin{minipage}{\linewidth}%
  \captionsetup{type=table,position=top}%
}{\end{minipage}\par\addvspace{\medskipamount}}

%% file: tables/table1_unified_benchmark.tex
\begin{benchmarktable}
\centering
\caption{Protein flexibility, ligand ensembles and nucleic-acid motion. Values summarize 262 matched test systems. Arrows indicate the preferred direction.}
\label{tab:unified_benchmark}
\begin{benchmarkvalues}
\setlength{\tabcolsep}{2.4pt}
\begin{tabularx}{\linewidth}{@{\hspace{2pt}}>{\raggedright\arraybackslash}X*{10}{r}@{\hspace{2pt}}}
\benchmarkhead{2}
& \makebox[0pt][r]{\benchmarkspanner{mdCATH}\,\benchmarkcount{86}}
& \makebox[42pt][l]{\benchmarkspanner{ATLAS}\,\benchmarkcount{82}}
& \multicolumn{3}{c}{\benchmarkspanner{MISATO}\,\benchmarkcount{32}}
& \multicolumn{3}{c}{\benchmarkspanner{PDBbind}\,\benchmarkcount{32}}
& \multicolumn{2}{c}{\benchmarkspanner{RNADynBench}\,\benchmarkcount{30}}\\
\textbf{Method} & $\symbfit{\rho}\,\uparrow$ & $\symbfit{\rho}\,\uparrow$
& \textbf{RMWD}$\,\downarrow$ & $\symbfit{W}_{\symbf{2}}\,\downarrow$ & \textbf{TV}$\,\downarrow$
& \textbf{RMWD}$\,\downarrow$ & $\symbfit{W}_{\symbf{2}}\,\downarrow$ & \textbf{TV}$\,\downarrow$
& \textbf{RMSF MAE}$\,\downarrow$ & \textbf{PCA} $\symbfit{W}_{\symbf{2}}\,\downarrow$\\
\benchmarkheadrule
\benchmarkgroup{11}{BenchmarkTrajectory}{Trajectory prediction}
\benchmarkhighlight
\benchmarkmodel & \benchmarkbest{0.860} & \benchmarkbest{0.838} & \benchmarkbest{2.06} & \benchmarkbest{2.02} & \benchmarkbest{0.087} & \benchmarkbest{2.15} & \benchmarkbest{2.13} & \benchmarkbest{0.093} & \benchmarkbest{1.25} & \benchmarkbest{3.70} \\
BioEmu2 propagation & 0.808 & 0.678 & 3.64 & 3.61 & 0.226 & 2.23 & 2.30 & 0.139 & 2.97 & 5.09 \\
BioKinema & 0.852 & 0.811 & 2.36 & 2.22 & 0.118 & 3.01 & 3.05 & 0.096 & -- & -- \\
ConfRover & 0.744 & 0.697 & -- & -- & -- & -- & -- & -- & -- & -- \\
MDGen & 0.675 & 0.351 & -- & -- & -- & -- & -- & -- & -- & -- \\
PVB & 0.407 & 0.058 & 3.72 & 3.70 & 0.188 & 21.61 & 21.54 & 0.774 & -- & -- \\
\addlinespace[2.5pt]
\benchmarkgroup{11}{BenchmarkConformation}{Conformational sampling}
AlphaFlow-MD & 0.661 & 0.559 & -- & -- & -- & -- & -- & -- & -- & -- \\
BioEmu2 equilibrium & 0.773 & 0.562 & 10.87 & 9.76 & 0.409 & 6.23 & 6.44 & 0.268 & 5.59 & 6.54 \\
OriDynamics & 0.770 & 0.776 & 4.23 & 4.20 & 0.156 & 2.85 & 2.87 & 0.130 & -- & -- \\
\addlinespace[2.5pt]
\benchmarkgroup{11}{BenchmarkStatic}{Static structure prediction}
OpenDDE & 0.566 & 0.548 & 8.12 & 8.20 & 0.331 & 4.80 & 4.83 & 0.258 & 3.79 & 6.43 \\
AlphaFold 3 & 0.560 & 0.565 & 4.98 & 5.21 & 0.301 & 4.05 & 4.09 & 0.199 & 3.94 & 5.80 \\
Boltz-2 & 0.591 & 0.600 & 6.66 & 6.77 & 0.307 & 4.28 & 4.34 & 0.225 & 3.51 & 5.79 \\
Protenix & 0.555 & 0.542 & 8.66 & 8.57 & 0.329 & 3.69 & 3.72 & 0.197 & 4.77 & 5.62 \\
Mol-1 & 0.479 & 0.583 & 7.48 & 7.84 & 0.346 & 3.67 & 3.70 & 0.199 & 4.49 & 5.70 \\
\bottomrule
\end{tabularx}
\end{benchmarkvalues}

\begin{benchmarknotes}
Bold, underlined values mark the best prediction in each column among methods evaluated on the same cohort. Tied values share the mark.\par
Spearman's $\rho$ ranks mean C$\alpha$ RMSF across 86 mdCATH and 82 ATLAS proteins. Ligand root-mean-Wasserstein distance (RMWD) and joint PCA Wasserstein distance ($W_2$) are medians in \AA. Binding-state occupancy TV is a mean over 32 complexes in each dataset. RNADynBench columns give mean C1$'$ RMSF absolute error and mean $W_2$ on the first two reference MD principal components, both in \AA. Dashes indicate unavailable comparisons.
\end{benchmarknotes}
\end{benchmarktable}

%% file: tables/table2_local_geometry.tex
\begin{benchmarktable}
\centering
\caption{Local geometry alerts across 262 proteins, protein–ligand complexes and RNAs. Any gives the percentage of outputs with at least one alert (Fig.~\ref{fig:fig2}b). An output can trigger alerts of more than one type.}
\label{tab:local_geometry}
\begin{benchmarkvalues}
\begin{tabularx}{\linewidth}{@{\hspace{2pt}}M*{8}{Y}@{\hspace{2pt}}}
\benchmarkhead{2}
& & \multicolumn{7}{c}{\benchmarkspanner{Local geometry alert rate} \textcolor{LilyHeading}{(\%)}}\\
\raisebox{.55\baselineskip}[0pt][0pt]{\textbf{Method}} &
\raisebox{.55\baselineskip}[0pt][0pt]{\textbf{Systems}} &
\textbf{Any}$\,\downarrow$ & \textbf{Bond} & \textbf{Angle} & \textbf{Intra} &
\textbf{Inter} & \textbf{Chiral} & \textbf{Plane}\\
\benchmarkheadrule
Reference MD & 262 & 3.67 & 0 & 0.03 & 0 & 0 & 3.17 & 0.65 \\
\midrule
\benchmarkgroup{9}{BenchmarkTrajectory}{Trajectory prediction}
\benchmarkhighlight
\benchmarkmodel & 262 & \benchmarkbest{5.32} & \benchmarkbest{0} & \benchmarkbest{0.05} & \benchmarkbest{0} & \benchmarkbest{0} & \benchmarkbest{5.27} & \benchmarkbest{0} \\
BioEmu2 propagation & 262 & 24.16 & 9.52 & 14.30 & 3.43 & 4.21 & 10.38 & 2.11 \\
BioKinema & 232 & 26.40 & 11.71 & 17.18 & 1.56 & 0.70 & 7.53 & 0.96 \\
ConfRover & 168 & 100 & 100 & 100 & 81.22 & -- & 0 & 35.33 \\
MDGen & 168 & 97.43 & 87.33 & 75.92 & 84.52 & -- & 0 & 22.31 \\
PVB & 232 & 99.88 & 51.93 & 83.14 & 0.05 & 0 & 99.83 & 53.84 \\
\addlinespace[2.5pt]
\benchmarkgroup{9}{BenchmarkConformation}{Conformational sampling}
AlphaFlow-MD & 168 & 94.25 & 92.70 & 64.72 & 19.79 & -- & 0 & 6.08 \\
BioEmu2 equilibrium & 262 & 30.09 & 11.20 & 17.31 & 4.02 & 2.49 & 14.41 & 2.97 \\
OriDynamics & 232 & 99.45 & 91.66 & 98.43 & 34.59 & 1.27 & 25.77 & 28.13 \\
\addlinespace[2.5pt]
\benchmarkgroup{9}{BenchmarkStatic}{Static structure prediction}
OpenDDE & 262 & 14.08 & 4.17 & 6.59 & 1.08 & 3.85 & 5.59 & 0.37 \\
AlphaFold 3 & 262 & 29.79 & 16.27 & 13.68 & 5.27 & 2.76 & 7.97 & 0.37 \\
Boltz-2 & 262 & 21.44 & 4.53 & 8.14 & 4.57 & 2.93 & 8.62 & 0.14 \\
Protenix & 262 & 41.17 & 29.42 & 17.46 & 5.93 & 4.49 & 5.96 & 0.33 \\
Mol-1 & 262 & 27.21 & 18.96 & 20.79 & 2.06 & 3.89 & 6.32 & 0.02 \\
\bottomrule
\end{tabularx}
\end{benchmarkvalues}

\begin{benchmarknotes}
Bold, underlined values mark the lowest rate in each column among the eight prediction methods evaluated on all 262 systems. All tied minima are marked. Reference MD provides the baseline.\par
Any excludes Lennard--Jones repulsion. Rates average systems within each cohort, then weight eligible cohorts equally. The benchmark comprises 86 mdCATH, 82 ATLAS, 32 MISATO, 32 PDBbind and 30 RNADynBench systems. Rows with 232 systems cover the four protein and complex cohorts. Rows with 168 cover the two protein monomer cohorts. Bond and Angle flag deviations from matched MD medians (length outside 0.8--1.2 times the median or angle differing by more than 0.35 rad). Intra and Inter flag heavy atoms less than 1~\AA{} apart within or between covalent components, excluding pairs within three bonds. Inter requires multiple components. Chiral flags inversion at assigned carbon stereocentres, including ribose C1$^{\prime}$--C4$^{\prime}$ in RNA. Plane applies only to peptides and flags dihedrals more than $45^\circ$ from both \emph{cis} and \emph{trans}.
\end{benchmarknotes}
\end{benchmarktable}

%% file: tables/table3_matched_temporal.tex
\begin{benchmarktable}
\centering
\caption{Motion and correlation across 262 matched test systems. Lower values indicate closer agreement with reference MD.}
\label{tab:matched_temporal}
\begin{benchmarkvalues}
\begin{tabularx}{\linewidth}{@{\hspace{2pt}}M*{10}{Y}@{\hspace{2pt}}}
\benchmarkhead{2}
& \multicolumn{2}{c}{\benchmarkspanner{mdCATH}\,\benchmarkcount{86}}
& \multicolumn{2}{c}{\benchmarkspanner{ATLAS}\,\benchmarkcount{82}}
& \multicolumn{2}{c}{\benchmarkspanner{RNADynBench}\,\benchmarkcount{30}}
& \multicolumn{2}{c}{\benchmarkspanner{MISATO}\,\benchmarkcount{32}}
& \multicolumn{2}{c}{\benchmarkspanner{PDBbind}\,\benchmarkcount{32}}\\
\raisebox{.55\baselineskip}[0pt][0pt]{\textbf{Method}}
& \textbf{MSD}$\,\downarrow$ & \textbf{ACF}$\,\downarrow$
& \textbf{MSD}$\,\downarrow$ & \textbf{ACF}$\,\downarrow$
& \textbf{MSD}$\,\downarrow$ & \textbf{ACF}$\,\downarrow$
& \textbf{MSD}$\,\downarrow$ & \textbf{ACF}$\,\downarrow$
& \textbf{MSD}$\,\downarrow$ & \textbf{ACF}$\,\downarrow$\\
\benchmarkheadrule
\benchmarkgroup{11}{BenchmarkTrajectory}{Trajectory prediction}
\benchmarkhighlight
\benchmarkmodel & \benchmarkbest{0.484} & \benchmarkbest{0.2345} & \benchmarkbest{0.495} & 0.2358 & \benchmarkbest{0.372} & \benchmarkbest{0.2344} & \benchmarkbest{0.542} & \benchmarkbest{0.2620} & 0.591 & \benchmarkbest{0.2421} \\
BioEmu2 propagation & 0.655 & 0.2618 & 0.547 & \benchmarkbest{0.2189} & 0.918 & 0.2929 & 289 & 0.2747 & \benchmarkbest{0.415} & 0.2485 \\
BioKinema & 0.765 & 0.2809 & 1.510 & 0.2966 & -- & -- & 56.9 & 0.3306 & 2.539 & 0.2762 \\
ConfRover & 0.713 & 0.3393 & 1.096 & 0.2718 & -- & -- & -- & -- & -- & -- \\
PVB & 0.928 & 0.2554 & -- & 0.2672 & -- & -- & 0.678 & 0.2910 & -- & -- \\
\addlinespace[2.5pt]
\benchmarkgroup{11}{BenchmarkConformation}{Conformational sampling}
AlphaFlow-MD & 3.556 & 0.4074 & 8.359 & 0.3757 & -- & -- & -- & -- & -- & -- \\
BioEmu2 equilibrium & 4.208 & 0.4074 & 7.215 & 0.3787 & 19.5 & 0.3816 & 133 & 0.4121 & 76.2 & 0.3736 \\
OriDynamics & 1.286 & 0.4089 & 1.403 & 0.3836 & -- & -- & 11 & 0.4153 & 7.335 & 0.3670 \\
\addlinespace[2.5pt]
\benchmarkgroup{11}{BenchmarkStatic}{Static structure prediction}
OpenDDE & 1.724 & 0.3705 & 4.020 & 0.3301 & 6.918 & 0.3543 & 22.8 & 0.3620 & 48.4 & 0.3386 \\
AlphaFold 3 & 2.912 & 0.4068 & 3.727 & 0.3644 & 7.663 & 0.3720 & 72.2 & 0.3736 & 41.6 & 0.3640 \\
Boltz-2 & 1.529 & 0.3713 & 7.342 & 0.3405 & 5.522 & 0.3672 & 55.2 & 0.4028 & 29.7 & 0.3491 \\
Protenix & 1.946 & 0.3466 & 5.231 & 0.3011 & 10.8 & 0.3205 & 106 & 0.3676 & 40.1 & 0.3255 \\
Mol-1 & 1.789 & 0.3528 & 3.483 & 0.3090 & 15.3 & 0.3546 & 95.8 & 0.3577 & 48 & 0.3300 \\
\bottomrule
\end{tabularx}
\end{benchmarkvalues}
\begin{benchmarknotes}
Bold, underlined values mark the lowest error in each column among ordered trajectory methods evaluated on the same systems, atoms and time grid. Tied minima share the mark.\par
MSD is the multi-lag relative root-mean-square error in mean-square displacement. ACF is the normalized autocorrelation area error across the first three reference principal components. Both errors are dimensionless. Each reported value is the equally weighted mean over all systems in its dataset. For each complex, the protein, pocket and ligand errors receive equal weight, and all three regions are required. The reference interval is 80~ps on MISATO and 1~ns on the other datasets.\par
\smallskip For independent draws, MSD uses twice the coordinate variance. ACF uses the saved output order. Files from separate seeds are ordered by seed and native output number. For Boltz-2 this number gives the confidence rank within each seed. ATLAS PVB also uses output index because its physical interval is unresolved. Dashes mark missing or incomplete coverage.
\end{benchmarknotes}
\end{benchmarktable}

%% file: sections/results/r3_physics_wetlab.tex
\subsection{Conformational sampling and experimental observables}
\label{sec:r3}

Beyond matched simulation benchmarks, we evaluated how efficiently \lingq{} explores held-out conformational basins and how generated ensembles compare with experimental observables in solution and crystals (Fig.~\ref{fig:fig4}; Section~\ref{sec:m7}). Across 16 complexes at matched mean reference-grid coverage (Fig.~\ref{fig:fig4}a), 16 \lingq{} seeds (320 conformations initialized from existing MD history) covered 60.94\% of held-out MD cells in a median of 3.25~min, compared with 61.14\% across three explicit-water PME runs totaling 70~ns (600 conformations in 144.72~min including system preparation; mean coverage difference $-0.20$ percentage points, 95\% bootstrap interval $-11.99$ to $+10.50$). The median paired PME-to-\lingq{} runtime ratio was \textbf{43.47} (95\% bootstrap interval 38.50 to 49.78), noting differences in job hardware and preparation scope (Section~\ref{sec:m7}).

Testing multi-step pocket-size transitions across 15 held-out complexes revealed clear kinetic scope limits: only six complexes exhibited at least five bidirectional transitions for both methods, and ordered \lingq{} trajectories did not improve closure error over within-segment shuffles (3-ns mean error 0.347 versus 0.279 shuffled and 0.276 for reference MD; Fig.~\ref{fig:fig4}a). Across 13 complexes, however, pocket fluctuation profiles correlated strongly with explicit-water MD ($r = 0.78$, versus $0.83$ between two reference MD windows).

At protein--ligand interfaces, generated ensembles improved endpoint polar-pair separations over fixed starting poses across 471 chemically matched pairs in 23 complexes (median within-complex $W_1$ change $-0.080$~\AA{}, 95\% bootstrap interval $-0.161$ to $-0.007$; $+0.014$~\AA{} relative to Amber19/TIP4P-Ew; Fig.~\ref{fig:fig4}b), and expanding from one to eight seeds reduced joint pocket-radius/ligand-displacement TV across 31 complexes from 0.719 to 0.656 (Fig.~\ref{fig:fig4}c).

\begin{inlineresultsfigure}{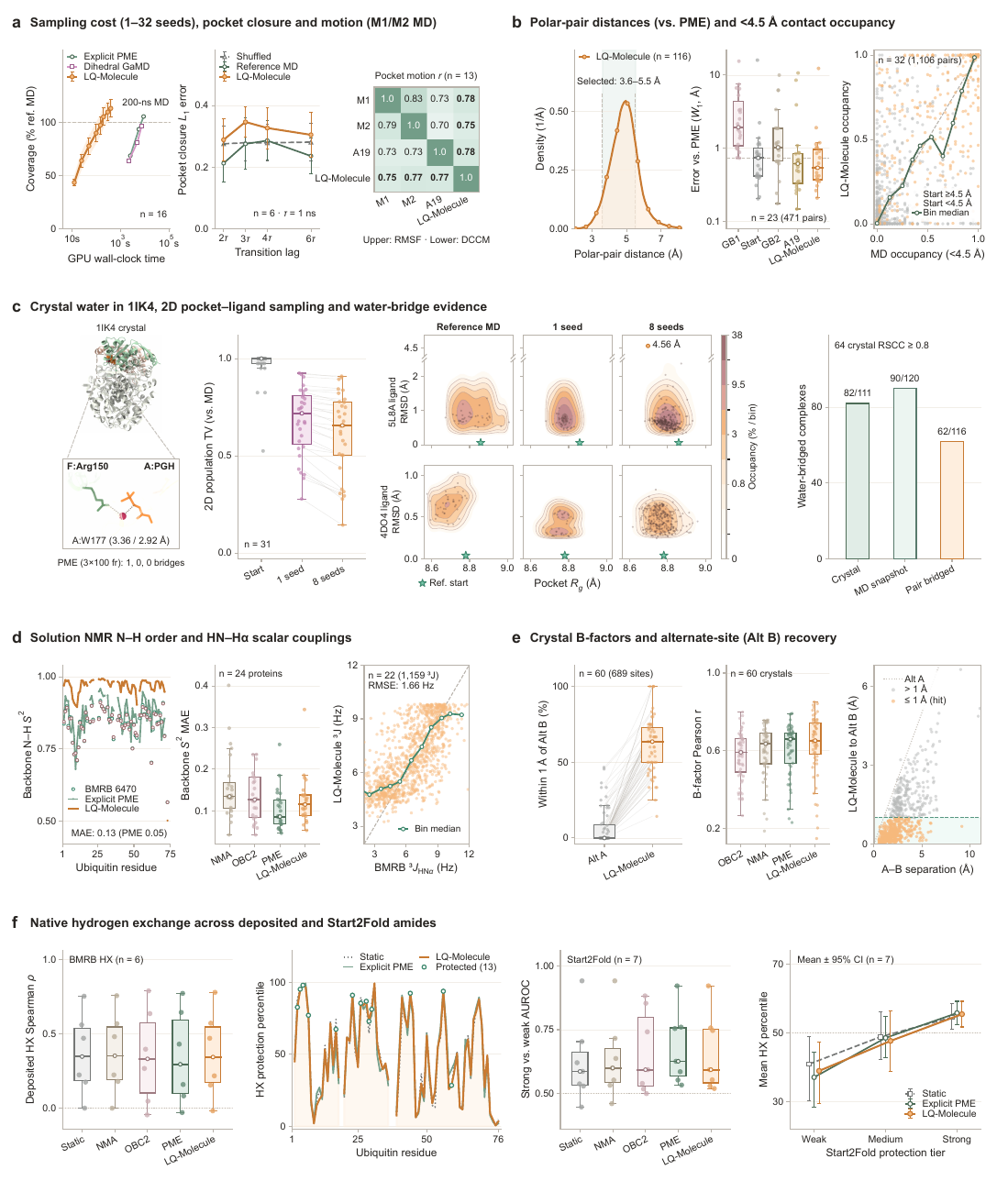}
\caption[Conformational sampling and comparison with experimental observables.]{\figurecaptiontitle{Conformational sampling and comparison with experimental observables.}
\textbf{a}, Single-GPU runtime and held-out coverage in 16 complexes (1--32 seeds for \lingq{}). The 200-ns reference covers 57.91\% of held-out cells; the shaded band shows one paired standard error. Transition curves show mean two-state pocket closure $L_1$ error and its standard error across six complexes, with 512 within-segment shuffles of the model trajectory per complex and lag. The matrix shows pocket RMSF (upper) and DCCM (lower) Pearson correlations ($r$) in 13 complexes; M1 and M2 are reference MD windows, and A19 denotes Amber19/TIP4P-Ew.
\textbf{b}, Pooled \lingq{} candidate polar-pair distances in 116 MISATO complexes (shaded window, 3.6--5.5~\AA{}), 1-Wasserstein ($W_1$) errors relative to PME for 471 chemically matched pairs in 23 complexes (dashed line, starting-pose median), and contact fractions within 4.5~\AA{} for 1,106 pairs in 32 complexes colored by initial separation (orange, $<4.5$~\AA{}; gray, $\ge 4.5$~\AA{}; solid curve, binned median). GB1 and GB2 use OBC solute/solvent dielectric constants of 1/78.5 and 2/80.
\textbf{c}, The 1IK4 crystal water site (F:Arg150, water A:W177 and ligand A:PGH, with explicit-water PME bridge counts across three 100-frame runs), two-dimensional pocket--ligand occupancy total variation (TV) distances relative to reference MD in 31 complexes, and two example landscapes (5L8A and 4DO4). Contours show the percentage of frames per bin within each system and sampling condition, overlaid with sampled frames (40 MD, 40 single-seed and 320 eight-seed frames per system). Green stars mark reference MD starting coordinates; the upper axis segment for 5L8A shows one eight-seed frame at 4.56~\AA{}. The three bars (Crystal, MD snapshot and Pair bridged) count water-bridged complexes with crystal bridge geometry (64 with crystal water $\mathrm{RSCC} \ge 0.8$), a bridge in an explicit-water MD snapshot, or a selected candidate pair bridged in that snapshot.
\textbf{d}, Ubiquitin backbone N--H order parameters ($S^2$, BMRB 6470; open circles show two deposited lists, with gaps at prolines and unassigned amides), backbone $S^2$ mean absolute errors across 24 proteins and 30 lists, and $^3J_{\mathrm{HN}\alpha}$ scalar couplings across 22 proteins (1,159 sites; solid curve, binned median).
\textbf{e}, Recovery of alternate crystal positions within 1~\AA{} of Alt~B (689 sites), crystallographic B-factor Pearson correlations, and per-site closest \lingq{} distances to Alt~B versus A--B separation across 60 crystals.
\textbf{f}, Deposited hydrogen-exchange (HX) protection-factor Spearman correlations in six BMRB proteins, native ubiquitin HX protection percentiles (open circles mark 13 Start2Fold strongly protected amides; gaps at prolines), strong-versus-weak HX protection AUROC across seven Start2Fold proteins (eight conditions), and mean HX percentiles across protection tiers (mean $\pm$ 95\% protein-bootstrap intervals). Boxes show medians (open circles) and quartiles; whiskers reach the most extreme observations within 1.5 interquartile ranges.}
\label{fig:fig4}
\par\addvspace{\medskipamount}
\end{inlineresultsfigure}

Nonetheless, solute endpoint distances alone do not establish explicit water bridging, as illustrated by crystal water W177 in 1IK4, where explicit-water PME runs recorded almost no persistent canonical bridges (1, 0 and 0 frames per 100 saved frames; Section~\ref{sec:m7}).

Comparisons with solution NMR measurements distinguished backbone libration from dihedral-angle averaging (Fig.~\ref{fig:fig4}d). Across 24 proteins, backbone N--H order-parameter ($S^2$) MAE for \lingq{} (0.125) improved over implicit-solvent OBC2 (0.146) while trailing explicit-water PME (0.102), whereas across 1,159 $^3J_{\mathrm{HN}\alpha}$ couplings in 22 proteins, \lingq{} significantly reduced static-structure RMSE (median paired difference $-0.249$~Hz, 95\% bootstrap interval $-0.421$ to $-0.039$~Hz) and matched PME (lower error in 11/22 proteins; median difference $+0.004$~Hz).

Initialized from conformer~A across 60 crystals (689 sites; Fig.~\ref{fig:fig4}e and Section~\ref{sec:m7}), 200 \lingq{} samples approached within 1~\AA{} of withheld conformer~B at a median of 63.64\% of sites, while native Start2Fold~\cite{pancsa2016start2fold} strong-versus-weak hydrogen-exchange discrimination remained comparable to the static structure (median AUROC 0.593 versus 0.587; 0.626 for PME; Fig.~\ref{fig:fig4}f). These comparisons identify where generated ensembles improve on static structures and where discrete hydration requires explicit-solvent analysis.

%% file: sections/results/r4_bridges_retrodiction.tex
\subsection{Conditional inference of biomolecular dynamics across time}
\label{sec:r4}

Conditioning both endpoints of a rollout window through residual bridge modules on the frozen trunk enables collective-variable-free all-atom transition-path generation while leaving forward dynamics unchanged (Section~\ref{sec:m5}). Across 10 two-state proteins ($K=5$ paths per method) and 36 protein--ligand bridge cases ($K=1$; Section~\ref{sec:m5}), \lingq{} achieved 97.4\% clash-free frames compared with frequent heavy-atom clashes in ConfRover-Interp (Fig.~\ref{fig:fig5}a, left), while lowering mean binding-pocket pathway error (0.95 versus 1.10~\AA{} for BioKinema) and ligand co-motion error (1.66 versus 1.87~\AA{} for BioKinema and 1.90~\AA{} for C$\alpha$-steered MD; Fig.~\ref{fig:fig5}a, middle). Notably, generated bridges recovered withheld crystallographic intermediates of AdK (PDB 1E4Y, RMSD 0.95~\AA{}) and MBP (PDB 9PGN, 1.83~\AA{}; Fig.~\ref{fig:fig5}a, right; Supplementary Fig.~\ref{fig:supp3}).

\par\addvspace{\medskipamount}
\noindent\begin{minipage}{\linewidth}
  \captionsetup{type=figure,position=bottom,parbox=none}
  \flowingfigurecaption
  {\centering\noindent\includegraphics[width=\linewidth,height=.755\textheight,keepaspectratio]{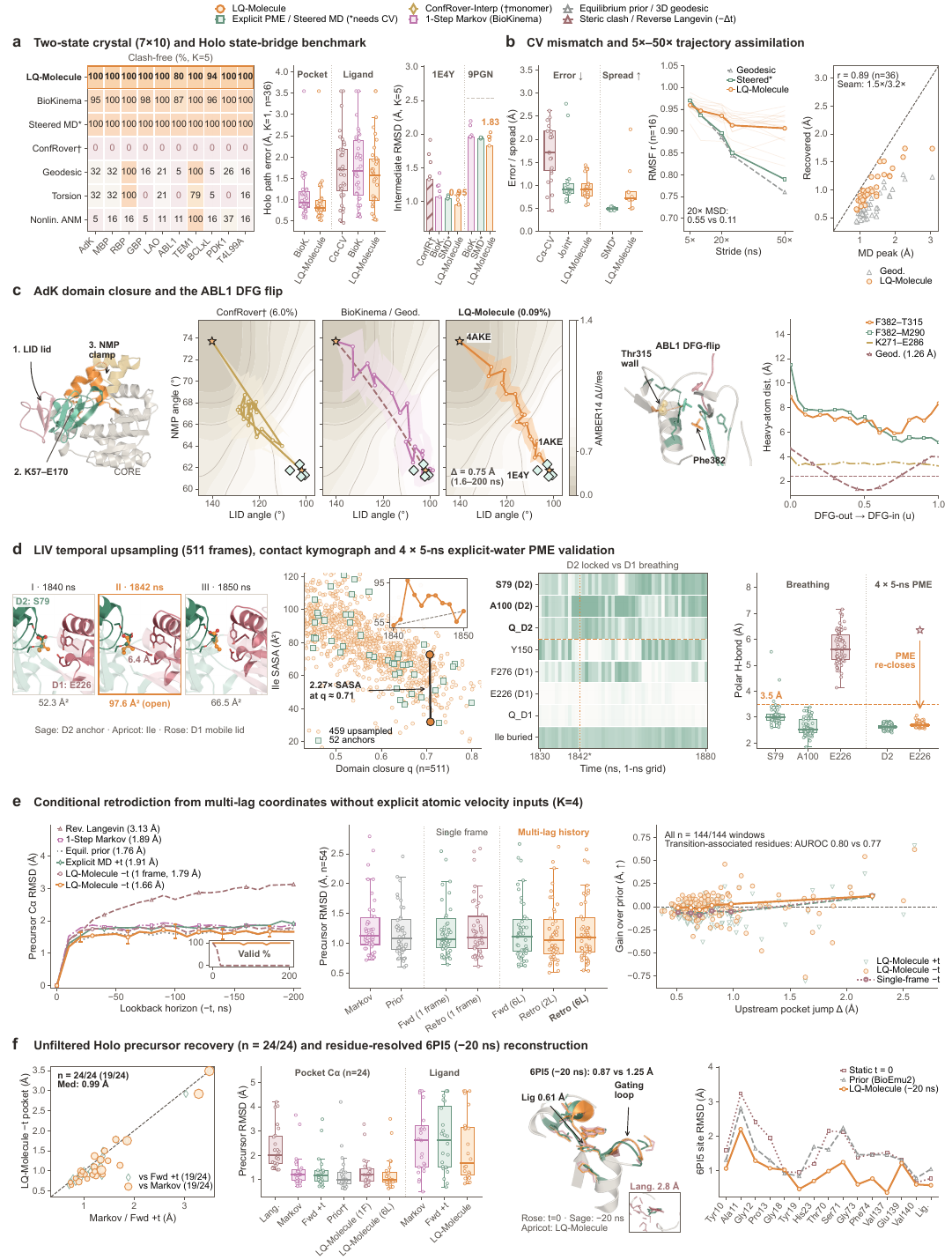}\par}
\caption[Two-endpoint state bridging, sparse trajectory assimilation and conditional retrodiction.]{\figurecaptiontitle{Two-endpoint state bridging, sparse trajectory assimilation and conditional retrodiction.}
\textbf{a}, Clash-free frame fractions for seven methods on 10 two-state proteins ($K=5$, left), pocket and ligand pathway errors for the 36 complex bridge cases ($K=1$, middle), and RMSD to the withheld AdK 1E4Y and MBP 9PGN intermediates ($K=5$, right). \textbf{b}, Controlled Holo CV mismatch, $5\text{--}50\times$ sparse assimilation, and held-out MD interior excursion recovery ($n=36$). \textbf{c}, AdK zippering on an independent $289$-point OpenMM PES ($\tau=1.6\text{--}200\text{ ns}$ tube invariance) and ABL1 DFG-flip clearance past Thr315. \textbf{d}, LIV $1\text{-ns}$ upsampling showing a $2.27\times$ SASA split, $8\times 51$ kymograph, and four independent 5-ns explicit-solvent PME simulations. \textbf{e}, Matched-$K$ ($K=4$) conditional retrodiction over 200~ns without explicit atomic velocity inputs, an ablation testing history-dependent directional information, and unfiltered $144/144$ amplitude scaling. \textbf{f}, Unfiltered $24/24$ Holo precursor recovery, 6PI5 ($-20\text{ ns}$) overlay, and $15$-site gating error spectrum. The pocket comparison labels single-frame conditioning as 1F and six-lag conditioning as~6L.}
  \label{fig:fig5}
\end{minipage}\par\addvspace{\medskipamount}

Conventional steered MD faces a trade-off between unsteered ligand lag (median 1.71~\AA{} when pulling protein C$\alpha$ atoms alone) and suppressed pathway heterogeneity under joint protein--ligand steering, whereas \lingq{} preserved coordinated motion with higher midpoint diversity (0.91 versus 0.50~\AA{}; Fig.~\ref{fig:fig5}b, left). Applied sequentially across 5--50-fold subsampled trajectories, endpoint bridging recovered \textbf{residue-level RMSF with $r=0.91$ against reference MD at a 50-ns observation stride} (Fig.~\ref{fig:fig5}b, middle), recovered peak transient conformational excursions across 36 held-out trajectories ($r=0.89$), and reduced inter-segment seam discontinuities from $3.2\times$ to $1.5\times$ (Fig.~\ref{fig:fig5}b, right).

Mechanistically, AdK open-to-closed bridges (PDB 4AKE $\rightarrow$ 1AKE) projected onto an independent OpenMM AMBER14/GBn2 potential-energy surface (Section~\ref{sec:m7}) tracked low-energy valleys with a 0.09\% clash rate (versus 6.0\% for ConfRover-Interp), resolving an asynchronous sequence in which LID closure precedes K57--E170 salt-bridge formation and NMP closure across 1.6--200~ns horizons (Fig.~\ref{fig:fig5}c; Supplementary Fig.~\ref{fig:supp4}a). At the side-chain scale, ABL1 kinase DFG-flip bridges routed Phe382 around the Thr315 gatekeeper wall without the steric clashes of direct interpolation while restoring the catalytic salt bridge (Fig.~\ref{fig:fig5}c).

Temporal upsampling of a sparsely observed LIV-binding protein trajectory to 1-ns resolution (511 frames) uncovered a transient isoleucine exposure state at 1,842~ns ($\mathrm{SASA}=97.6$~\AA$^2$), producing up to a 2.27-fold ligand SASA difference at matched global domain closure (Fig.~\ref{fig:fig5}d). Interaction analysis showed persistent D2 anchoring via Ser79, Ala100 and Thr102 alongside transient D1 breathing that broke the Glu226--ligand hydrogen bond; four unrestrained 5-ns explicit-solvent PME simulations launched from this reconstructed substate retained bound ligand and spontaneously reclosed Glu226 from 6.36 to 2.68~\AA{}.

Finally, conditioning on multi-lag post-anchor coordinates enables velocity-free precursor retrodiction (Section~\ref{sec:m5}). Whereas a single frame gave symmetric forward and backward errors across 54 activated transitions (1.80 versus 1.79~\AA{}), six-lag conditioning lowered 200-ns precursor error to 1.66~\AA{}---outperforming the equilibrium prior (1.76~\AA{}), single-step Markov model (1.89~\AA{}), forward explicit-solvent MD (1.91~\AA{}) and reverse Langevin integration (3.13~\AA{}) with 99\% stereochemically valid frames and 0.80 transition-residue AUROC across 144 windows (Fig.~\ref{fig:fig5}e). Across 24 protein--ligand complexes, \lingq{} outperformed both Markov and forward baselines in 19 cases, lowering median ligand RMSD from 2.64 to 1.70~\AA{} (pocket median 0.99~\AA{}) and reconstructing 6PI5 20~ns earlier at 0.87~\AA{} pocket and 0.61~\AA{} ligand error (Fig.~\ref{fig:fig5}f).

%% file: sections/results/r5_upstream_drug_discovery.tex
\subsection{Trajectory generation exposes ligand-accessible conformations}
\label{sec:r5}

Starting from closed \emph{apo} structures in the zero-MSA setting~\cite{cimermancic2016cryptosite}, generated receptor conformations accommodated the crystallographic ligand pose with negative AutoDock Vina scores~\cite{trott2010autodock} in six of eight complexes and enabled blind docking with Top-1 RMSDs of 0.35--1.10~\AA{} across the five-complex subset (Fig.~\ref{fig:fig6}a,b; Section~\ref{sec:m8}). Coupled receptor--ligand doorway rollouts further resolved joint pocket gating and ligand accommodation across KRAS G12D--MRTX1133, HSP90 and HIV-1 protease (Fig.~\ref{fig:fig6}c,e): in the eight-target doorway comparison, the top-ranked HSP90 candidate reached a ligand RMSD of 1.37~\AA{} versus 3.93~\AA{} for closed-\emph{apo} docking and 6.84~\AA{} for the MD mean, while HIV-1 protease trajectories tracked flap-gate opening toward the bound reference (Fig.~\ref{fig:fig6}d,e).

Generated motion also provided readouts aligned with experimental kinetics and solution-NMR ensembles (Section~\ref{sec:m9}). In the archived set of 1,380 candidate poses, 300~K rollouts provided a readout alongside static confidence (Fig.~\ref{fig:fig6}f). In the separate SPR dataset of 42 HSP90 inhibitors, the trajectory score correlated with $\log_{10}k_{\mathrm{off}}$ ($\rho=0.445$ before $K_d$ adjustment and $\rho=0.380$ after adjustment; Fig.~\ref{fig:fig6}f). In \emph{apo} MBP~\cite{tang2007open,shen2026twoconformer}, an RDC-admissible intermediate containing a 198.8~\AA$^3$ cavity reduced cross-domain PRE RMSE by 29.2\% relative to solution-NMR intermediate 9PGN~\cite{shen2026twoconformer} under the 84:16 mixture protocol and recurred in all nine continuations (Fig.~\ref{fig:fig6}g).

\par\addvspace{\medskipamount}
\begingroup
  \sbox{\manuscriptimage}{\includegraphics[trim=4bp 0bp 23bp 15bp,clip,width=\linewidth,height=.905\textheight,keepaspectratio]{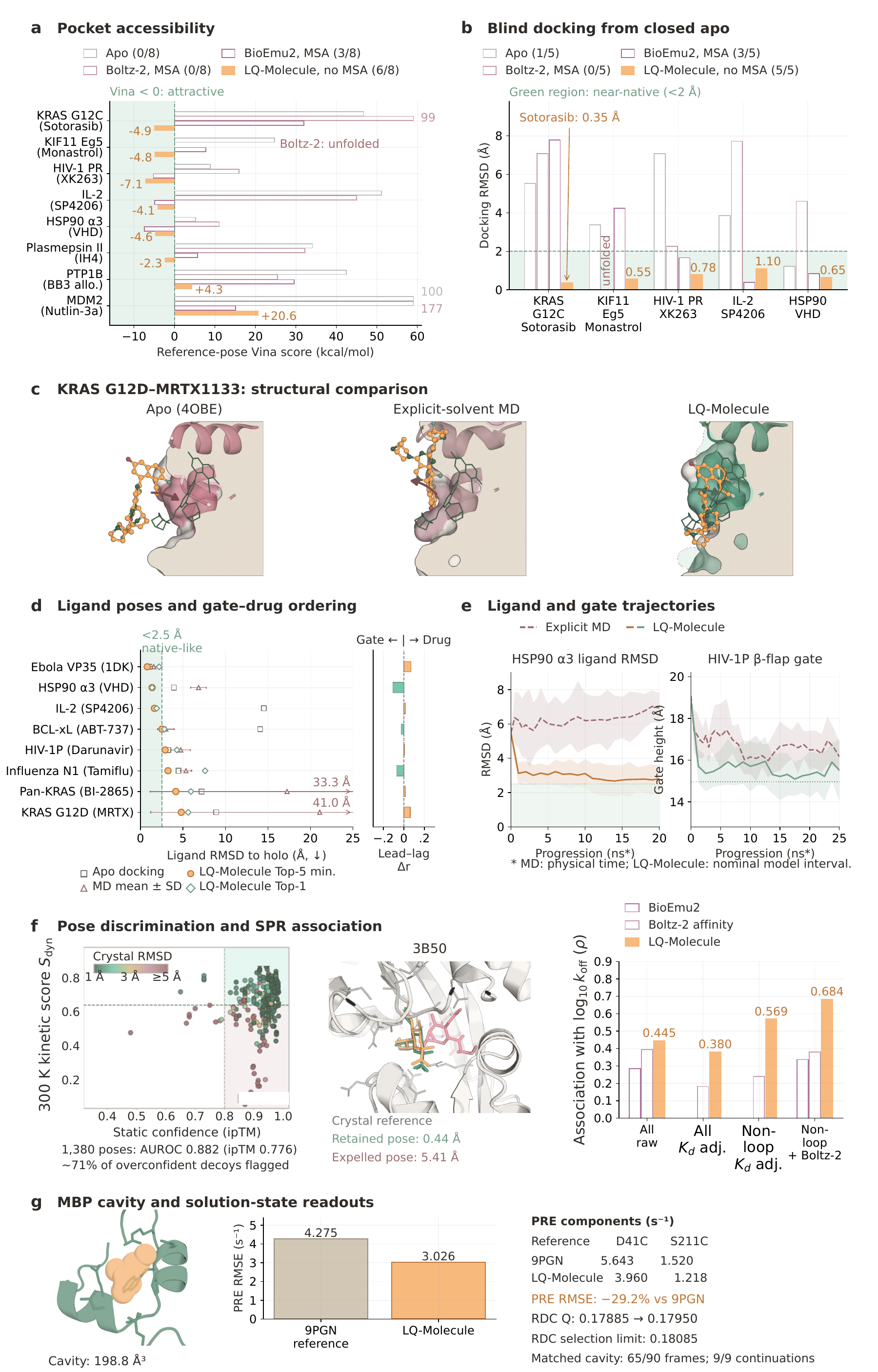}}%
  \Needspace{\dimexpr\ht\manuscriptimage+\dp\manuscriptimage+3\baselineskip\relax}%
  \captionsetup{type=figure,position=bottom,parbox=none}
  \flowingfigurecaption
  {\centering\noindent\usebox{\manuscriptimage}\par}%
\caption[Pocket accessibility, ligand entry and experimental readouts.]{\figurecaptiontitle{Pocket accessibility, ligand entry and experimental readouts.}
\textbf{a}, Reference-pose Vina scores for zero-MSA generation and structural baselines across eight complexes. \textbf{b}, Blind-docking RMSDs for five complexes; green shading marks ${<}2$~\AA{}. \textbf{c}, KRAS G12D--MRTX1133 \emph{apo}, MD and generated structures. \textbf{d}, Eight-target pose comparison, ordered by Top-5 minimum RMSD: orange circles, Top-5 minimum; green diamonds, Top-1; squares, \emph{apo} docking; triangles, MD mean $\pm$ SD. Green shading marks ${<}2.5$~\AA{}; arrows label off-scale SD endpoints. Adjacent bars show mean gate--drug lead--lag indices. \textbf{e}, HSP90 ligand RMSD and HIV-1 protease gate height, shown as mean $\pm$ SD across model repeats ($n=12$ per system) and MD repeats ($n=3$ and $5$, respectively). \textbf{f}, Pose-discrimination summary for 1,380 poses, a 3B50 structural example and HSP90 SPR associations: raw and $K_d$-adjusted correlations for the full cohort, and $K_d$-adjusted and combined-model correlations for the non-loop subset. BioEmu2 had 41 and 33 complete cases in the full and non-loop cohorts, respectively. \lingq{} and Boltz-2 had 42 and 34. Dashed boundaries in the pose plot mark ipTM $=0.8$ and $S_{\mathrm{dyn}}=0.65$. \textbf{g}, An MBP cavity (198.8~\AA$^3$), PRE comparison against 9PGN using a common 84:16 open/intermediate mixture, and RDC readouts. PRE RMSE decreases by 29.2\%. A matched cavity was detected in 65 of 90 sampled frames across nine local continuations from a common starting history, with at least one detection in every continuation.}
\label{fig:fig6}
\endgroup\par\addvspace{\medskipamount}

%% file: sections/results/r6_downstream_engineering.tex
\subsection{Conformational responses connect sequence variation to function}
\label{sec:r6}

We next tested whether the generated responses distinguished the functional consequences of sequence variation. KRAS H95D offered a stringent comparison because the same substitution has different effects on two ligands~\cite{awad2021acquired}: the reference resistance is 150-fold for adagrasib but onefold for sotorasib. \lingq{} assigned opposite score shifts to these two combinations ($+0.72$ and $-0.08$ relative to the corresponding WT), placing them on the resistant and sensitive sides of the classification threshold, respectively. The generated structures supplied a corresponding view of the ligand environments (Fig.~\ref{fig:fig7}a,c). \textbf{Across all 16 KRAS--drug combinations, trajectory-score changes agreed with 14 resistance classifications and correlated with resistance magnitude at $\rho = 0.849$} (Fig.~\ref{fig:fig7}d). Thus, the conformational readout resolved a ligand-dependent mutation response, supporting its use for comparing how a sequence change affects different binding partners.

The same framework also supported interrogation of structural responses away from the ligand-binding region. Reverse generation without supplied initial velocities was used to score distal sites in PDZ3 and KRAS, reaching AUROCs of 0.711 and 0.742 for residues more than 8~\AA{} from the reference site (Fig.~\ref{fig:fig7}b). This adds a spatial dimension to the mutation analysis: forward generation characterizes a system's structural response, whereas reverse generation provides candidate regions associated with that response. The two directions therefore offer complementary ways to formulate hypotheses about where a perturbation acts and how its effects are expressed in the generated conformations. Supplementary Fig.~\ref{fig:supp5} presents additional analyses of mutational stability and correlated motion.

Functional associations extended to enzymatic activity and ligand affinity. In PETase~\cite{lu2022machine}, substrate retention measured by negative ligand RMSD correlated with depolymerization activity at $\rho = 0.524$; a composite readout incorporating the docking score gave $\rho = 0.833$ (Fig.~\ref{fig:fig7}e,f). In MBP, I329Y and A96W combined higher measured affinity~\cite{seo2014conformational} with 35.5\% and 20.8\% lower mean ligand RMSD than WT, respectively; the association across six variants was $\rho = 0.714$ (Fig.~\ref{fig:fig7}g). These examples connect the behavior of a bound ligand in generated conformations to distinct experimental outcomes, providing a common structural basis for evaluating enzyme and binding-protein variants.

Across the broader 43-complex collection, the pooled trajectory score correlated with the reference response at $\rho = 0.537$, compared with 0.297 for static Vina and 0.340 for the MD RMSD readout (Fig.~\ref{fig:fig7}f). The application results therefore support using generated conformational responses as quantitative features for comparing molecular function across the tested systems. Systematic cross-paradigm audits across 4,535 runs---quantifying per-window displacement limits and three-regime task selection (Supplementary Fig.~\ref{fig:supp6}) alongside held-out cross-target pose scoring and MM/GBSA frame-filtering controls (Supplementary Fig.~\ref{fig:supp7})---further define the operating envelope of these readouts (Section~\ref{sec:m10}).

\par\addvspace{\medskipamount}
\begingroup
  \sbox{\manuscriptimage}{\includegraphics[trim=23bp 14bp 28bp 45bp,clip,width=\linewidth,height=.905\textheight,keepaspectratio]{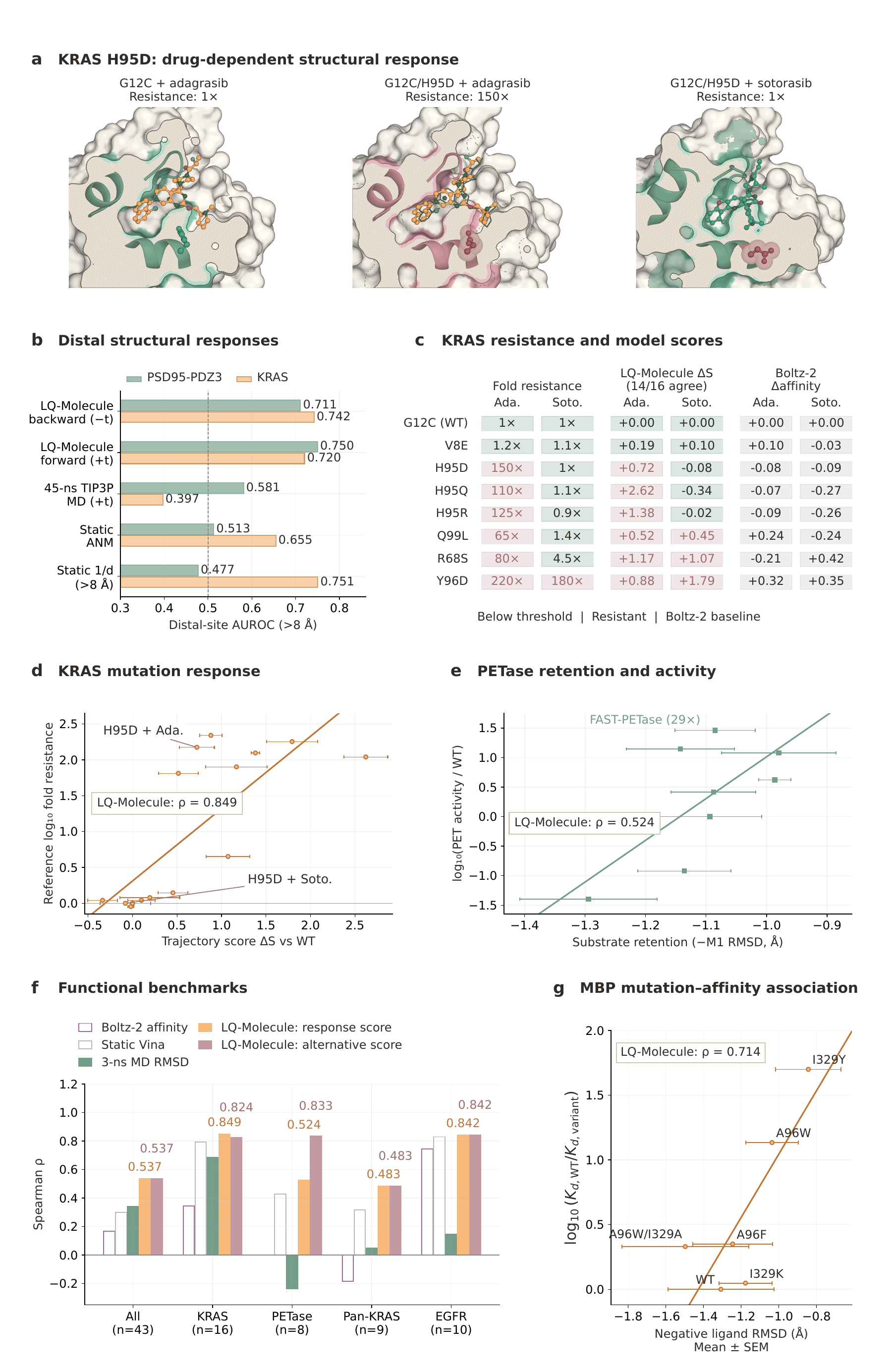}}%
  \Needspace{\dimexpr\ht\manuscriptimage+\dp\manuscriptimage+3\baselineskip\relax}%
  \captionsetup{type=figure,position=bottom,parbox=none}
  \flowingfigurecaption
  {\centering\noindent\usebox{\manuscriptimage}\par}%
\caption[Mutation responses and functional associations.]{\figurecaptiontitle{Mutation responses and functional associations.}
\textbf{a}, KRAS structures with adagrasib or sotorasib; labels indicate reference fold resistance. \textbf{b}, Distal-site AUROC for PDZ3 and KRAS (${>}8$~\AA{}), comparing backward inference without explicit atomic velocity inputs, forward generation, MD and static controls. \textbf{c}, Experimental resistance, trajectory-score changes and Boltz-2 affinity changes for 16 KRAS--drug combinations. Resistance thresholds are ${\ge}10$-fold experimentally and $\Delta S > 0.35$ for the model. \textbf{d}, Trajectory-score change versus $\log_{10}$ fold resistance. \textbf{e}, PETase retention ($-$M1 ligand RMSD) versus $\log_{10}$ activity relative to WT. \textbf{f}, Spearman correlations across all 43 complexes and individual systems. Orange bars (response score) use the KRAS/PETase readouts in \textbf{d}/\textbf{e}; rose bars (alternative score) use the alternative composite scores. Both KRAS readouts include the initial pose energy $E_0$, and the EGFR score includes its change from wild type ($\Delta E_0$). The pooled 43-complex and pan-KRAS scores instead use changes in ligand RMSD and window-level energy. The pooled, pan-KRAS and EGFR scores are identical across the two plotted series (Section~\ref{sec:m10}). \textbf{g}, MBP negative ligand RMSD versus $\log_{10}(K_{d,\mathrm{WT}}/K_{d,\mathrm{variant}})$ for six variants; each MBP repeat summarizes 200 future frames. Points and horizontal bars in \textbf{d}, \textbf{e} and \textbf{g} represent means $\pm$ sample SEM across five, five and three repeats, respectively; \textbf{d} uses repeat-matched WT score differences. Lines are unweighted linear fits to variant/combination means; $\rho$ denotes Spearman correlation.}
\label{fig:fig7}
\endgroup\par\addvspace{\medskipamount}

%% file: sections/discussion.tex
\section{Discussion}
\label{sec:discussion}

Static co-folding models predict individual biomolecular structures with high accuracy~\cite{jumper2021alphafold,abramson2024alphafold3}, yet biological regulation and pharmacology unfold across finite-temperature conformational landscapes and continuous time. Trained on solute trajectories from explicit-water simulations across proteins, protein--ligand complexes and nucleic acids, \lingq{} \textbf{connects static structure prediction, ensemble sampling and atomistic molecular dynamics within a single framework}~\cite{lewis2025bioemu,jing2024alphaflow} (Figs.~\ref{fig:fig1}--\ref{fig:fig3}; Tables~\ref{tab:unified_benchmark}--\ref{tab:matched_temporal}). Across five matched test sets (262 systems), it matches or edges past specialist monomer baselines---with modest monomer rank-correlation gains over BioKinema (0.008 on mdCATH and 0.027 on ATLAS) whose paired 95\% confidence intervals include zero---while extending directly to non-covalent complexes and structured RNAs with over 100-fold acceleration relative to explicit-solvent enhanced sampling.

Rather than treating equilibrium sampling, transition-path search, trajectory upsampling and distal response localization as separate problems, \lingq{} amortizes static chemical-graph conditioning once per system ($4.7\times$ denoising FLOPs reduction) and couples a non-causal spatiotemporal denoising trunk to continuous physical clocks and multiscale Prony memory. Pairing lightweight task-specific conditioning modules with this frozen backbone \textbf{unifies forward simulation, state bridging, sparse trajectory reconstruction and conditional retrodiction} without altering forward rollouts (Section~\ref{sec:m5}). Together, our evaluations span ensemble fidelity and experimental observables (Fig.~\ref{fig:fig4}), collective-variable-free bridging and $50\times$ sparse assimilation (Fig.~\ref{fig:fig5}a--d), velocity-free retrodiction (Fig.~\ref{fig:fig5}e,f), and cryptic-pocket, kinetic and zero-mutant-crystal mutational readouts (Figs.~\ref{fig:fig6} and~\ref{fig:fig7}).

The Mori--Zwanzig formalism motivates capturing the influence of integrated-out solvent degrees of freedom through memory in solute dynamics~\cite{mori1965transport,zwanzig1973nonlinear}. On chemically matched polar pairs, generated ensembles reproduced endpoint separations more closely than the fixed starting pose, showing that solute geometry retains indirect signatures of solvation, although \textbf{resolving water occupancy or bridge lifetimes requires explicit water coordinates} (Fig.~\ref{fig:fig4}b,c) and the small held-out transition test ($n=6$ complexes) did not separate temporal ordering from a shuffled control (Fig.~\ref{fig:fig4}a). By contrast, in conditional retrodiction, a single frame gave symmetric forward and backward errors (1.80 versus 1.79~\AA{}), whereas multi-lag coordinate differences supplied directional information without explicit atomic velocities, enabling precursor estimation (Fig.~\ref{fig:fig5}e,f) and distal-site localization (Fig.~\ref{fig:fig7}b).

\textbf{Generative dynamics models and explicit-water physics engines are therefore naturally complementary}: \lingq{} rapidly explores conformational landscapes, bridges distant states and reconstructs sparse trajectories, whereas explicit-solvent PME MD and free-energy perturbation provide downstream atomic verification and explicit water-network thermodynamics (Fig.~\ref{fig:fig5}d). Cross-paradigm audits map this division cleanly across three regimes (Section~\ref{sec:m10}; Supplementary Fig.~\ref{fig:supp6}b,d). For local gating loops and side-chain switches ($0.5\text{--}2.6$~\AA{}), second-scale \lingq{} rollouts match 50-ns explicit-water MD; for large-amplitude domain hinges (${>}4$~\AA{}), multi-window rollouts or two-endpoint bridges overcome the ${\sim}1.44$~\AA{} single-window displacement ceiling (Fig.~\ref{fig:fig5}a,c); and for solvent-wedged cryptic clefts such as TEM-1 $\beta$-lactamase~\cite{bowman2012equilibrium}, explicit-water MD remains preferred when opening requires discrete water intercalation.

Several well-defined representational and kinetic boundaries guide current deployment (Sections~\ref{sec:m4} and~\ref{sec:m10}; Supplementary Fig.~\ref{fig:supp7}c,d). Nucleic-acid validation currently spans moderate-sized structured RNAs in our RNADynBench subset ($n=30$) with window-end geometry corrections and without explicit divalent $\mathrm{Mg}^{2+}$ ions, while megadalton assemblies and explicit lipid bilayers lie outside the present training scope. Because small molecules are tokenized at heavy-atom resolution, internal ligand conformational transitions rely on the all-atom denoiser rather than rigid-frame updates, and continuum MM/GBSA post-processing requires clash-frame filtering with median aggregation. In pharmacological applications, encounter-shell rollouts within an 18~\AA{} pocket envelope capture post-encounter doorway gating ($k_2$) and relative dissociation barriers ($\Delta G^\ddagger_{\mathrm{off}}\,$) across congeneric series rather than bulk diffusive association ($k_1$) or absolute rates, and downstream trajectory scores remain system-specific (Figs.~\ref{fig:fig6}f and~\ref{fig:fig7}c--f). Finally, \textbf{\lingq{} operates on fixed covalent graphs}, characterizing non-covalent pre-reactive complexes rather than covalent bond formation, proton transfer or enzymatic catalysis.

Looking ahead, compressing hundred-nanosecond all-atom exploration, pathway bridging and conditional retrodiction to seconds on a single GPU opens the prospect of closed-loop active learning between generative dynamics models and experimental biophysics. Coupling \lingq{} to high-throughput surface plasmon resonance kinetic arrays, automated hydrogen--deuterium exchange mass spectrometry, paramagnetic solution NMR and time-resolved cryo-electron microscopy could iteratively refine rare intermediates and cryptic allosteric cavities on challenging targets. Extending this non-Markovian framework with explicit co-diffusing water and ion tokens, lipid bilayers and reactive machine-learning interatomic potentials promises to unify conformational dynamics with chemical reactivity---advancing biomolecular modeling from static structure lookup toward predictive kinetic drug design and rational engineering of ligand-dependent function.

%% file: sections/methods.tex
\section{Methods}
\label{sec:methods}

\subsection{Explicit-water trajectory sources and benchmark splits}
\label{sec:m1}

Following initialization of the static topological trunk from pretrained co-folding weights (Section~\ref{sec:m3}), dynamical training of \lingq{} was supervised exclusively on solute coordinates from all-atom explicit-water molecular dynamics (MD) trajectories spanning monomeric proteins, non-covalent protein--ligand (\emph{holo}) complexes, and structured RNAs across picosecond-to-sub-microsecond cadences. Six complementary trajectory sources were curated under a unified heavy-atom canonicalization pipeline: (1) a private collection of MD trajectories generated on the Tianqiong supercomputer for 8,796 protein--ligand complexes from PDBbind~\cite{wang2004pdbbind}, simulated for 100--500~ns per complex at 1.0-ns frame intervals (2.31~ms cumulative), solvated in explicit TIP3P water with physiological counterions, standardized protonation states, AMBER protein parameters, and general AMBER small-molecule topologies; (2) MISATO~\cite{siebenmorgen2024misato}, providing explicit-water protein--ligand trajectories (10-ns production runs with the final 8~ns saved at 80-ps intervals across 14,800 complexes; 0.12~ms cumulative) that supervise sub-nanosecond (S80) pocket--ligand fluctuations; (3) mdCATH~\cite{mirarchi2024mdcath}, comprising multi-temperature explicit-water domain trajectories across 320, 348, 379, 413, and 450~K (up to 500~ns per trajectory at 1.0-ns cadence; 10.8~ms cumulative) across diverse CATH superfamilies; (4) ATLAS~\cite{vandermerwe2024atlas}, containing 300~K, 100-ns explicit-water monomeric trajectories (0.42~ms cumulative) spanning representative ECOD topologies; (5) long-timescale microsecond-to-millisecond reference folding and conformational exchange trajectories from DESRES~\cite{lindorff2011fast}; and (6) explicit-water all-atom RNA trajectories from RNADynBench~\cite{huang2026rnadyn}. For RNA training, we extracted 1,515 windows spanning 0.05--0.50~ns, 1--5~ns, and 90-ns equilibrium intervals. All raw trajectories were processed to unwrap periodic boundary jumps without breaking covalent complexes, strip bulk water and unbound buffer ions while retaining macromolecular and bound-ligand heavy atoms, verify covalent bond tables against the PDB Chemical Component Dictionary (CCD), and align frames consistently onto canonical atom orderings.

For the matched protein benchmarks, the Clean-OOD sequence filter specifies less than 30\% sequence identity to dynamical training sequences. We report the application panels separately. Sequence identity to the trajectory training set alone does not establish that a binding pocket or ligand scaffold was absent from training, and pretraining of the static topological trunk included deposited static structures and alignment features prior to dynamics supervision. Throughout the manuscript, matched ensemble and temporal evaluations across generative and static comparators (Figs.~\ref{fig:fig1}b, \ref{fig:fig2} and~\ref{fig:fig3}; Tables~\ref{tab:unified_benchmark}--\ref{tab:matched_temporal}) use endpoint-specific subsets of 262 systems. The ensemble comparison includes 86 mdCATH proteins, 82 ATLAS proteins, a study-specific subset of 30 RNAs from RNADynBench, 32 MISATO complexes and 32 PDBbind complexes with MD reference trajectories generated in-house. Both \lingq{} and BioEmu2 propagation have temporal scores for all 262 systems. Reference MD and eight prediction methods have local geometry scores for all 262 systems. The remaining methods cover either 232 proteins and complexes or 168 protein monomers (Table~\ref{tab:local_geometry}). Single-GPU rollout latency and backbone flexibility profiles (Fig.~\ref{fig:fig1}d), explicit-water corpus scaling across 200-ns \emph{holo} benchmarks (Supplementary Fig.~\ref{fig:supp2}d), and UniProt-deduplicated biophysical, conditional-inference, and pharmacological panels (Figs.~\ref{fig:fig4}--\ref{fig:fig7}) are evaluated on their respective benchmark cohorts as detailed below.

\subsection{Multimodal all-atom graph representation and SE(3)-equivariant local framing}
\label{sec:m2}

Training used features derived from multiple sequence alignments (MSAs). At inference, the single-sequence configuration accepts chemical topology and three-dimensional heavy-atom coordinates without requiring a user-supplied MSA or additional structural template. We reserve the term zero-MSA for evaluations that omit alignment features at inference. The all-atom representation resolves individual solute heavy atoms. Hydrogens are added for the force-field calculations described in Section~\ref{sec:m4}. Biomolecular complexes are mapped onto a unified token-and-atom hierarchy: canonical amino-acid residues (20 standard types) and nucleic-acid nucleotides are represented at one residue or nucleotide per token (up to 24 heavy atoms per token, anchored at C$\alpha$ for proteins and $\mathrm{C1'}$/$\mathrm{C3'}$ glycosidic/backbone atoms for nucleic acids), whereas arbitrary small-molecule ligands and non-standard chemical moieties are tokenized at atomic resolution (one heavy atom per token). Each ligand atom token carries its atomic number ($Z \in [1, 117]$), formal charge, aromaticity, tetrahedral stereocenter parity, CCD reference conformer coordinates, and explicit covalent bond connectivity and bond order encoded as binary and typed pair masks.

Dynamic three-dimensional conditioning coordinates---comprising the current window anchor $x(t_0)$, a structural reference conformer $x_{\mathrm{ref}}$, and up to $K_{\mathrm{hist}} = 6$ historical coordinate frames $\{x(t_0 - \ell_k)\}_{k=1}^{6}$---are encoded through a weight-shared $\mathrm{SE}(3)$-equivariant vector--scalar graph transformer (built on TorchMD-ET~\cite{tholke2022torchmdnet}; 2 interaction layers, hidden dimension 256, 8 attention heads, 32 trainable exponential-normal radial basis functions up to a 10.0~\AA{} upper cutoff over intra-component directed $k = 32$ nearest-neighbor heavy-atom edges and ligand--protein cross-interface undirected $k = 32$ nearest-neighbor edges, with frame-ID and SHA-256 coordinate-buffer deduplication across identical frames). Invariant atomic embeddings $h_{\mathrm{atom}} \in \mathbb{R}^{N_{\mathrm{atom}} \times 256}$ are aggregated into token single representations $s_{\mathrm{dyn}} \in \mathbb{R}^{N_{\mathrm{tok}} \times 384}$ via attention-segmented atom-to-token pooling ($256 \to 128 \to 384$), while pairwise distances between attention-weighted token coordinates ($\sum_{a \in i} w_a x_a$) are expanded in 16 Gaussian radial basis functions over $[0, 20\text{~\AA}]$ and concatenated with left and right 64-dimensional node projections ($2 \times 64 + 16 = 144 \to 128 \to 128$) to form $z_{\mathrm{dyn}} \in \mathbb{R}^{N_{\mathrm{tok}} \times N_{\mathrm{tok}} \times 128}$. To prevent dynamic coordinate noise from destabilizing cached topological invariants, $z_{\mathrm{dyn}}$ is injected into the static pair representation $z_{\mathrm{static}}$ via detached root-mean-square (RMS) normalization with $\alpha_z = 0.05$:
\begin{equation}
z \leftarrow z_{\mathrm{static}} + \alpha_z \frac{\operatorname{RMS}_{\mathrm{detach}}(z_{\mathrm{static}})}{\operatorname{RMS}_{\mathrm{detach}}(z_{\mathrm{dyn}}) + \epsilon}\, z_{\mathrm{dyn}}.
\end{equation}

At the output of the all-atom diffusion decoder, coordinate updates combine direct Cartesian denoising residuals $r_{\mathrm{base}}$ with a singularity-free $\mathrm{SE}(3)$ local rigid-group and sub-token torsion head. Under EDM preconditioning~\cite{karras2022edm} with data scale $\sigma_{\mathrm{data}} = 16.0$~\AA{}, $c_{\mathrm{skip}}(\hat{t}) = \sigma_{\mathrm{data}}^2/(\sigma_{\mathrm{data}}^2 + \hat{t}^2)$, and $c_{\mathrm{out}}(\hat{t}) = \sigma_{\mathrm{data}}\hat{t}/\sqrt{\sigma_{\mathrm{data}}^2 + \hat{t}^2}$, let $x_{\mathrm{base}} = c_{\mathrm{skip}}(\hat{t})x_{\mathrm{noisy}} + c_{\mathrm{out}}(\hat{t})r_{\mathrm{base}}$ denote the base denoised coordinates and $c_{\mathrm{tok}}$ the exact single-precision (float32) centroid of each token. Lever arms $u = x_{\mathrm{base}} - c_{\mathrm{tok}}$ undergo exact ball-projection norm clamping at $L_{\max} = 8.0$~\AA{} via $u_{\mathrm{rot}} = u \cdot \min\!\big(1,\, L_{\max}/\max(\|u\|, L_{\max})\big)$---preserving unscaled rigid lever arms for $\|u\| \le 8.0$~\AA{}---while $\tanh(0.2\,u)$ enters the atom torsion MLP alongside $\log(1 + \hat{t}/\sigma_{\mathrm{data}})$. Token activations $a_{\mathrm{tok}} \in \mathbb{R}^{768}$ predict 6-DoF rigid-group updates $(\theta_{\mathrm{tok}} \in [-\frac{\pi}{2}, \frac{\pi}{2}]^3,\; t_{\mathrm{tok}} \in [-1.5, 1.5]^3\text{~\AA})$ and atom features predict sub-token axis-angle refinements $\phi_{\mathrm{atom}} \in [-\frac{\pi}{2}, \frac{\pi}{2}]^3$. Modulated by a low-noise activation envelope $\eta_{\mathrm{tor}}(\hat{t}) = (\sigma_{\mathrm{tor}}^2 + \hat{t}^2)^{-1/2}$ ($\sigma_{\mathrm{tor}} = 4.0$~\AA{}) and a shared zero-initialized Lie-algebra scalar gate $g = \tanh(g_{\mathrm{res}})$ ($\omega_{\mathrm{eff}} = g(\theta_{\mathrm{tok}} + \phi_{\mathrm{atom}})$ and $t_{\mathrm{eff}} = g\,t_{\mathrm{tok}}$), the rotational displacement is evaluated directly in $r_{\mathrm{update}}$ space via a Taylor-stabilized Rodrigues expansion that avoids division by $c_{\mathrm{out}}(\hat{t})$ as $\hat{t} \to 0$:
\begin{equation}
\Delta r_{\mathrm{update}} = \eta_{\mathrm{tor}}\operatorname{sinc}(\alpha)(\omega_{\mathrm{eff}} \times u_{\mathrm{rot}}) + c_{\mathrm{out}}(\hat{t})\eta_{\mathrm{tor}}^2\operatorname{cosc}(\alpha)\big(\omega_{\mathrm{eff}} \times (\omega_{\mathrm{eff}} \times u_{\mathrm{rot}})\big) + \eta_{\mathrm{tor}} t_{\mathrm{eff}},
\end{equation}
with $\alpha = c_{\mathrm{out}}(\hat{t})\eta_{\mathrm{tor}}\|\omega_{\mathrm{eff}}\|$, where $\operatorname{sinc}(\alpha) = \sin\alpha / \alpha$ and $\operatorname{cosc}(\alpha) = (1 - \cos\alpha)/\alpha^2$ switch to fourth- and sixth-order Taylor polynomials for $\alpha < 10^{-3}$, preserving covalent bond lengths, peptide planarity, and sugar-ring pucker during denoising.

\subsection{Window-cached 4D denoising trunk, continuous physical-time clocks, and multiscale Prony memory mechanism}
\label{sec:m3}

The full training architecture has approximately 568M parameters ($\sim$166M static track including training-stage alignment and template embedders, plus $\sim$402M four-dimensional backbone; Fig.~\ref{fig:fig1}a). The frozen trunk used for task-specific conditioning has $566{,}309{,}564$ parameters (Section~\ref{sec:m5}). Omitting unused training-only alignment and auxiliary modules, the standalone single-sequence inference model retains $558{,}086{,}887$ parameters (558.1M), and its serialized state also contains 125 non-parameter buffer elements. We partition the inference parameters into two tracks.
\begin{enumerate}
  \item \textbf{Cached static topological encoder (151.9M inference parameters):} An atom-attention input embedder (3 blocks, $c_{\mathrm{atom}}=128$, $c_{\mathrm{atompair}}=16$, $c_{s,\mathrm{in}}=449$; $0.94$M), relative sequence/chain positional and token-bond/cycle projections ($r_{\max}=32$, $s_{\max}=2$; $0.45$M), a 4-block sequence feature stack ($c_m=64$; $3.01$M), and a 48-block Pairformer trunk~\cite{abramson2024alphafold3} ($c_s=384$, $c_z=128$, 16 heads, triangular multiplicative updates and triangular attention, recycled for $N_{\mathrm{cycle}}=10$ iterations; $147.50$M). Because sequence and covalent connectivity remain constant throughout a trajectory, $(s_{\mathrm{inputs}}, s_{\mathrm{static}}, z_{\mathrm{static}})$ are computed once at $t=0$ and cached across all subsequent rollout windows and diffusion steps, amortizing denoising FLOPs by 4.7\texttimes{} over each 21-frame window ($W_H = 1$ anchor frame + $W_G = 20$ generated future frames).
  \item \textbf{Active 4D spatiotemporal conditioning and denoising trunk (406.2M inference parameters):} Once per window, \texttt{CoreIntegration} ($4.99$M), \texttt{MemoryRefiner} ($0.18$M), \texttt{TemporalKinematicsBundle} ($0.52$M), and \texttt{FastSlowHorizonGate} ($0.003$M) encode multi-lag 3D context. Within each denoising step, a 3-block sequence-local atom encoder ($n_{\mathrm{queries}}=32$, $n_{\mathrm{keys}}=128$, $c_{\mathrm{token}}=768$; $1.44$M) lifts noisy 3D coordinates across all 21 frames into token activations $a \in \mathbb{R}^{21 \times N_{\mathrm{tok}} \times 768}$. The 32-block four-dimensional backbone ($394.76$M, $c_a=768$, 16 heads, expanded from a 366M static base) interleaves 24 pair-biased spatiotemporal diffusion transformer blocks ($i \bmod 4 \in \{0,1,2\}$) with 8 zero-initialized gated temporal blocks at $i \in \{3, 7, 11, 15, 19, 23, 27, 31\}$ and 16 dynamic outer-sum pair-update layers at all even indices $i \in \{0, 2, \dots, 30\}$, followed by a 3-block all-atom decoder ($1.33$M) and local Rodrigues torsion head ($0.21$M; $0.73$M combined with temporal kinematics). All 38 temporal attention layers (3 encoder + 32 trunk + 3 decoder) operate non-causally so forward rollout, endpoint bridging, and conditional retrodiction share the same backbone representation.
\end{enumerate}

Continuous physical time is injected at three levels. First, \texttt{PhysicalTargetCondition} maps each frame's target horizon $\tau_f$ (ns), effective cadence $\Delta t_{\mathrm{eff}} = \max(0.04, (\tau_{20}-\tau_0)/20)$, and structural reference age $\tau_{\mathrm{ref}} = t_0 - t_{\mathrm{ref}}$ through the four-dimensional logarithmic feature vector $[\log(1+\tau_f),\, \log(1+\tau_f/\Delta t_{\mathrm{eff}}),\, \log(1+\Delta t_{\mathrm{eff}}),\, \log(1+\tau_{\mathrm{ref}})]$ ($4 \to 96 \to 768$), summed with a 50-knot empirical log-horizon displacement-scale curve $s(\tau_f)$ over $0.08\text{--}240.0$~ns embedded via $[\log(1+s(\tau_f)),\, \log(1+\tau_f)]$ ($2 \to 96 \to 768$). Second, a per-token relaxation clock predicts six intrinsic relaxation times $\tau_{i,m} = \tau_{0,m}\exp(1.6\tanh\operatorname{MLP}_s(s_i)) \in [0.01, 600]$~ns ($\tau_0 = [0.06, 0.25, 1.0, 4.0, 18.0, 80.0]$~ns) and Kohlrausch--Williams--Watts stretched-exponential exponents $\beta_{i,m} = 0.5 + \sigma(\operatorname{MLP}_\beta(s_i)) \in [0.5, 1.5]$, projecting stretched relaxation progress $1 - \exp(-u_{i,m}^{\beta_{i,m}})$ and pulse-rate envelopes $u_{i,m}\exp(-u_{i,m})$ ($u_{i,m} = \tau_f/\tau_{i,m}$) into $a$ prior to block~0. Third, across all 38 temporal attention layers, each head $h$ adds a continuous time-gap bias $B_h(f, f') = -A_h\big(1 - \exp(-(\gamma_h|\tau_f - \tau_{f'}|)^{\beta_h})\big)$ ($\beta_h \in [0.45, 1.55]$), dynamically modulated per token by $s$ across the 32 token-level trunk blocks and parameterized per head across the 6 atom-level encoder/decoder blocks.

Motivated by the history dependence of reduced solute dynamics in the Mori--Zwanzig formalism~\cite{mori1965transport,zwanzig1973nonlinear}, \lingq{} couples a local-frame kinematic history adapter with a six-slot adaptive fast--slow coordinate memory and a Prony-inspired multiscale exponential relaxation bias. Given base stride $s$ and available history span $H$ ($M = \min(H, \max(24s, M_{\max}))$, $M_{\max}=440$), three fast kinematic slots sample $[1s, 2s, 4s]$ to resolve instantaneous velocity and curvature, while three slow manifold slots sample $[8s, \operatorname{round}(16s\sqrt{M/(24s)}), M]$ for $M > 24s$ (linearly scaled for $M \le 24s$) to anchor long-lived conformational basins; at $H = 24, s = 1$, this reduces identically to canonical lags $[1, 2, 4, 8, 16, 24]\Delta t$, spanning 0.08--240~ns across $\Delta t \in [0.08, 10]$~ns. After Kabsch alignment of each valid history frame onto $x(t_0)$, \texttt{KinematicHistoryAdapter} constructs an orthonormal local frame $R_{\mathrm{loc}}(t_0)$ per token and extracts signed local translational velocity, inertia-normalized internal angular spin, two-lag finite-difference acceleration, and contact-weighted ($\sigma((8.5 - d_{ij})/1.5)$) pairwise distance rates and accelerations, compressing rates via $\operatorname{asinh}(\cdot)$ into the six history memory slots ($16 \to 64 \to 96$), single representation $s$ ($20 \to 96 \to 384$, further refined by 4-head \texttt{SixHistorySingleReader}), and pair representation $z$ ($6 \to 64 \to 128$, alongside seven pairwise distance-history statistics from \texttt{PhysicalMemory}). Within the 32-block trunk, four dual-branch \texttt{MemoryReader} modules at blocks 0, 8, 16, and 24 combine reference-age-conditioned spatial self-attention with 4-head temporal attention over the $6 + 21 = 27$ history-and-window frames, modulated by log-lag/horizon \texttt{FastSlowHorizonGate} adapters at blocks 0 and 16 and sigmoidal \texttt{HorizonMemoryGate} scalers at blocks 8 and 24. At block~16, 4-head \texttt{HistoryCrossAttention} ($d_{\mathrm{inner}}=96$) refines token queries $Q_{f,n,h}$ over the six history lag slots ($\ell_k \ge 0$, $k=1\dots 6$) using an 8-mode Prony exponential basis initialized across $\tau_{m,0} \in \{0.08, 0.3, 1.0, 3.0, 10, 30, 100, 300\}$~ns with bounded learnable log-shifts $\tau_m^{\mathrm{eff}} = \tau_{m,0}\exp(1.5\tanh\Delta\log\tau_m)$:
\begin{equation}
\operatorname{Logits}_{f,n,h,k} = \frac{\langle Q_{f,n,h},\, K_{k,n,h}\rangle}{\sqrt{d_h}} - \sum_{m=1}^{8} \operatorname{softplus}(W_{h,m})\!\left(1 - \exp\!\left(-\frac{\tau_f + \ell_k}{\tau_m^{\mathrm{eff}}}\right)\right),
\end{equation}
with invalid history slots masked prior to and after softmax so partially populated histories produce zero numerical leakage.

Multi-stage training initializes the static topological trunk from pretrained co-folding parameters and optimizes the four-dimensional trunk across multi-cadence explicit-water windows (S80, M1, and L10; effective batch size 8 across 4 GPUs $\times$ 2 gradient-accumulation steps) under a scale-calibrated composite objective:
\begin{equation}
\mathcal{L}_{\mathrm{total}} = w_{\mathrm{EDM}}\mathcal{L}_{\mathrm{EDM}} + w_{\mathrm{lddt}}\mathcal{L}_{\mathrm{smooth\text{-}LDDT}} + w_{\mathrm{bond}}\mathcal{L}_{\mathrm{bond}} + \mathcal{L}_{\mathrm{RMSF}} + \mathcal{L}_{\mathrm{vel}} + w_{\mathrm{ACF}}\mathcal{L}_{\mathrm{ACF}} + w_{\mathrm{semi}}\mathcal{L}_{\mathrm{semi}},
\end{equation}
combining rigid-aligned EDM preconditioned coordinate MSE ($\mathcal{L}_{\mathrm{EDM}}$, $w_{\mathrm{EDM}} \approx 19.6\text{--}21.1$, upweighting ligand and nucleic-acid atoms), smooth all-atom LDDT ($w_{\mathrm{lddt}} \approx 7.1\text{--}8.1$), covalent bond-length Smooth-$L_1$ ($w_{\mathrm{bond}} = 4.0$), global/relative/local fluctuation matching ($\mathcal{L}_{\mathrm{RMSF}}$, $w_{\mathrm{loc\text{-}RMSF}} \approx 2.6\text{--}3.3$), irregular-gap-normalized displacement velocity matching ($\mathcal{L}_{\mathrm{vel}}$, scaled by $\Delta t / (\tau_f - \tau_{f-1})$), exact physical-lag C$\alpha$ and ligand autocorrelation matching ($w_{\mathrm{ACF}} \approx 2.85\text{--}3.57$, evaluated strictly at matching lag pairs without spline interpolation), and a 2-step shortcut self-rollout semigroup consistency loss ($\mathcal{L}_{\mathrm{semi}}$, enforcing $P_{\Delta t}\circ P_{\Delta t} = P_{2\Delta t}$), with per-cadence loss shares balanced via bounded median-share multipliers in $[0.80, 1.25]$. Optimization uses AdamW ($\beta_1=0.9, \beta_2=0.95$, gradient norm clip 1.0, exponential moving average decay 0.996--0.999) under bfloat16 mixed precision for transformer blocks while forcing exact float32 precision on Kabsch SVD alignments~\cite{kabsch1976solution}, equivariant neighbor distances, Prony exponentials, temporal biases, and Rodrigues cross products.

\subsection{Trajectory initialization, benchmark inference and local relaxation}
\label{sec:m4}

\noindent\textbf{Fixed-interval benchmark inference.}
For the matched benchmarks in Figs.~\ref{fig:fig2} and~\ref{fig:fig3}, we generated trajectories from the initial structure $x_0$ at a fixed interval $\Delta t$ of 80~ps for MISATO and 1~ns for ATLAS, mdCATH, PDBbind and RNADynBench. We used the same trained checkpoint across systems. We configured all benchmark runs to attempt a backward rollout to initialize the coordinate history. The default inference program initializes empty history with copies of $x_0$ at short time lags.

Before forward generation, we checked the geometry of the initial structure. If the structure passed the check for backward generation, we used \lingq{} to generate up to 24 auxiliary frames from $x_0$ in two windows retaining 20 and 4 frames, respectively. We assigned auxiliary frame $k$ to time $-k\Delta t$ relative to $x_0$ and excluded frames marked HELD. Forward generation restarted at $x_0$, with up to six available coordinates at lags of $1,2,4,8,16$ and $24$ intervals. Only the forward trajectory contributed to the reported duration and scores. We used random seeds 8020 and 101 for the backward and forward passes, respectively.

If the initial structure failed the backward-pass check, we skipped the auxiliary rollout. If the auxiliary pass raised an exception, we discarded its output. When the initial structure failed the forward-pass check and no valid history was available, we populated the six history slots with $x_0$ at synthetic lags of $0.02,0.04,0.08,0.16,0.32$ and $0.48$~ns (micro-lag initialization). This gives zero initial finite-difference velocity. Otherwise, unavailable history slots remained masked. As the trajectory grew, we selected coordinates over a maximum span of 32 sampling intervals.

\noindent\textbf{Multiscale generation.}
For the separate long-horizon protocol (Fig.~\ref{fig:fig1}a,c and Supplementary Fig.~\ref{fig:supp1}a), we initialized $x_0$ with micro-lags and changed the sampling interval in three stages. The first stage (S80) generated 20 future frames at 80-ps intervals. The frames at 0.64 and 1.60~ns provided a finite-difference estimate over 0.96~ns for the second stage (M1), which ran two 20-step windows at 1-ns intervals with a sliding reference at a lag of $24\Delta t$. The third stage (L10) used coordinates at lags of 10, 20 and 40~ns from M1 to generate 200~ns per window at 10-ns intervals.

\noindent\textbf{Window sampling.}
Each window comprises one anchor and up to 20 new frames. We generated the new frames with a step-scaled predictor--corrector EDM stochastic sampler~\cite{karras2022edm} over discretized noise levels $\sigma_i = \sigma_{\mathrm{data}}\big(s_{\max}^{1/\rho} + \frac{i}{N_{\mathrm{step}}}(s_{\min}^{1/\rho} - s_{\max}^{1/\rho})\big)^\rho$ ($i=0\dots N_{\mathrm{step}}-1$, $\sigma_{N_{\mathrm{step}}}=0$, $s_{\max}=160.0$, $s_{\min}=4\times 10^{-4}$, $\rho=7$). At each step, stochastic Langevin churn $\gamma_i = \gamma_0\mathbb{I}[\sigma_{i+1} > \gamma_{\min}]$ ($\gamma_0 = 0.8$, $\gamma_{\min} = 1.0$~\AA{}) inflates noise to $\hat{t}_i = \sigma_i(1+\gamma_i)$, injects atom-scaled Gaussian noise $x_{\mathrm{noisy}}^{(f,a)} = x^{(f,a)} + \lambda_a\sqrt{\hat{t}_i^2 - \sigma_i^2}\,\varepsilon^{(f,a)}$ ($\varepsilon \sim \mathcal{N}(0, I_3)$) on unconditioned frames while holding anchor frames at $4\times 10^{-4}$~\AA{} coordinate jitter, and integrates $x_{i+1} = x_{\mathrm{noisy}} + \eta(\sigma_{i+1} - \hat{t}_i)\big(x_{\mathrm{noisy}} - D_\theta(x_{\mathrm{noisy}}, \hat{t}_i)\big)/\hat{t}_i$ with nominal step scale $\eta = 1.5$.

\noindent\textbf{Benchmark sampling parameters.}
The nominal numbers of denoising steps per window were 20 for monomers and MISATO, 25 for PDBbind and 24 for RNADynBench. We set the history noise scale to 0 for MISATO and 0.35 for the other datasets. The atom-specific noise multiplier $\lambda_a$ was 1.75 for monomers and 1.59 for RNADynBench. For complexes, we used 1.35 for ligand atoms and 1.56 for protein residues with an observed atom within 8~\AA{} of the ligand in either $x_0$ or the current window anchor. For the remaining protein atoms, we used 1.75 in MISATO and 1.66 in PDBbind. In MISATO, successive Gaussian noise draws within a window followed a first-order autoregressive process with coefficient 0.25. For proteins and complexes, an initial geometry failure or a retry triggered a 20-step schedule without temporal noise correlation. We set the history noise scale to zero for an initial window that failed the geometry check.

For PDBbind, after $n$ completed forward windows we aligned the mean of up to 40 recent structures to the reference and mixed it into the reference coordinates of observed atoms with weight $\min\{0.60,1-0.95^n\}$. This update was disabled during backward generation and at the 80-ps interval. For RNADynBench, we scaled the torsion decoder's residual gate to 30\% of its trained value at inference. After each window, we applied a local projection towards the RNA.OL3 equilibrium geometry to frames with a relative bond-length deviation above 3.5\% or a valence-angle deviation above 0.105~rad. The corrected coordinates entered subsequent windows.

\noindent\textbf{Local stereochemical relaxation.}
For proteins and protein--ligand complexes, we coupled neural sampling to two stages of local stereochemical relaxation. The separate timing comparison in Fig.~\ref{fig:fig1}d gave 18.9~s with relaxation and 2.6~s for neural sampling alone. In Tier~1, differentiable interior-margin guidance acts across late denoising steps ($\sigma_i \le 40$~\AA{}; 24 gradient-descent iterations per guided step, each with 5-step halving backtracking line search, planar-ring SVD coplanarity and $40^\circ$ peptide-hinge margins, bounded by a 0.20~\AA{} linear step ramp and $\le 1.50$~\AA{} cumulative path budget) via the exact EDM chain rule. In Tier~2 (applied on disjoint terminal step profiles: $[N_{\mathrm{step}}]$, $[N_{\mathrm{step}}-3 \dots N_{\mathrm{step}}]$, and $[N_{\mathrm{step}}-7 \dots N_{\mathrm{step}}]$ across up to three progressive window attempts), generated frames are projected and audited on observed heavy atoms against eight force-field-informed stereochemical and OpenMM~\cite{eastman2017openmm} (AMBER ff14SB~\cite{maier2015ff14sb} + GAFF2) criteria: (i) covalent bond strain $|d_{ab}-r_0|/r_0 \le 0.12$; (ii--iv) ligand ($\le 0.20$~rad), protein force-field ($\le 0.25$~rad), and anchor-intersected ($\le 0.25$~rad) valence angles; (v) non-1,2/1,3 heavy-atom steric floor $d_{ij} \ge 1.08$~\AA{}; (vi) typed Lennard--Jones pairwise repulsion $E_{\mathrm{LJ}}(d_{ij}) \le 100.0$~kJ/mol; (vii) tetrahedral chiral signed volume $\operatorname{sign}(V_0)V \ge \min(0.20|V_0|, 0.50)$~\AA$^3$; and (viii) peptide planarity $\min(|\omega|, \pi-|\omega|) \le 45^\circ$, under a progressive per-atom $L_\infty$ L-BFGS-B trust-region ladder ($[0.15, 0.5, 2.0, 4.0, 8.0, 16.0]$~\AA{}), followed at the final denoising step by explicit hydrogen completion, L-BFGS-B hydrogen de-clashing ($r < 0.95$~\AA{}), and up to 6-iteration restrained all-atom force-field minimization with halving line-search energy acceptance ($E_{\mathrm{after}} \le E_{\mathrm{before}} + 10^{-8}\text{ eV}$). Frames passing audit undergo zero heavy-atom modification (0.0~\AA{}). Only if trust-region projection stalls on pierced aromatic or proline rings does a failure-only solver seed deterministic displacements along SVD ring normals ($\pm 3, 5, 7$~\AA{}). Each window permits up to three progressive guidance attempts with full CPU/CUDA random-number-generator transactional rollback; if all attempts exhaust, safe-anchor HELD placeholders are recorded and masked from subsequent history conditioning and contiguous-segment kinetic scoring. Controlled ablation confirms that pure-neural rollouts without Tier~1/2 relaxation achieve comparable wet-lab NMR $S^2$, polar-pair endpoint distances, and pose-discrimination readouts (Supplementary Fig.~\ref{fig:supp1}c).

\subsection{State bridging, sparse trajectory reconstruction and conditional retrodiction}
\label{sec:m5}

Forward simulation, two-endpoint state bridging ($x_A \leftrightarrow x_B$), sparse trajectory assimilation, and conditional retrodiction ($-t$) are unified without gradient interference by hot-swapping task-decoupled dedicated plugins onto the 100\% SHA-256-frozen four-dimensional dynamics trunk ($566{,}309{,}564$ frozen parameters; 566.3M). Every auxiliary residual projection initializes its final linear layer weights and biases to exact zeros, and runtime routing executes an immediate programmatic short-circuit when operating in forward mode, guaranteeing bit-identical forward trajectory coordinates ($\max|\Delta x| = 0.0000$~\AA{}).

For two-endpoint state bridging over a target transition horizon $\tau = 20\Delta t$ (Fig.~\ref{fig:fig5}a--c), we mount the dedicated state-bridge plugin (\texttt{DedicatedBridgePlugin}; $15{,}769{,}037$ trainable parameters, 15.8M, or 2.78\% of the frozen trunk). The destination structure $x_B$ is rigidly superposed onto the initial structure $x_A$ over shared heavy atoms via proper Kabsch alignment~\cite{kabsch1976solution} ($\det R = +1$, reflections forbidden), and endpoints 0 and 20 of the 21-frame window are pinned to $x_A$ and $x_B^{\mathrm{aligned}}$ with 19 interior transition frames ($\texttt{cond\_mask} = [\mathrm{True}, \mathrm{False}\times 19, \mathrm{True}]$) across the non-causal 38-layer temporal-bias stack. The bridge plugin encodes $x_B^{\mathrm{aligned}}$, injects a pocket--ligand cross-interface 64-RBF distance adapter (32 inter-endpoint distance-shift basis functions $\Delta d_{ij} = d_{ij}(x_B) - d_{ij}(x_A)$ over $[-14, 14]$~\AA{} and 32 target-distance basis functions $d_{ij}(x_B)$ over $[1.5, 28]$~\AA{}, augmented with pocket--ligand and intra-ligand interface indicators) into the pair representation $z$, and mounts zero-initialized residual gates modulated by the Brownian-bridge temporal envelope $4u_f(1 - u_f)$ ($u_f = f/20 \in [0, 1]$) across all four \texttt{MemoryReader} modules (blocks 0, 8, 16, 24) and nine \texttt{DiffusionTransformer} blocks at layer indices $0, 4, 8, 12, 16, 20, 24, 28,$ and $31$. This formulation approximates a collective-variable-free Doob $h$-transform~\cite{doob1957conditional} whose transition tube remains invariant across $\tau = 1.6\text{--}200$~ns (Supplementary Fig.~\ref{fig:supp4}a), and is evaluated using five paths per method ($K=5$) across 10 two-state proteins (including withheld crystal intermediates AdK 1E4Y and MBP 9PGN) and one path per method ($K=1$) across 36 protein--ligand bridge cases drawn from 30 PDB entries (Fig.~\ref{fig:fig5}a). Sparse trajectory assimilation across 5--50-fold subsampled trajectories (Fig.~\ref{fig:fig5}b,d) applies the same dedicated bridge plugin sequentially across consecutive coarse anchor frames, quantified by residue-level C$\alpha$ $\mathrm{RMSF}$ Pearson correlation $r$ ($n=16$ \emph{holo} complexes), Pearson correlation $r$ of peak interior conformational excursions ($n=36$ held-out MD trajectories), and the normalized knot-seam discontinuity ratio (step $\mathrm{RMSD}$ across coarse anchor boundaries divided by mean interior 1-ns step $\mathrm{RMSD}$).

For conditional retrodiction at earlier times $t_0 - k\Delta t$ ($k=1\dots N$) without explicit atomic velocity inputs (Fig.~\ref{fig:fig5}e,f), we independently mount \texttt{DedicatedReversePlugin} ($7{,}757{,}912$ trainable parameters, 7.8M, or 1.37\% of the frozen trunk) on the same 100\% frozen $566{,}309{,}564$-parameter trunk while strictly withholding precursor endpoints. Post-$t_0$ coordinate snapshots $\{x(t_0 + \ell_k)\}$ ($\ell_k > 0$) are mapped onto mirrored positive lag slots $\ell_k = |t_{\mathrm{hist},k} - t_0|$ anchored at $x(t_0)$, injecting a 24-RBF pairwise centroid distance-shift adapter (centers over $[-6, 6]$~\AA{}, clipped to $[-8, 8]$~\AA{} from the nearest valid post-$t_0$ observation) into $z$, mounting zero-initialized residual gates across all four \texttt{MemoryReader} modules (blocks 0, 8, 16, 24) and nine \texttt{DiffusionTransformer} blocks at layer indices $0, 4, 8, 12, 16, 20, 24, 28,$ and $31$, and attaching 8-head Prony cross-attention for backward inference ($d_{\mathrm{head}}=32$, augmented with inter-slot finite-difference velocity features) at the three deeper \texttt{MemoryReader} modules (blocks 8, 16, and 24). In local $\mathrm{SE}(3)$-invariant frames, finite differences evaluate to
\begin{equation}
v_{\mathrm{loc},k} = \frac{R_{\mathrm{loc}}(t_0)\big(c(t_0) - c(t_0 + \ell_k)\big)}{\ell_k} \approx -\dot{c}_{\mathrm{loc}}(t_0),
\end{equation}
where the sign reflects the direction of inference. With only a single coordinate frame, the finite-difference feature is set to zero because no displacement is observed (Fig.~\ref{fig:fig5}e). This convention makes no assumption about the physical velocities of the atoms. Each dedicated plugin was trained independently for 3,000 pure single-task updates (effective batch size 8, 180-step linear warmup, cosine learning-rate schedule peaking at $1.6 \times 10^{-4}$, weight decay $10^{-4}$, EMA decay $0.996$, upweighting protein--ligand cross-interface distance pairs by $3.5\times$ and intra-ligand pairs by $2.5\times$), with SHA-256 digests confirming zero drift of the frozen trunk before and after training. The standalone inference package supports interpolation through endpoint masks and backward rollout through mirrored timestamps. The ligand-bound bridging and conditional retrodiction results in Fig.~\ref{fig:fig5} used the additional task-specific modules described here. The auxiliary backward pass used to initialize the forward benchmarks in Section~\ref{sec:m4} used the base model alone.

\subsection{Conformational, local-geometry, and temporal evaluation metrics}
\label{sec:m6}

Across the matched ensemble benchmark (Fig.~\ref{fig:fig2}; Table~\ref{tab:unified_benchmark}), unordered conformational observables are evaluated on valid predicted outputs (excluding frame~0 and any HELD placeholders). Across the two monomer cohorts (86 mdCATH and 82 ATLAS proteins), per-residue C$\alpha$ root-mean-square fluctuations ($\mathrm{RMSF}$) after Kabsch superposition are averaged within each protein, and across-protein flexibility ranking accuracy is quantified by Spearman's rank correlation ($\rho$) between predicted and reference MD protein means, with 95\% confidence intervals for pairwise method differences estimated over 10,000 paired protein-bootstrap resamples (Fig.~\ref{fig:fig2}a; Table~\ref{tab:unified_benchmark}). Across the 30 structured RNAs in the RNADynBench subset (Fig.~\ref{fig:fig2}f; Table~\ref{tab:unified_benchmark}), nucleotide flexibility and global conformational spread are quantified by the mean absolute error ($\mathrm{MAE}$, \AA{}) in $\mathrm{C1'}$ $\mathrm{RMSF}$ and the mean 2-Wasserstein distance ($W_2$, \AA{}) projected onto the first two principal components of reference MD. For the 32 MISATO and 32 PDBbind complexes (Fig.~\ref{fig:fig2}d,e and Table~\ref{tab:unified_benchmark}), we superposed each predicted and reference structure on the mapped atoms of the entire complex in reference frame 24. We then computed the ligand heavy-atom root-mean-Wasserstein distance ($\mathrm{RMWD}$, \AA{}) and the $2$-Wasserstein distance ($W_2$, \AA{}) in the first two principal components fitted jointly to the predicted and reference ligand coordinates. We report the median of each distance across complexes. To assign binding states, we measured native contact retention, the displacement of the ligand centroid after alignment on pocket C$\alpha$ atoms, and minimum distances from the ligand to the pocket and protein. We defined the pocket and native contacts in reference frame~24. For MISATO 1BKY alone, frame~24 lacked native contacts, so we defined the pocket and contacts in frame~0 and scored frames~25--99. We averaged total variation in state occupancy over the 32 complexes in each dataset, with $\mathrm{TV} = \frac{1}{2}\sum_{c} |p_{\mathrm{pred}}(c) - p_{\mathrm{ref}}(c)|$. Supplementary Methods~\ref{sec:supp-benchmark}--\ref{sec:supp-evaluation} detail the inputs, sampling budgets and scoring windows for Figs.~\ref{fig:fig2} and~\ref{fig:fig3}.
We assessed local geometry across 262 systems (86 mdCATH, 82 ATLAS, 32 MISATO, 32 PDBbind and 30 RNADynBench) using the applicable checks for each system (Fig.~\ref{fig:fig2}b,c and Table~\ref{tab:local_geometry}). \textbf{Bond} flags a covalent bond length outside $0.8$--$1.2$ times its matched MD median. \textbf{Angle} flags a valence angle more than $0.35$~rad from its matched MD median. \textbf{Intra} and \textbf{Inter} flag heavy atoms separated by less than $1.0$~\AA{} within or between covalent components, excluding atom pairs within three covalent bonds. Inter applies to the 64 complexes and 13 multicomponent RNAs. \textbf{Chiral} flags a signed-volume inversion at an assigned carbon stereocentre. For RNA, we checked C1$^{\prime}$--C4$^{\prime}$ of each ribose against the ideal configurations for A, C, G and U in the PDB Chemical Component Dictionary. \textbf{Plane} flags a peptide $\omega$ dihedral more than $45^\circ$ from both \emph{cis} and \emph{trans} and applies only to the 232 peptide-containing systems.

The overall rate (\textbf{Any}) counts a frame or draw once if any site triggers an applicable check. It excludes Lennard--Jones repulsion. We averaged output fractions across systems within each cohort, then weighted eligible cohorts equally. We ranked the eight prediction methods with complete coverage by the absolute difference between their overall rate and the reference MD rate. We obtained 95\% intervals from 5,000 bootstrap resamples of systems within cohorts and repeated the analysis after excluding systems with reference MD chirality alerts (Supplementary Methods, Section~\ref{sec:supp-evaluation}). The examples in Fig.~\ref{fig:fig2}c distinguish persistent distortions (one ligand bond shortened in all 99 OriDynamics draws for 6CN8) from intermittent events (Thr195 C$\beta$ inverted in six of 99 BioEmu2 propagation frames for 4BHI).

Motion and temporal correlation across the five matched test sets (262 systems: 86 mdCATH, 82 ATLAS, 30 RNADynBench, 32 MISATO, and 32 PDBbind; Fig.~\ref{fig:fig3}a--d; Table~\ref{tab:matched_temporal}) are quantified within contiguous valid trajectory segments over ordinal frames 25 through each system's endpoint by two dimensionless measures evaluated against reference MD (80-ps frame interval on MISATO; 1.0-ns interval on mdCATH, ATLAS, RNADynBench, and PDBbind): (1) the multi-lag relative root-mean-square error in mean-square displacement ($\mathrm{MSD}$ error), where independent uncalibrated draws are evaluated using twice the sample coordinate variance; and (2) the normalized coordinate autocorrelation area error ($\mathrm{ACF}$ error), computed for each of the first three reference MD principal components over equal frame counts via trapezoidal integration of signed lag differences from zero lag ($\big|\int_0^{\tau_{\max}} (\mathrm{ACF}_{\mathrm{pred}}(\Delta\tau) - \mathrm{ACF}_{\mathrm{ref}}(\Delta\tau))\,\mathrm{d}\Delta\tau\big| / \tau_{\max}$) and averaged across the three components. For monomer ACF, the ordered trajectories cover 86 mdCATH and 82 ATLAS proteins. Independent samples have saved-order ACF scores on the same proteins. For calibrated trajectory methods, lags measure elapsed physical time; for independent ensemble/static samplers and ATLAS PVB, lags index saved outputs ordered by seed and native output or confidence rank. We applied the physical-time comparison to BioEmu2 propagation~\cite{gastegger2026bioemu2,microsoftBioEmu2Propagation} and the output-index comparison to its equilibrium samples; on the 80-ps MISATO cohort (below BioEmu2 propagation's recommended 1--1,000~ns lag range~\cite{microsoftBioEmu2Propagation}), motion overestimation in 4RLT, 6S88 (first-lag C$\alpha$-aligned ligand MSD $7{,}399$~\AA$^2$ versus $0.878$~\AA$^2$ in reference MD) and 1D1P accounted for 99.19\% of summed system errors, raising its 32-complex mean MSD error to 289 compared with medians of 0.644 and 0.551 for BioEmu2 propagation and \lingq{}, respectively (Table~\ref{tab:matched_temporal}). Within each protein--ligand complex, protein C$\alpha$ atoms, initial 10~\AA{} binding-pocket heavy atoms, and ligand heavy atoms receive equal weight (requiring all three regions), and each system contributes equally to cohort and pooled means (Fig.~\ref{fig:fig3}a,b; regional and inter-segment distance traces on calpain domain~VI 1ALW and daunomycin-bound LmrR 3F8F are detailed in Fig.~\ref{fig:fig3}c,d; multi-unit relaxation spectra across $\alpha$-helices, hydrophobic cores, exposed coils, $\beta$-strands, pocket-lining residues, and ligands are reported in Supplementary Fig.~\ref{fig:supp2}a).

\subsection{Conformational sampling, force-field comparators, independent OpenMM PES, and experimental observables}
\label{sec:m7}

Classical and enhanced-sampling reference simulations (Figs.~\ref{fig:fig1}d and~\ref{fig:fig4}a--c) were executed in OpenMM~\cite{eastman2017openmm} across explicit-water force-field combinations---AMBER ff14SB + TIP3P~\cite{maier2015ff14sb}, AMBER ff19SB + TIP4P-Ew / 4-point OPC~\cite{tian2020ff19sb}, and CHARMM36m + TIP3P~\cite{huang2017charmm36m}---alongside Gaussian accelerated MD (OpenMM GaMD, 18--100~ns)~\cite{miao2015gaussian} and Generalized Born Onufriev--Bashford--Case continuum implicit solvents (OBC2; GB1 and GB2 in Fig.~\ref{fig:fig4}b use solute/solvent dielectric constants of $1/78.5$ and $2/80$, respectively, plus GBn2). Explicit-water simulations used periodic boxes ($10$~\AA{} solvent buffer, $0.15$~M NaCl), particle-mesh Ewald (PME) electrostatics ($10$~\AA{} real-space cutoff), hydrogen-bond length constraints, and Langevin integration ($2$-fs timestep, $1$~ps$^{-1}$ friction, 300~K NPT equilibration). In the matched conformational-coverage comparison across 16 complexes (Fig.~\ref{fig:fig4}a), 16 \lingq{} seeds (320 conformations initialized from existing MD history) and three explicit-water PME trajectories totaling 70~ns (600 conformations, including system preparation in recorded runtime) were evaluated against the grid cells occupied by held-out 200-ns reference MD. Multi-step pocket-size transition closure was evaluated across the six of 15 held-out complexes exhibiting at least five transitions out of both states, comparing ordered trajectories against 512 within-segment frame shuffles per complex and lag, alongside pocket RMSF and dynamic cross-correlation matrix (DCCM) comparisons across 13 complexes (Fig.~\ref{fig:fig4}a).

Protein--ligand interfacial hydration geometry (Fig.~\ref{fig:fig4}b,c) was evaluated via pooled candidate polar heavy-atom pair distances ($r \in [2.2, 6.5\text{~\AA}]$) across 116 MISATO complexes, paired $1$-Wasserstein distance changes across 471 chemically matched polar pairs in 23 complexes (relative to fixed starting poses and Amber19/TIP4P-Ew), contact fractions within 4.5~\AA{} across 1,106 pairs in 32 complexes, explicit crystallographic water-bridge geometry on 1IK4 (water W177 at 3.36~\AA{} from Arg150 NH2 and 2.92~\AA{} from ligand phosphate O1P, audited at a $150^\circ$ hydrogen-bond angle cutoff across explicit-water trajectories), and joint pocket-radius/ligand-displacement total variation across 31 complexes (comparing 1 versus 8 seeds). To eliminate circularity in state-bridge pathway evaluation (Fig.~\ref{fig:fig5}c), an independent $17 \times 17 = 289$-point two-dimensional potential-energy surface for AdK (PDB 4AKE $\leftrightarrow$ 1AKE) was computed over $(\theta_{\mathrm{LID}}, \theta_{\mathrm{NMP}})$ via restrained OpenMM AMBER14 + GBn2 minimization, and the reconstructed LIV-binding protein intermediate (1,842~ns, Ile $\mathrm{SASA}=97.6$~\AA$^2$; Fig.~\ref{fig:fig5}d) was tested via four independent 5.0-ns (20.0~ns total) unrestrained explicit-water PME simulations. Harmonic normal-mode baselines used exact unscaled Kirchhoff Gaussian Network Models ($\mathrm{GNM}$, $r_c = 7.3$~\AA{}) and $3N \times 3N$ Hessian Anisotropic Network Models ($\mathrm{ANM}$, $r_c = 13.0$~\AA{}) with zero amplitude fitting (Supplementary Fig.~\ref{fig:supp1}d).

Experimental biophysical observables (Fig.~\ref{fig:fig4}d--f) were evaluated across sequence-deduplicated deposited datasets: (1) \textbf{Solution NMR backbone order parameters ($S^{\text{2}}_{\mathrm{NH}}$)} across 24 proteins and 30 BMRB lists~\cite{ulrich2008bmrb} (including human ubiquitin BMRB 6470): Lipari--Szabo order parameters~\cite{lipari1982modelfree} were computed from aligned $\mathrm{N\text{--}H}$ unit vectors $\hat{\mu}_i$ as $S^2_{\mathrm{NH}} = \xi_{\mathrm{lib}} \cdot \frac{3}{2}\big(\langle (\hat{\mu}_i(t)\cdot\hat{\mu}_i(t'))^2\rangle - \frac{1}{3}\big)$ ($\xi_{\mathrm{lib}} = 0.89$), reporting mean absolute error against PME and OBC2; (2) \textbf{Scalar $^{\text{3}}J_{\mathrm{HN,H}\alpha}$ couplings} across 22 BMRB proteins (1,159 paired couplings): ensemble-averaged from backbone $\phi$ dihedrals via the empirical Karplus relation $^3J(\phi) = 6.51\cos^2(\phi - 60^\circ) - 1.76\cos(\phi - 60^\circ) + 1.60$~Hz, reporting paired within-protein RMSE differences with 95\% bootstrap intervals; (3) \textbf{Alternate crystallographic conformers (AltLoc-60)} across 60 high-resolution crystal structures containing 689 alternate-position atoms (51 determined at 80--150~K, five at 273--300~K, and four without reported temperature): initialized from conformer~A alone, scoring the fraction of sites approached within 1.0~\AA{} of withheld conformer~B across 200 \lingq{} samples per site alongside isotropic B-factor correlations $B_i = (8\pi^2/3)\langle \|\Delta r_i\|^2\rangle$; and (4) \textbf{Native hydrogen-exchange protection}: amide log-protection factors $\ln P_i = \beta_c N_{c,i} + \beta_h N_{h,i}$ ($\beta_c = 0.35$, $\beta_h = 2.0$, heavy-atom contact cutoff 6.5~\AA{}, amide H-bond cutoff 2.4~\AA{}) compared against deposited BMRB protection factors in six proteins (including 13 strongly protected ubiquitin amides) and strong-versus-weak protection classifications across seven proteins and eight conditions in Start2Fold~\cite{pancsa2016start2fold} (with protein-bootstrap 95\% intervals).

\subsection{Zero-MSA cryptic pocket opening, blind 6-DOF docking, and doorway-entry (\texorpdfstring{$k_{\text{2}}$}{k₂}) protocols}
\label{sec:m8}

Cryptic pocket opening (Fig.~\ref{fig:fig6}a,b) was evaluated starting strictly from closed ligand-free (\emph{apo}) crystal coordinates in the zero-MSA inference setting with zero ligand conditioning~\cite{cimermancic2016cryptosite}. Across the eight-complex cryptic-pocket panel (Fig.~\ref{fig:fig6}a), generated \emph{apo} conformations were superposed onto the pocket-aligned \emph{holo} reference and scored in AutoDock Vina~\cite{trott2010autodock} (\texttt{-\kern0pt-score\_only} with local polar-hydrogen optimization) at the crystallographic ligand pose; receptor conformations yielding an attractive interaction score ($\Delta G_{\mathrm{Vina}} < 0$~kcal/mol) were classified as accommodating the reference pose and compared against the starting closed \emph{apo} structure, full-MSA Boltz-2, and full-MSA BioEmu2. On the five-complex subset (KRAS G12C + sotorasib, KIF11 + monastrol, HIV-1 protease + XK263, IL-2 + SP4206, and HSP90 + VHD; Fig.~\ref{fig:fig6}b), blind docking was performed in AutoDock Vina into the generated receptor states, reporting Top-1 heavy-atom ligand $\mathrm{RMSD}$ relative to the experimental co-crystal.

Coupled all-atom receptor--ligand doorway simulations (Fig.~\ref{fig:fig6}c--e) placed the small molecule outside the closed \emph{apo} binding site within the 18~\AA{} encounter envelope (zero-MSA inference; for KRAS G12D--MRTX1133~\cite{hallin2022mrtx1133}, initialized from closed \emph{apo} PDB 4OBE and evaluated against \emph{holo} PDB 7RPZ alongside five independent 150-ns explicit-water PME MD runs). Across the separate eight-target doorway benchmark (Fig.~\ref{fig:fig6}d), candidate conformations were ranked by pocket-interaction score to distinguish the prospective Top-1 ranked candidate from the Top-5 minimum evaluation statistic (minimum reference heavy-atom ligand $\mathrm{RMSD}$ among the five highest-ranked candidates), compared against closed-\emph{apo} docking and explicit-water MD endpoint means and standard deviations. HSP90 ligand accommodation and HIV-1 protease flap-gate height trajectories were summarized as means $\pm$ s.d.\ across $n = 12$ model repeats per system versus explicit-water MD repeats ($n = 3$ and $5$, respectively; Fig.~\ref{fig:fig6}e), where the shared horizontal axis aligns model progression with MD elapsed time rather than defining a calibrated physical kinetic clock. Gate-versus-ligand temporal ordering (Fig.~\ref{fig:fig6}d) was quantified by normalized time-lagged cross-correlation lead--lag indices under the plotting convention in which negative values denote gate-leading pocket opening and positive values denote ligand-leading motion.

\subsection{300~K kinetic decoy triage (\texorpdfstring{$S_{\mathrm{dyn}}$}{S\_dyn}), wet-lab SPR \texorpdfstring{$k_{\mathrm{off}}$}{k\_off}, and \texorpdfstring{\emph{apo}}{apo} MBP paramagnetic NMR}
\label{sec:m9}

In the archived pose-discrimination analysis under generated thermal motion (Fig.~\ref{fig:fig6}f, left/middle; Supplementary Figs.~\ref{fig:supp6}c and~\ref{fig:supp7}b,c), 1,380 co-folded protein--ligand poses were assembled across $n=116$ complexes (including post-2025 structures). Overconfident false positives were defined in evaluation as candidate poses assigned static $\mathrm{ipTM} \ge 0.80$ despite ligand heavy-atom $\mathrm{RMSD} > 2.5$~\AA{} from the experimental crystal. Each candidate pose was subjected to short 300~K \lingq{} rollouts without access to the experimental reference, and the 300~K kinetic stability score $S_{\mathrm{dyn}}$ summarized pocket-aligned ligand displacement stability and persistence of initial candidate-pose protein--ligand contacts, evaluated by $\mathrm{AUROC}$ and false-positive rejection rate.

Wet-lab dissociation-rate associations (Fig.~\ref{fig:fig6}f, right) were evaluated across 42 congeneric HSP90 inhibitors with experimentally measured surface plasmon resonance (SPR) dissociation rate constants ($\log_{10} k_{\mathrm{off}}$) and equilibrium dissociation constants ($\log_{10} K_d$). Using the trajectory-derived ATP-lid $\mathrm{RMSD}$ readout for \lingq{}, raw associations were computed as Spearman rank correlations with $\log_{10} k_{\mathrm{off}}$ ($\rho = 0.445$ across $n = 42$). For $\log_{10} K_d$ adjustment ($\rho = 0.380$ across $n = 42$), the method score, $\log_{10} k_{\mathrm{off}}$, and $\log_{10} K_d$ were each converted to ranks, score ranks and $\log_{10} k_{\mathrm{off}}$ ranks were regressed separately onto $\log_{10} K_d$ ranks via ordinary least squares with an intercept, and their residuals were correlated (complete cases: $n = 42$ overall and $n = 34$ in the non-loop subset excluding loop-variable analogues for \lingq{} and Boltz-2; $n = 41$ and $n = 33$ for BioEmu2 without imputation). Within the $n = 34$ non-loop subset, the combined readout sums the within-subset ranks of the \lingq{} lid-$\mathrm{RMSD}$ score and the Boltz-2 affinity score prior to correlating with $\log_{10} k_{\mathrm{off}}$.

For ligand-free maltose-binding protein (\emph{apo} MBP; Fig.~\ref{fig:fig6}g; Supplementary Fig.~\ref{fig:supp3}), nine local conformational continuations (nominal 1-ns conditioning interval, 100 future frames per run) were launched from a shared parent history seeded from open PDB 1OMP without NMR restraints in the generation loss. Generated conformations were evaluated against solution-NMR observables~\cite{tang2007open,shen2026twoconformer} on a rigid-domain surrogate constructed from open reference 1OMP by applying each frame's relative C-terminal domain rotation and translation (residues 115--251 and 334--370) with respect to the N-terminal domain (residues 5--105 and 266--313; closure axis defined against closed PDB 3MBP). Under the established 84:16 population mixture of open 1OMP and minor intermediate species, residual dipolar couplings ($\mathrm{RDC}$s; 543 retained measurements across 215 peptide planes, invariant-core pruning at 0.5~\AA{}, planar amide-hydrogen reconstruction within $5^\circ$) were evaluated by 5-fold block cross-validation ($\lfloor\texttt{plane\_index}/10\rfloor \bmod 5$), fitting alignment tensors by least squares on four blocks and assembling held-out predictions to compute $Q$ relative to the single-state nested-CV baseline ($Q = 0.1789$; candidate admission threshold $Q \le 0.1789 + 0.002 = 0.1809$, admitting 882 valid local frames). Paramagnetic relaxation enhancement ($\mathrm{PRE}$ $\Gamma_2$) rates were predicted across 430 observations (222 cross-domain) from spin labels D41C and S211C (50 six-conformer rotamer ensembles per tag and state transferred in local C$\alpha$ frames, with tag correlation times of 24.2 and 19.6~ns) via $\Gamma_2^{\mathrm{mix}} = 0.84\,\Gamma_2^{\mathrm{1OMP}} + 0.16\,\Gamma_2^{\mathrm{cand}}$. Among the 882 RDC-admissible frames, selecting the candidate that minimized unweighted cross-domain $\mathrm{PRE}$ $\mathrm{RMSE}$ (seed 606, frame 45) yielded $3.03\text{ s}^{-1}$ versus $4.27\text{ s}^{-1}$ for deposited solution-NMR intermediate 9PGN~\cite{shen2026twoconformer} ($-29.2\%$, with selected $\mathrm{RDC}$ $Q = 0.1795$). Cavities were quantified with fpocket on the common set of 2,857 shared heavy atoms (omitting incomplete atoms at residues 1--4 and 270) and matched by lining-residue Jaccard similarity $\ge 0.5$ to $\{83, 86, 87, 89, 91, 94, 98, 305\}$, identifying a 198.8~\AA$^3$ cavity in the selected conformer that recurred across 65 of 90 decimated non-initial frames (every tenth frame per run) and in all nine continuations.

\subsection{Distal (\texorpdfstring{$>$8~\AA{}}{>8 Å}) response localization, KRAS G12C resistance, and functional mutation benchmarks}
\label{sec:m10}

Distal structural-response localization (Fig.~\ref{fig:fig7}b; complementary wild-type zero-mutation DCCM allostery, folding stability, and effector/receptor switching in Supplementary Fig.~\ref{fig:supp5}) was evaluated against deep mutational scanning (DMS) benchmarks on PSD95-PDZ3 and KRAS after excluding all residues with any heavy atom within 8.0~\AA{} of the reference ligand or peptide site. Starting from the wild-type complex without supplied initial velocities, per-residue scores from conditional retrodiction ($-t$) and forward generation ($+t$)---using directional reverse and direct forward displacement readouts on PSD95-PDZ3 and dynamic cross-correlation matrix (DCCM) coupling readouts on KRAS (reverse $\mathrm{AUROC}$s of $0.711$ and $0.742$, respectively)---were compared against 45-ns explicit-water TIP3P MD ($+t$), exact ANM, and static inverse-distance $1/d$ controls.

Mutational response evaluations (Fig.~\ref{fig:fig7}a,c--g) used a zero-mutant-crystal protocol in which point substitutions were introduced \emph{in silico} onto the wild-type complex via side-chain rotamer placement and local steric relaxation without experimental mutant crystal coordinates. Across the 16 clinically observed KRAS G12C variant--drug combinations evaluated against cellular fold-resistance ratios (WT, V8E, H95D/Q/R, Q99L, R68S, and Y96D paired with adagrasib or sotorasib~\cite{awad2021acquired}; five independent repeats per combination; Fig.~\ref{fig:fig7}c,d), the primary trajectory score was computed as
\begin{equation}
S = 0.35\,E_0 + 0.65\big(0.5\,E_{\mathrm{M1}} + 0.5\,E_{\mathrm{L10}}\big) + 1.8\,R_{\mathrm{M1}},
\end{equation}
where $E_0, E_{\mathrm{M1}},$ and $E_{\mathrm{L10}}$ denote AutoDock Vina interaction summaries (kcal/mol) at $t=0$ and averaged across valid M1 (1~ns) and L10 (10~ns) frames, and $R_{\mathrm{M1}}$ denotes pocket-aligned ligand heavy-atom $\mathrm{RMSD}$ (\AA{}) across M1. Repeat-matched wild-type scores for the same drug were subtracted prior to averaging across the five repeats ($\Delta S = \frac{1}{5}\sum_{r=1}^{5}(S_{\mathrm{mut},d}^{(r)} - S_{\mathrm{WT},d}^{(r)})$, horizontal error bars $\mathrm{SD}(\mathrm{ddof}=1)/\sqrt{5}$), classifying combinations with experimental fold-resistance $\ge 10\times$ and mean $\Delta S > 0.35$ as resistant.

For IsPETase variants bound to a five-repeat polyethylene terephthalate (PET) oligomer ($n=8$ variants including FAST-PETase~\cite{lu2022machine}; five repeats; Fig.~\ref{fig:fig7}e,f), substrate retention was scored by negative M1 ligand $\mathrm{RMSD}$ ($-R_{\mathrm{M1}}$, without WT subtraction) on the primary readout ($\rho = 0.524$) and by the alternative composite $-(2.5\,R_{\mathrm{L10}} + 0.4\,E_{\mathrm{M1}})$ ($\rho = 0.833$). For maltose-bound \emph{holo} MBP variants (WT, I329Y, A96W, A96F, A96W/I329A, and I329K~\cite{seo2014conformational}; Fig.~\ref{fig:fig7}g), the 23-heavy-atom maltose ligand from PDB 1ANF was paired with PyMOL mutagenesis rotamer placement (prioritizing side-chain contacts $<2.0$~\AA{}, overlap penalty $<2.6$~\AA{}, and minimum-distance tie-breaking across both mutation orders for the double mutant), pH~7.4 protonation, and two-stage backbone-restrained (1,000 and 100~kJ\,mol$^{-1}$\,nm$^{-2}$) AMBER ff14SB/OBC2 local input minimization; three retained 10-ns \texttt{raw\_zero} continuations (seeds 202, 303, and 404; 200 future frames each) were aligned solely on N-terminal C$\alpha$ atoms (residues 5--105 and 266--313) without secondary ligand fitting or geometry-based frame filtering, reporting variant mean $\pm$ sample $\mathrm{SEM}$ ($\mathrm{ddof}=1$) of negative maltose heavy-atom $\mathrm{RMSD}$ against $7\,^\circ\mathrm{C}$ isothermal titration calorimetry $\log_{10}(K_{d,\mathrm{WT}}/K_{d,\mathrm{variant}})$ ($\rho = 0.714$). Across the 43-complex functional benchmark (Fig.~\ref{fig:fig7}f), both plotted series report identical supplied composites for the pooled 43-complex set and Pan-KRAS BI-2865 ($n=9$; $2.5\,\Delta R_{\mathrm{L10}} + 0.4\,\Delta E_{\mathrm{M1}}$, $\rho = 0.537$ and $0.483$) and for Lung EGFR ($n=10$; $0.35\,\Delta E_0 + 0.65(\Delta E_{\mathrm{M1}} + 3\,\Delta R_{\mathrm{L10}})$, $\rho = 0.842$), while comparing the primary readouts from Fig.~\ref{fig:fig7}d,e against alternative composites on KRAS ($n=16$; $0.35\,E_0 + 0.65(E_{\mathrm{M1}} + 2\,R_{\mathrm{M1}})$ differenced against same-drug WT, $\rho = 0.824$) and IsPETase ($n=8$; $-(2.5\,R_{\mathrm{L10}} + 0.4\,E_{\mathrm{M1}})$, $\rho = 0.833$), alongside static AutoDock Vina, 3-ns explicit-water MD ligand-$\mathrm{RMSD}$ shifts, and Boltz-2 affinity predictions. Unweighted ordinary least-squares trend lines and two-sided Spearman correlations ($\rho$) in Fig.~\ref{fig:fig7}d--g are evaluated on variant or combination means. Whenever continuum force-field MM/GBSA energies were evaluated over generated frames (Supplementary Fig.~\ref{fig:supp7}d), frames failing short-range steric checks ($d_{ij} < 1.08$~\AA{} or $E_{\mathrm{LJ}} > 100$~kJ/mol) were excluded and per-trajectory energies were summarized via the sample median rather than the arithmetic mean; on 4C5W, for example, the clash-filtered median was $+29.8\text{ kcal/mol}$ compared with an unfiltered arithmetic mean of $+4{,}543\text{ kcal/mol}$.

Cross-paradigm operating-regime audits (Supplementary Figs.~\ref{fig:supp6} and~\ref{fig:supp7}c,d) pooled 4,535 runs to characterize conformational step ceilings, solvation regimes, and cross-target pose rescoring. Across $n = 44$ dual-start pocket side-chain pairs, 20-ns explicit-water MD exhibited linear Hookean convergence ($44/44$ positive convergence, Spearman $\rho = +0.73$, slope $1.21$), whereas a single cold-started 20-step neural denoising window approached an asymptotic displacement ceiling of ${\sim}1.44$~\AA{} (Supplementary Fig.~\ref{fig:supp6}b). In the $112 \times 50\text{-ns}$ three-regime practitioner benchmark (Supplementary Fig.~\ref{fig:supp6}d), 6.5-s \lingq{} rollouts matched 50-ns explicit-water MD at $270\times$ speed on local gating loops and side-chain switches ($0.5\text{--}2.6$~\AA{} across PTP1B, ABL1, CDK2, and T4L; Regime~III), whereas explicit-water MD remained superior on the solvent-wedged cryptic cleft of TEM-1 $\beta$-lactamase~\cite{bowman2012equilibrium} (${\sim}86\%$ versus ${\sim}28\%$ cross-state gap closure; Regime~II), and large-amplitude domain hinges (${>}4$~\AA{} in AdK and ALLBP; Regime~I) required multi-window rollouts or two-endpoint bridges. Under strict held-out-target generalization splits, rescoring static poses with single-frame geometric descriptors left Boltz-2 ipTM discrimination unchanged ($\mathrm{AUROC}$ $0.807 \rightarrow 0.808$; Supplementary Fig.~\ref{fig:supp7}c).

%% file: sections/acknowledgements.tex
\section*{Acknowledgements}

We acknowledge computational support from the Tianqiong supercomputer for the protein--ligand molecular dynamics simulations.

%% file: supplementary/si_overview.tex
\phantomsection
\section*{Supplementary Information}
\addcontentsline{toc}{section}{Supplementary Information}
\label{sec:si}

\phantomsection
\subsection*{Supplementary Methods}
\addcontentsline{toc}{subsection}{Supplementary Methods}
\begingroup
\clubpenalty=10000
\widowpenalty=10000
\setcounter{subsubsection}{0}
\renewcommand{\thesubsubsection}{S\arabic{subsubsection}}
\renewcommand{\theHsubsubsection}{suppmethods.\arabic{subsubsection}}
\titleformat{\subsubsection}
  {\sffamily\bfseries\color{GroupSubheading}}{\thesubsubsection.}{0.5em}{#1}
\titlespacing*{\subsubsection}{0pt}{2.6ex}{1ex}

\subsubsection{Benchmark datasets and sampling budgets}
\label{sec:supp-benchmark}
\noindent\textbf{Matched test systems.}
The ensemble comparison in Fig.~\ref{fig:fig2} covers 262 systems. Of the 90 mdCATH domains in the aSAM test split~\cite{janson2025asam}, 86 had at least 400 frames in replica~0 at 320~K. We used these domains and all 82 proteins in the AlphaFlow ATLAS test split~\cite{jing2024alphaflow}. From each of the RNADynBench structural generalization and high-flexibility test sets~\cite{huang2026rnadyn}, we selected 15 RNAs, five per length group ($\leq 40$, 41--100 and $>100$ nucleotides).

The 32 MISATO complexes came from the official MD test split~\cite{siebenmorgen2024misato}. The 32 PDBbind complexes~\cite{wang2004pdbbind} represent distinct protein clusters. The MISATO test split includes 30 of them. The other two, 3OTX and 4FS3, are absent from all three official MISATO splits (training, validation and test). The in-house reference MD trajectories for these complexes span 100, 200 or 500~ns. In both sets, we selected eight examples each of stable binding, pocket rearrangement, ligand pose change and ligand migration or escape, based on the reference MD trajectories.

\noindent\textbf{Scoring coverage and sampling.}
For local geometry, reference MD and eight prediction methods cover all 262 systems. Three methods cover the 232 proteins and complexes, and three cover only the 168 protein monomers. Figure~\ref{fig:fig3} uses up to 262 systems, including 32 PDBbind complexes with the regional temporal comparisons. The monomer saved-order ACF comparisons for independently sampled structures cover 86 mdCATH and 82 ATLAS proteins. Table~\ref{tab:supp-sample-budgets} gives the sample counts for methods that generate independent structures. For trajectory methods, the observed starting structure was excluded from scoring. Ensemble comparisons used the available draws for each system. For time correlations, we matched the number of predicted and reference outputs within each system.

\begin{center}
\begin{minipage}{\linewidth}
\renewcommand{\thetable}{S1}
\captionof{table}{Independent structures per system in the matched comparison.}
\label{tab:supp-sample-budgets}
\centering
\begin{benchmarkvalues}
\begin{tabularx}{\linewidth}{@{\hspace{2pt}}Xr@{\hspace{25pt}}XX@{\hspace{2pt}}}
\benchmarkhead{1}
\textbf{Test set} & \textbf{Systems} & \textbf{Draws per system} & \textbf{Reference interval} \\
\benchmarkheadrule
mdCATH & 86 & 399 & 1 ns \\
ATLAS & 82 & 99 & 1 ns \\
RNADynBench & 30 & 100 & 1 ns \\
MISATO & 32 & 99 & 80 ps \\
PDBbind & 32 & 99, 199 or 499 & 1 ns \\
\bottomrule
\end{tabularx}
\end{benchmarkvalues}
\begin{benchmarknotes}
The three PDBbind budgets applied to 12, 4 and 16 complexes, respectively. The reference interval describes the MD series. Each independent draw carries equal weight in the ensemble statistics.
\end{benchmarknotes}
\end{minipage}
\end{center}

\subsubsection{Baseline models and inference settings}
\label{sec:supp-baselines}
\noindent\textbf{Trajectory prediction.}
\lingq{} used the fixed-interval inference procedure in Section~\ref{sec:m4}, with forward seed 101. BioEmu2 propagation started from the first MD structure and conditioned each subsequent transition on the preceding prediction. Each transition used 200 EDM diffusion steps, with seeds starting at 101 and increasing by one per transition. On MISATO, the requested 80-ps interval falls below the recommended 1--1,000-ns range~\cite{microsoftBioEmu2Propagation}. BioKinema used the released \texttt{sqrt} weights ($\beta=0.5$), one observed starting structure, seed 101, 20 diffusion steps and 10 recycling cycles on both monomer and both complex test sets. ConfRover used the base 20M v1.0 checkpoint, the initial MD structure, seed 101 and 200 diffusion steps at a 1-ns output interval on the two monomer sets.

MDGen used its ATLAS checkpoint and seed 101 to generate monomer trajectories from the initial MD structure at 0.4-ns intervals. Every fifth native frame coincided with a 2-ns reference time point. We used this spacing for its matched flexibility estimate and omitted MDGen from the 1-ns comparison in Fig.~\ref{fig:fig3}. PVB used dataset-specific weights for mdCATH, ATLAS and MISATO. The mdCATH and MISATO outputs matched the reference intervals. The ATLAS output interval was unresolved, so only its saved-order autocorrelation entered Fig.~\ref{fig:fig3}. On PDBbind, PVB used the MISATO checkpoint at 80~ps. Its outputs and reference MD share an exact 2-ns grid, outside the 1-ns comparison. NeuralMD-SDE conditioned on two observed structures and supplied ligand coordinates only. Its ligand scores were excluded from the three-region complex averages.

\noindent\textbf{Independent conformations and repeated structure predictions.}
BioEmu2 equilibrium drew structures from the molecular composition without initial MD coordinates, using the native 200-step EDM sampler and incrementing the seed from 101 for successive draws. OriDynamics sampled from the initial MD structure with seed 101 on monomers and complexes. On the two monomer sets, AlphaFlow-MD used the public base weights, the protein sequence and MSA, ten flow steps, seed 101 and no template. OpenDDE used one random-number stream initialized with seed 101, 200 diffusion steps and ten recycling cycles. Protein runs used the supplied MSA. Templates and RNA MSAs were disabled for OpenDDE.

For AlphaFold~3, Boltz-2, Protenix and Mol-1, we used ensembles of repeated structure predictions. Each method had 100 archived candidates per system. The retained archive used seeds 101--110 for AlphaFold~3, Protenix and Mol-1, and seeds in the range 101--111 for Boltz-2. When 99 were required, we retained the first 99 after sorting by the SHA-256 hash of the system identifier, method, seed and sample index. For the 100-draw RNADynBench ensembles we kept all candidates. For larger ensembles we kept all 100 candidates and generated the remainder in groups of up to ten per seed, starting at seed 1201. Confidence scores did not determine inclusion. Protenix used the base default v1.0.0 weights and ten recycling cycles. Mol-1 used the base weights and 20 cycles. Both used 200 diffusion steps. Each of the four models contributed 58,568 structures across the 262 ensemble systems.

\noindent\textbf{Single-GPU throughput and backbone flexibility (Fig.~\ref{fig:fig1}d).}
We used each method's native inference pipeline and measured throughput in rollouts per hour on one NVIDIA GPU. We calculated the Pearson correlation between predicted backbone C$\alpha$ RMSF and the 200-ns explicit-water PME reference across the Holo-32 and \emph{apo} cohorts. A \lingq{} rollout comprised the starting structure and 20 generated frames. Neural sampling alone took 2.6~s per rollout (1,385 per hour, $r=0.85$). With local relaxation, throughput was 190 rollouts per hour (18.9~s per rollout, $r=0.86$).

Eleven static co-folding models, including AlphaFold~3, Boltz-2, Chai-1 and Protenix, had correlations near $r=0.34$. The eleven generative comparators were MDGen, MarS-FM, AlphaFlow, Mac-Diff, ProTDyn, ESMFlow, BioEmu~\cite{lewis2025bioemu}, BioKinema, BioKinema-L, BioEmu2~\cite{gastegger2026bioemu2} and ConfRover. Their correlations ranged from 0.39 to 0.82 at 17--328 rollouts per hour (11~s to 3.5~min per target). The explicit-water comparators comprised 20-ns PME and 18--100-ns OpenMM GaMD simulations~\cite{miao2015gaussian,eastman2017openmm}. These gave correlations of 0.59--0.94 at 0.33--1.44 runs per hour (0.7--3.1~h of GPU integration).

\subsubsection{Evaluation protocols and temporal alignment}
\label{sec:supp-evaluation}
\noindent\textbf{Conformational and geometric comparisons (Fig.~\ref{fig:fig2}).}
For monomers we ranked proteins by their mean C$\alpha$ RMSF after backbone superposition. For the ligand RMWD and PCA distances, we superposed each predicted and reference structure on the mapped atoms of the whole complex in reference frame 24, then extracted the ligand coordinates. The joint PCA basis was fitted to the ligand coordinates from both ensembles, giving prediction and MD equal total weight. We computed $W_2$ in the first two components with squared distances normalized by the number of ligand atoms. The state assignment used native protein--ligand contacts, ligand-centroid displacement after pocket alignment, and minimum distances to the pocket and protein. For RNADynBench, the PCA basis was fitted to reference C1$'$ coordinates alone. In the six geometry checks of Section~\ref{sec:m6}, each output contributed once to the overall alert fraction if any site triggered a check. Figure~\ref{fig:fig2}c reports the fraction of outputs affected at the illustrated site. For PDBbind system 6S7Z, ligand ensemble and geometry comparisons used the common reference window of frames 25--40. Of its 99 requested future frames, 40 were accepted and 59 were placeholders.

Six systems had chirality alerts in reference MD (1H46, 6S7Z, 2RFY, 3tk8C02, 1CSL and 1ET4). Recomputing the five cohort means after excluding these systems gave overall rates of 2.01\% for \lingq{} and 0.52\% for reference MD across the remaining 256 systems. In 1CSL and 1ET4, three ribose stereocentres already had the opposite configuration to the chemical dictionary in the initial coordinates and retained it throughout the 76 scored reference frames in each system.

\noindent\textbf{Time and output order (Fig.~\ref{fig:fig3}).}
The matched ACF window began at ordinal frame 25 and ended at 99 for ATLAS and MISATO, 399 for mdCATH, 100 for RNADynBench, and 40, 99, 199 or 499 for PDBbind. We superposed both series on reference frame 24 using protein C$\alpha$ or RNA C1$'$ atoms. Within each region we fitted three principal components to MD and projected both series onto those axes. A lag of $k$ used all $N-k$ pairs in an $N$-frame window. Positive lags were 1, 2, 5 and 10 frames for MISATO and RNADynBench. The other sets used the eligible lags from 1, 2, 10, 20 and 50 frames, up to one fifth of the time span. Section~\ref{sec:m6} gives the MSD and ACF error definitions.

For independent draws, the expected MSD was twice the coordinate variance. For ACF we used the saved array order for BioEmu2 equilibrium, OriDynamics, AlphaFlow-MD and OpenDDE. We sorted AlphaFold~3, Protenix and Mol-1 outputs by numeric seed and native sample number. Boltz-2 used numeric seed and its within-seed confidence rank. Lags in these comparisons count outputs. For complexes, the system score averaged the protein C$\alpha$, initial 10-\AA{} pocket heavy-atom and ligand heavy-atom errors with equal weights, requiring all three regions. Each system contributed once to the pooled mean in Fig.~\ref{fig:fig3} and to its test-set mean in Table~\ref{tab:matched_temporal}.

\clearpage
\endgroup
\phantomsection
\subsection*{Supplementary Figures}
\addcontentsline{toc}{subsection}{Supplementary Figures}

\begin{inlineresultsfigure}[suppfigure]{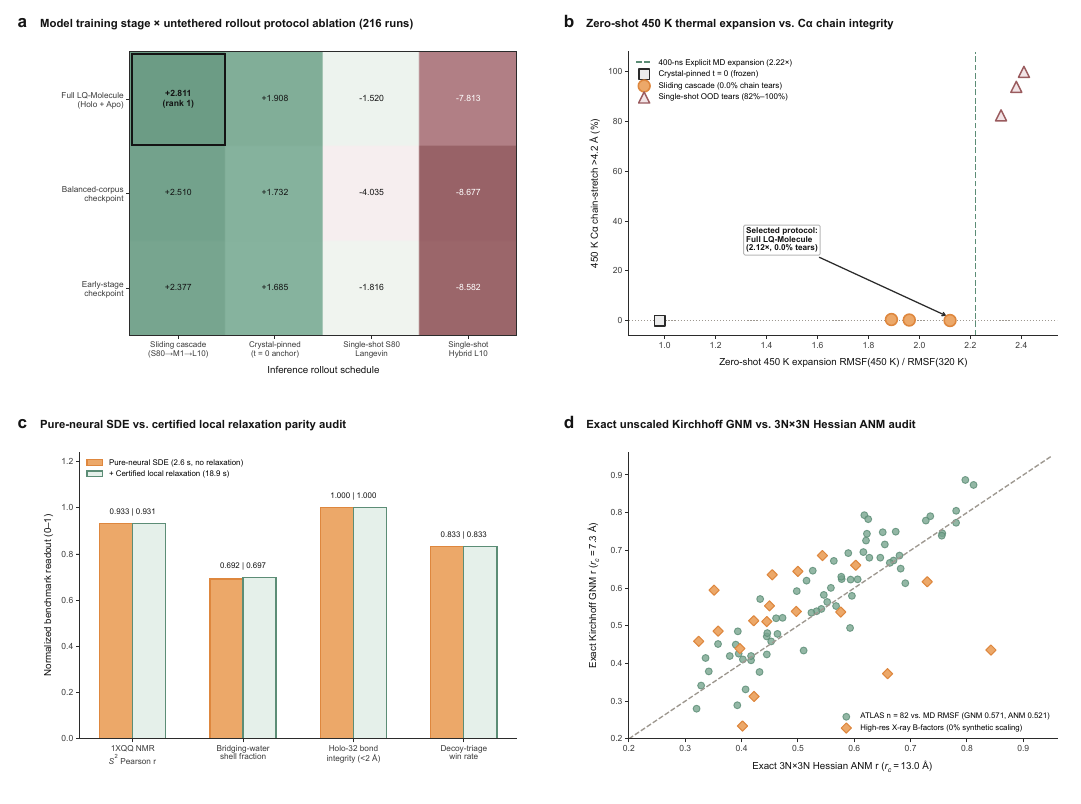}
\caption{\figurecaptiontitle{Untethered multi-window rollout ablation ($216$-grid), 450~K chain integrity, pure-neural parity audit, and exact unscaled GNM/ANM baselines.} In c, the NMR $S^2$ correlations and bridging-water shell fractions were similar with and without local relaxation. Bond integrity and the decoy-triage win rate were identical at the reported precision.}
\label{fig:supp1}
\end{inlineresultsfigure}

\begin{inlineresultsfigure}[suppfigure]{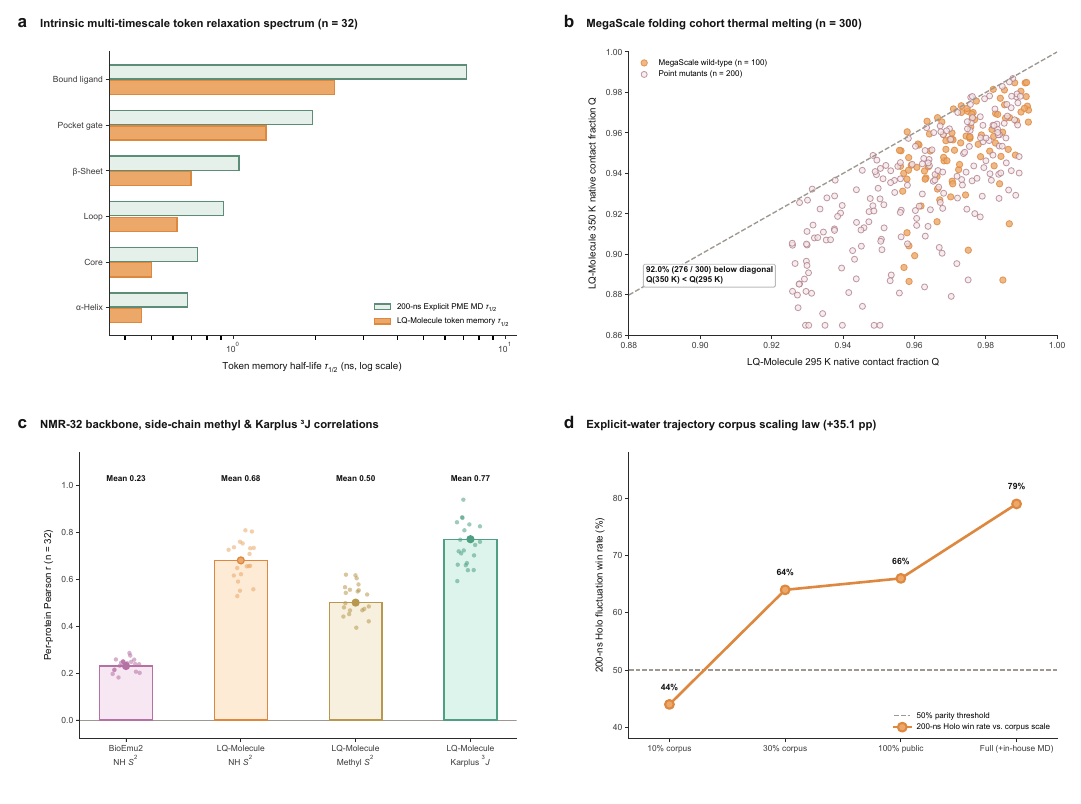}
\caption{\figurecaptiontitle{Multi-timescale relaxation spectrum ($n=32$), MegaScale $300$-protein thermal melting, per-protein NMR distributions, and the effect of training corpus size.} In d, the win rate for the 200-ns fluctuation comparison on ligand-bound complexes rose by 35.1 percentage points from the 10\% training subset to the full corpus augmented with in-house MD trajectories.}
\label{fig:supp2}
\end{inlineresultsfigure}

\begin{inlineresultsfigure}[suppfigure]{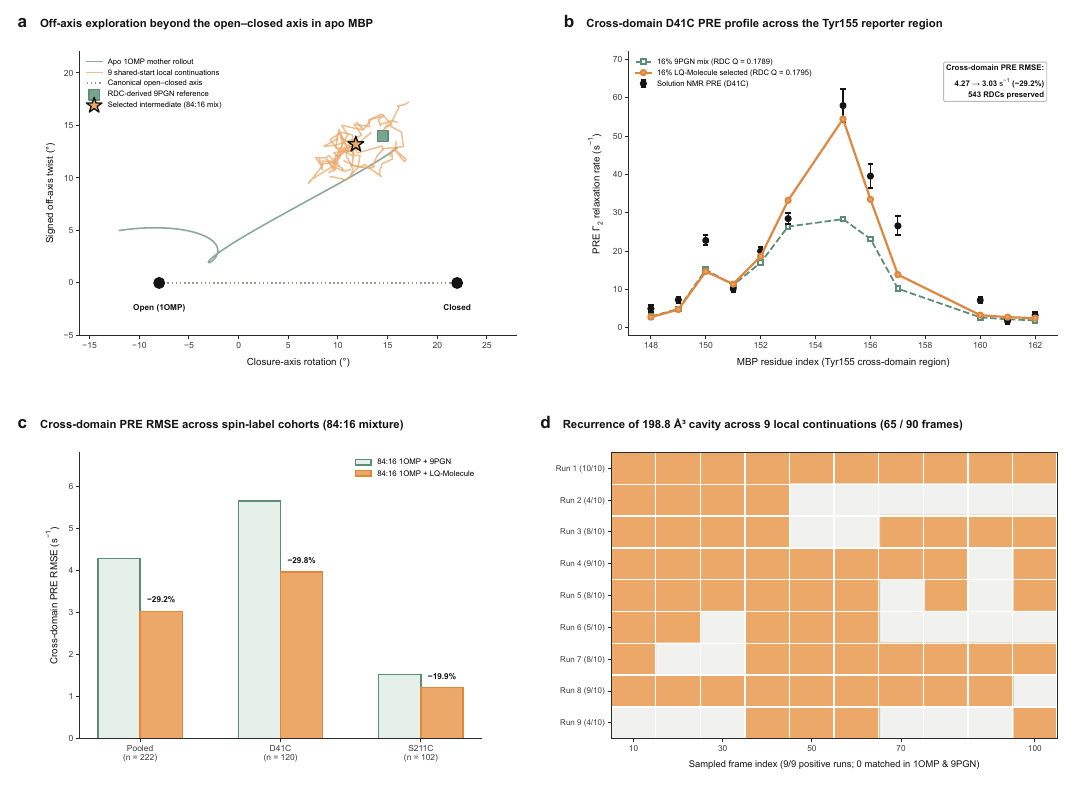}
\caption{\figurecaptiontitle{NMR-guided conformational exploration of MBP uncovers an off-axis intermediate (cross-domain PRE error $-29.2\%$) and a recurring 198.8~\AA$^3$ cavity ($65/90$ sampled frames across $9/9$ continuations).}}
\label{fig:supp3}
\end{inlineresultsfigure}

\begin{inlineresultsfigure}[suppfigure]{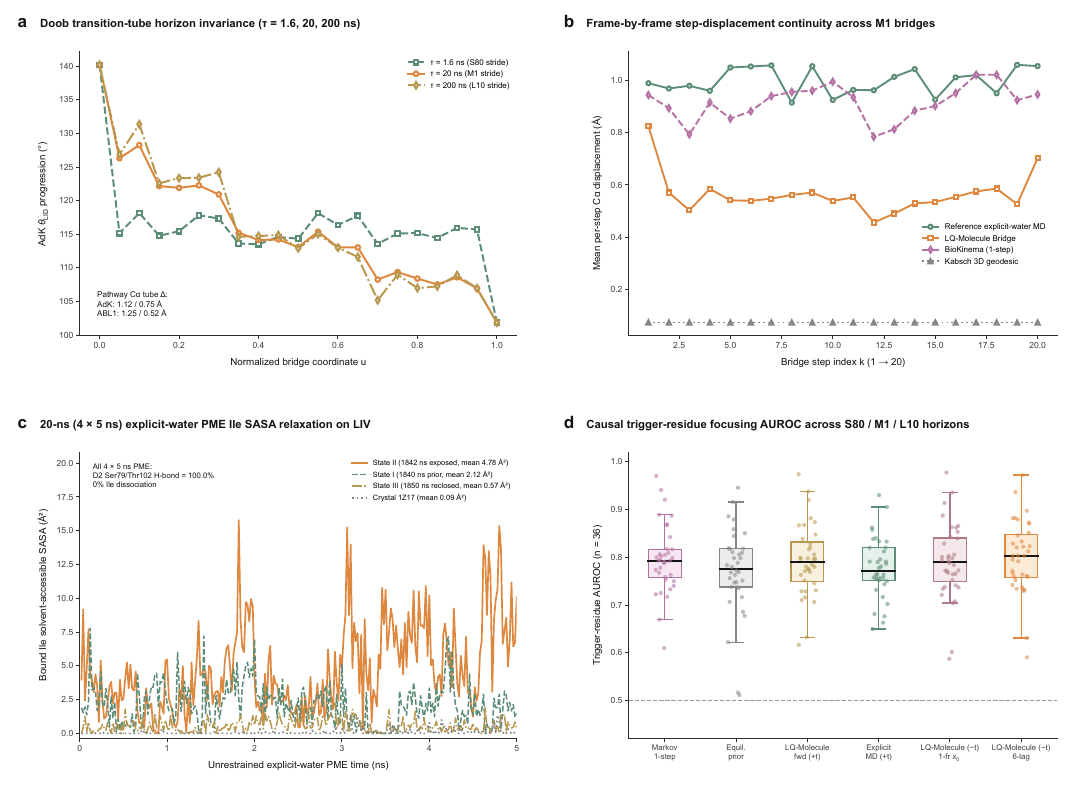}
\caption{\figurecaptiontitle{Doob transition-tube invariance across $\tau = 1.6\text{--}200$~ns, M1 per-step continuity, four 5-ns explicit-water PME simulations of LIV, and residue-level transition AUROC across scales.}}
\label{fig:supp4}
\end{inlineresultsfigure}

\begin{inlineresultsfigure}[suppfigure]{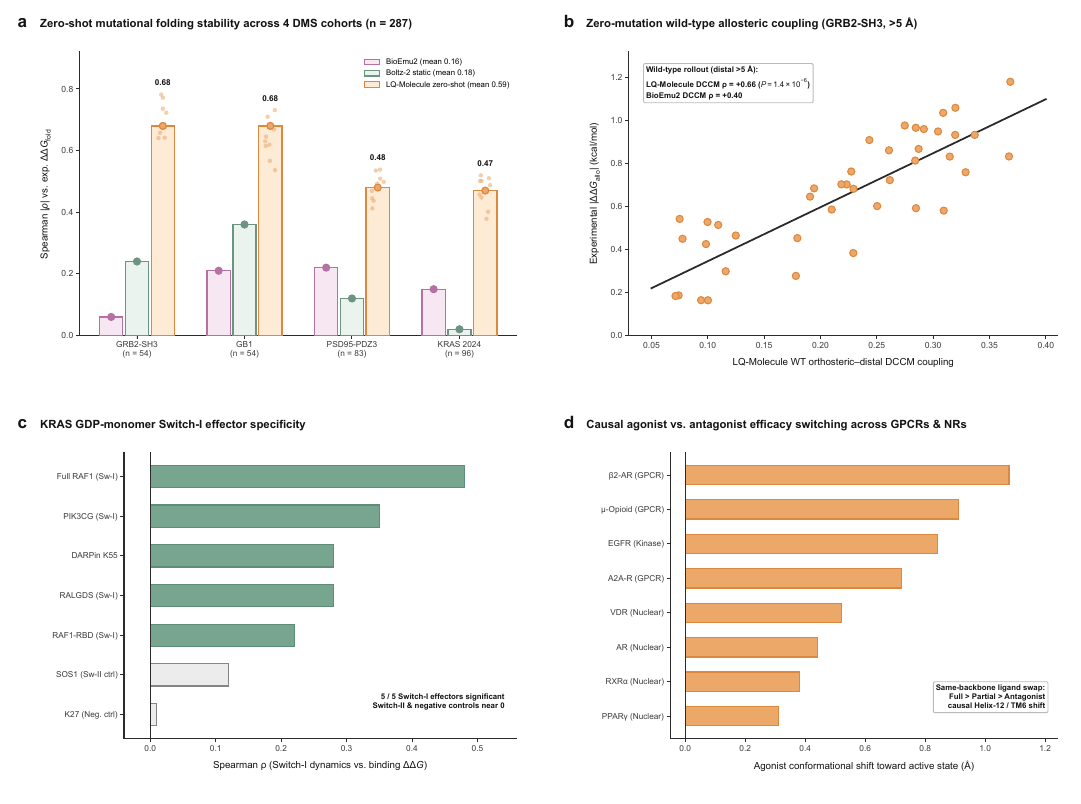}
\caption{\figurecaptiontitle{Zero-shot mutational folding stability ($n=287$), wild-type DCCM allostery, KRAS Switch-I effector specificity, and GPCR/NR-19 efficacy switching.}}
\label{fig:supp5}
\end{inlineresultsfigure}

\begin{inlineresultsfigure}[suppfigure]{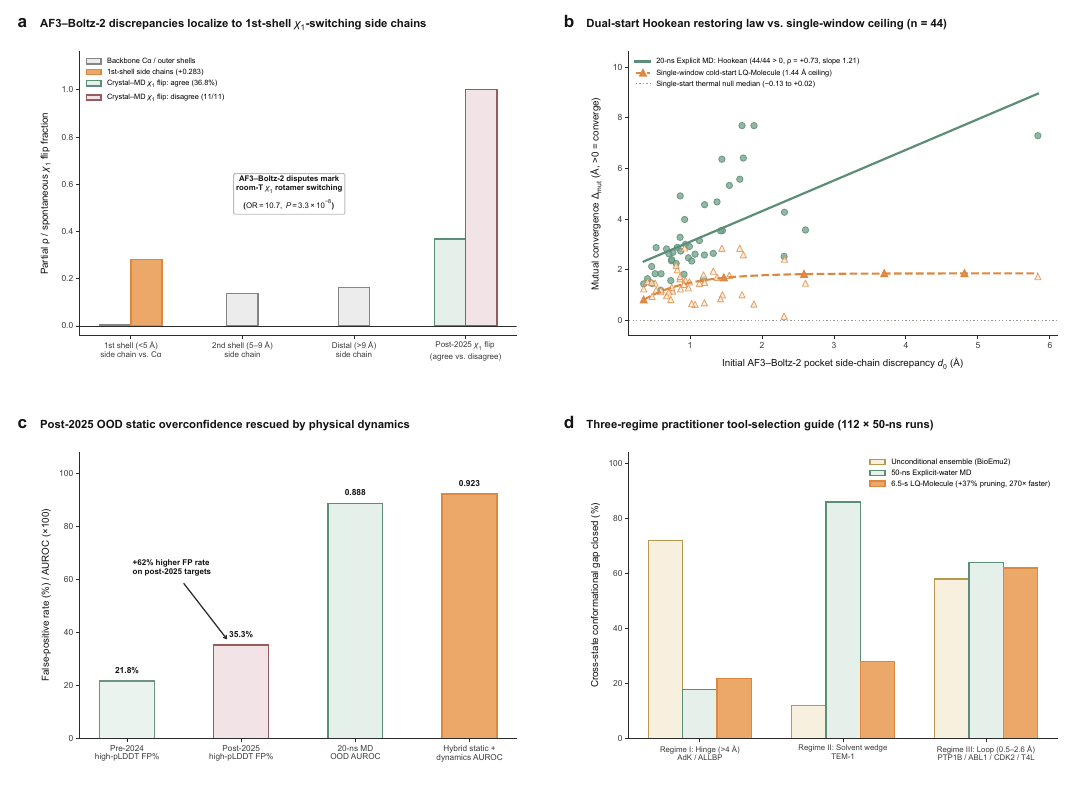}
\caption{\figurecaptiontitle{Cross-paradigm empirical regimes across $4{,}535$ runs: ${<}5$~\AA{} bimodal side-chain flips ($\mathrm{OR}=10.7$), ${\sim}1.44$~\AA{} single-window Hookean ceiling, post-2025 decoy inflation, and three-regime task selection.}}
\label{fig:supp6}
\end{inlineresultsfigure}

\begin{inlineresultsfigure}[suppfigure]{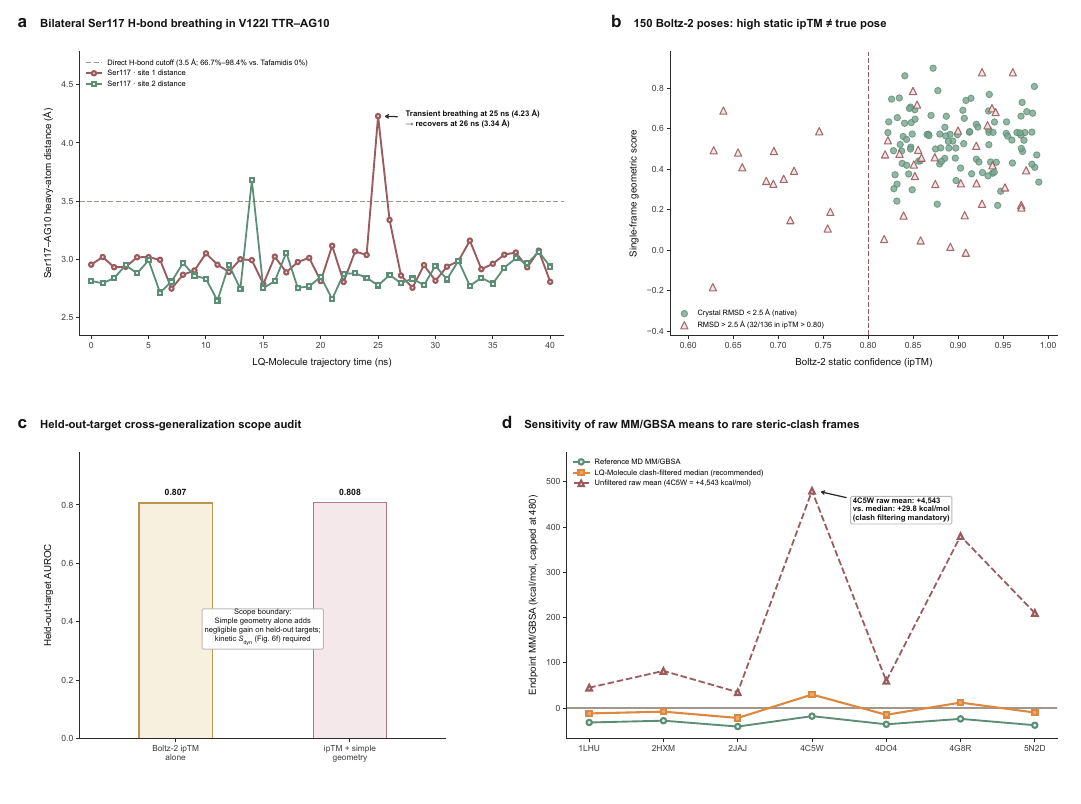}
\caption{\figurecaptiontitle{Bilateral Ser117 H-bond breathing in V122I TTR--AG10 and methodological scope audits for held-out cross-target scoring and MM/GBSA clash filtering.}}
\label{fig:supp7}
\end{inlineresultsfigure}